\documentclass[11pt]{article}
	\pdfoutput=1
\usepackage[T1]{fontenc}

\usepackage{listings}
\lstnewenvironment{arkady}  % usage \begin{arkady} ... \end{arkady}
{\lstset{language=C,frame=trbl,basicstyle = \footnotesize \ttfamily , breaklines = true,showstringspaces=false}}{}

\usepackage[usenames,dvipsnames]{xcolor}
\usepackage[setpagesize=false,pagebackref=false, 
linktocpage, bookmarksopen=true, colorlinks=true, 
linkcolor=Maroon,citecolor=Maroon,urlcolor=Maroon]{hyperref}

\usepackage[parsep]{collref}   % not available in this TeX installation				% collect references in groups

\usepackage{upgreek}

\usepackage{amsmath, amssymb,amsthm}
\usepackage{stackrel}
\numberwithin{equation}{section}
\usepackage{bm,environ,mathrsfs,array,arydshln}
\usepackage{booktabs,float,slashed}
\usepackage{appendix}
\usepackage[mathcal]{euscript}
\usepackage{tensor} 						% Ratcliffe package to write tensors
\usepackage[vcentermath]{youngtab}

\usepackage{graphicx,epsfig,epic}
\usepackage{tikz} 
\usetikzlibrary{arrows,decorations.pathreplacing,decorations.markings,snakes}
\usetikzlibrary{cd}

\usepackage{datetime}
\usepackage{comment}					% to comment large parts of text

\allowdisplaybreaks

\definecolor{myred}{RGB}{233, 33, 45}

\newcommand{\bs}{\begin{frshaded}}			% framed with background in shadecolor 
\newcommand{\es}{\end{frshaded}\noindent}

\def\ba#1\ea{\begin{align}#1\end{align}}		        %  clever way to bypass the known problem...
\newcommand{\be}{\begin{equation}}
\newcommand{\ee}{\end{equation}}
\newcommand{\bea}{\begin{equation} \begin{aligned}} 
\newcommand{\eea}{\end{aligned} \end{equation}}
\newcommand{\mc}{\mathcal }

\newcommand{\la}{\label}
\newcommand{\eps}{\varepsilon}

\DeclareMathOperator{\tr}{\text{tr}}

\newcommand{\ie}{{i.e.} }
\newcommand{\eg}{{e.g.} }

\newcommand{\foot}{\footnote}
\newcommand{\ci}{\cite}
\def\ov{\over}
\newcommand{\rf}[1]{(\ref{#1})}
\def\no{\nonumber}
\def\OO{\mc O}

\def \ha {{1 \ov 2}}
\def \te {\textstyle}
 
\def \iffa {\iffalse} 
   
\def \ZZ  {{\mathbb Z}}
\def \la {\label}

\def \gs  {g_{\rm s}}

\def \ha {{1\ov 2}}

\def \G  {\Gamma} 
\def \te {\textstyle}

\def \r {\rho}  \def \ka {\kappa} \def \s {\sigma} 
\def \del {\partial} \def \td {\tilde}
\def \fo {{\te { 1 \ov 4}}}
 \def \fo {{1\ov 4}}

\def \ha {{1 \ov 2}}
\def \b {\beta}

\def \ci {\cite}

\def \foot {\footnote}

\def \a {\alpha } 
\def \eps {\epsilon}

\def \ha {\tfrac{1}{2}}
 
 \def \k {{\rm p}}

\def \a  {\alpha}
\def \td {\tilde}
\def \fo {\tfrac{1}{4}}

\def \adsm {$\text{AdS}_{4}\times S^{7}/\ZZ_k$\ }

\def \tr {{\rm tr}}

 \def \g {\gamma}

\def \k {\ka}

 \def \g {\gamma}

    \def \rK {{\rm K}} 

\def \qq  {{\rm q}}

\def \vv {{\rm v}}

\def \ze {\zeta} 
\def \ls {\ell_{\rm p}}
\def \lP {\ell_{\rm p}}
\def \rE {\bar {E}_1}
\def \If {{\cal I}_4}
\def \cT {{\cal T}}
\def \cF {{\cal F}}
\def \tis {\tilde s}  \def \tit {\tilde t}  \def \tiu {\tilde u}
  
\def \pL {k_{{\rm L}}}  \def \pR {k_{{\rm R}}}

\def \jJ  {{\cal J}}
\def \rE  {{\rm E}}
\def \w  {\omega}
\def \DD {{\cal D}}

\def \rK {{\rm K}}
\def \nN {{\rm n}}
  \def \bak {\bar \kappa} 
\def \XX {{\rm X}}
\def \mm {{\rm m}}
\def \m  {\mu}
\def \XXX  {\td \XX}
\def \vv {{\rm A}}
\def \rE {E} 
\def \qq  {{\rm q}}

\begin{document}
\begin{titlepage}
\begin{tabbing}
\hspace*{10.5cm} \=  \kill 
\>  Imperial--TP--2026--AAT--05 \\
\end{tabbing}

\vspace*{5mm}
\begin{center}
{\Large\sc  \bf
Genus-one   mass shift of heavy type IIA string states \vskip 3pt
from quantum M2 brane}
\vspace*{6mm}

Arkady A. Tseytlin\footnote{Also at  ITMP of MSU.  \ \  E-mail: \texttt{tseytlin@ic.ac.uk}}

\vspace*{4mm}
{\small
Abdus Salam Centre for Theoretical Physics,\\ Imperial College London,  SW7 2AZ, U.K.
}
\vspace*{0.7cm}
\end{center}

\begin{abstract}
M-theory compactified on a circle of small radius $R_{11}=\gs\sqrt{\a'}$
is expected to reproduce the perturbative expansion of type IIA string theory.
To test this relation beyond the sector of BPS states we use the semiclassical
approach proposed in arXiv:2408.10070 and arXiv:2503.09360.
We compare the 1-loop correction to the energy of an M2 brane wrapped on the 11d circle
with the genus-one (torus) mass shift $\Delta M^2 \sim \gs^2$ of the corresponding type IIA string state
with large quantum numbers.
For an M2 brane that corresponds to a generic classical string solution
we derive the leading, order $R_{11}^2 = \gs^2 \a'$, term in the 1-loop M2 brane effective action.
It is a local functional that is quartic in the second fundamental form of the string world sheet.
For the circular string with two equal spins $J_1=J_2=J$ it gives
$\a'\Delta M^2=-4{\ze} (2)\, \gs^2 J^{-1}$ at small $\gs$ and large $J$,
where ${\ze} (2) =\sum_{n=1}^\infty n^{-2}$ comes from the sum over the KK modes.
On the string side, the torus two-point function at large $J$ is expected to be dominated by the
``collision'' region, where the two vertex operators approach each other.
This region reproduces precisely the same expression,
with ${\ze} (2)=\frac{1}{6}\pi^2$ arising from the volume of the fundamental domain of the modular group.
This is supported by the numerical evaluation of the modular integral up to $J\sim 10^2$.
The same agreement is found for the string with winding and for the string with two unequal spins,
with the collision contribution having the same universal form as the M2 brane functional.
This form may be interpreted as a local term induced by a handle operator
inserted on the tree-level world sheet of a string of large size.
The imaginary part of the mass shift is given by the classical radiation rate of the rotating string
and is suppressed by an extra power of $J^{-1}$.
\end{abstract}

\end{titlepage}

{\small
\tableofcontents
}
\setcounter{equation}{0}
\setcounter{footnote}{0}
% \newpage

\def \rE  {{\rm E}}
 \def \mre {{\rm f}}

%%%%%%%%%%%%%%%%%%%%%%%%%%%%%%%%%%%%%%%%%%%%%%%%%%%%%%%%%%%%%%%%%%%%%%%%%%%%%%%
\section{Introduction \la{1001}}

%\subsection{Motivation}

The perturbative type IIA   10d string theory  is expected to be equivalent to M-theory compactified 
on a  small circle of radius $R_{11}= \gs \ls$  ($\gs$ is the string coupling and $\ls=\sqrt{\a'}$ is the string length).
The fundamental string   corresponds to reduction 
 of the  M2 brane wrapped on this circle \ci{Bergshoeff:1987cm,Duff:1987bx}.

Evidence that the quantum M2 brane theory ``knows'' about the string loop expansion comes from the examples in the ABJM theory.
There the semiclassical quantization of the M2 brane in \adsm reproduces the  localization results  on the gauge theory side, 
e.g.  for the expectation value of the $\ha$ BPS Wilson loop \ci{Giombi:2023vzu, Beccaria:2025vdj}.
The 1-loop M2 brane result expanded at large $k$  captures the leading large-tension terms
at each order of the expansion in $\gs$ of the type IIA string theory in ${\rm AdS}_4 \times \mathbb{CP}^3$ (see, e.g.,  the discussion in \ci{Giombi:2024itd,Beccaria:2025npl}).

The same should, in fact, be true  also  in the case of  flat  target space: 
the quantum M-theory  results expanded in 
 small $R_{11}$ should reproduce the small  $\gs$   expansion of type IIA string theory.
How can this be checked directly? 
This requires the knowledge of the scattering amplitudes in M-theory.

Some information is available in the case of the massless (BPS) external states.
%where the low-energy limit of M-theory is described by 11d supergravity.
The 1-loop four-graviton amplitude of 11d supergravity compactified on a circle was
 found in \ci{Green:1997as,Russo:1997mk}.\foot{For a discussion of three-point functions of BPS states in
BFSS matrix theory, see \ci{Herderschee:2023pza}.
Our approach here    will   be  based on the semiclassical quantization of the
wrapped M2 brane and will  not rely on the BFSS proposal for a
non-perturbative definition of M-theory.}
 Its leading low-energy part reproduces the $R^4$ terms in the effective action of type IIA string theory \ci{Green:1997as}.
The finite term, proportional to ${\ze} (3)\, R_{11}^{-3}$,
comes from the loop of the KK modes of the 11d supergravity fields
and is the tree-level type II string term.\foot{The derivation of the
tree-level eight-derivative terms from 1-loop 11d supergravity
on a circle was recently extended to the nonlinear metric,
dilaton and RR one-form sector in \ci{Herderschee:2026ygp}.}
%with an application to BFSS thermodynamics.}

The cubically UV divergent term corresponds to the 1-loop string term,
with its regularized value fixed by the consistency with T-duality.
The momentum-dependent part of the amplitude contains, in addition to the non-local contribution of the massless 10d modes,
an infinite series of local terms due to the massive KK modes \ci{Russo:1997mk}.
They come from the expansion in the inverse masses of these modes, which are proportional to $\gs^{-1}$.
Relative to the tree-level term they are proportional to ${\ze}(2k-2)\, (\gs^2 \a' s)^k$ with $k = 2, 3, ...$,
where $s$ stands for the Mandelstam variables, \ie they have the form of the string $k$-loop corrections.
The first of them contains ${\ze}(2)$, which is the sum of the inverse squares of the KK levels.
This is the same origin of ${\ze}(2)$ as in the M2 brane computation discussed below.
%where it appears already at the string 1-loop order.

\

$\bullet $\ \ \ 
To go beyond  the BPS states  one would need the M2 brane vertex operators 
for the massive states and a definition of the corresponding path integral.
While the  M2 brane  vertex operators  may be   written  for the massless 11d supergravity states \ci{Green:1999by,Dasgupta:2000df,Plefka:2000gv}, 
 it is not clear if they can be defined
in the same way as the vertex operators of the massive string states 
(cf. \ci{Dasgupta:2000df,Lechtenfeld:2021zgd}).

A way around this problem 
 is to  use  once again the semiclassical M2 brane states.
The states with large quantum numbers, of both the M2 brane and the string, may be approximated by semiclassical solutions.
The two-point function of such an M2 brane state should then describe the shift of its energy (mass),
and this shift    may also be   found   by the quantum correction to the energy of the corresponding classical solution.
%The same applies on the string side.
The torus two-point function of a massive string state gives the  1-loop correction to its mass,
and for large quantum numbers it may be found using the semiclassical description of the state.
Thus the torus correction to the mass of a heavy type IIA string state
may be compared with the 1-loop correction to the energy of the wrapped M2 brane.

This  suggestion   was made   in  \ci{Giombi:2024itd,Beccaria:2025npl}  and here we
make it precise and  %{\bf V2}%
present evidence that this comparison works,
thus demonstrating how the 11d theory may  be related to  the perturbative 10d string theory.

\iffa
The torus correction contains also an imaginary part, while the 1-loop M2 brane result is real.
We shall see that the imaginary part is suppressed by an extra power of $1/J$ compared to the real part,
so that it should not be visible in the comparison at the leading order in $1/J$.
The question that remains is how it appears on the M2 brane side at the next order.
This is discussed in sections \ref{1003} and \ref{1005}.
\fi 

\begin{figure}[h]
\centering
\begin{tikzpicture}[line width=0.7pt, scale=0.72]
\draw (0,0.5) -- (2,0.5) .. controls (3,0.5) and (3.5,1.7) .. (5,1.7) .. controls (6.5,1.7) and (7,0.5) .. (8,0.5) -- (10,0.5);
\draw (0,-0.5) -- (2,-0.5) .. controls (3,-0.5) and (3.5,-1.7) .. (5,-1.7) .. controls (6.5,-1.7) and (7,-0.5) .. (8,-0.5) -- (10,-0.5);
\draw (3.3,0) .. controls (4.1,0.8) and (5.9,0.8) .. (6.7,0);
\draw (3.3,0) .. controls (4.1,-0.8) and (5.9,-0.8) .. (6.7,0);
\draw (0,0) ellipse (0.18 and 0.5);
\draw (10,0.5) arc (90:-90:0.18 and 0.5);
\draw[dashed] (10,0.5) arc (90:270:0.18 and 0.5);
\end{tikzpicture}
\caption{\small Two-point function of a closed string state on the torus.}
%The initial string state splits into a pair of string states which propagate and then recombine.}
\la{1101}
\end{figure}
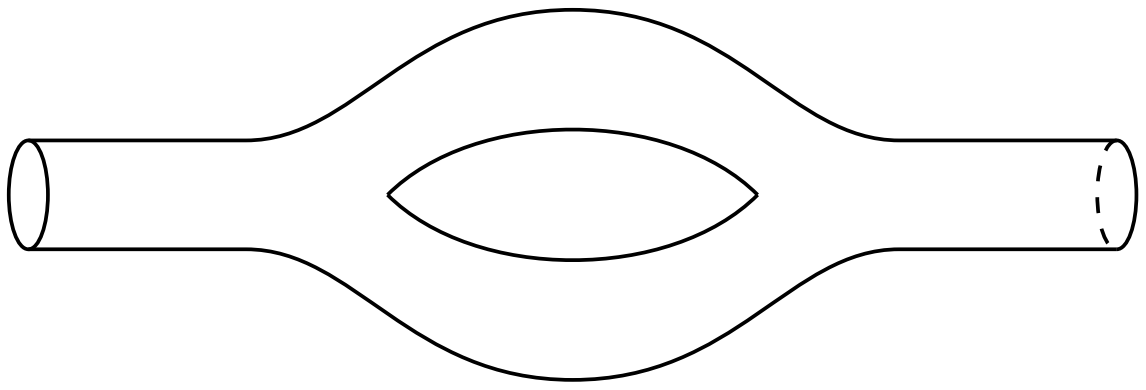

The simple example that we shall consider 
 is the circular string that rotates in two orthogonal planes with equal spins $J_1=J_2=J$.
Its classical energy is $\a' E^2 = 4 J$.
The 1-loop correction to the energy of the corresponding wrapped M2 brane was found in \ci{Giombi:2024itd,Beccaria:2025npl}.
Its leading term at small $R_{11}= \gs  \sqrt{\a'}$  expanded in large spin $J$ is
\be \la{1}
\a' E^2 = 4 J - 4\, {\ze} (2)\, {\gs^2  J^{-1} } + \OO(\gs^2  J^{-2}) + \OO(\gs^4  J^{-3}) \ .
\ee
The second term is the leading term of the 1-loop M2 brane correction.
Here and below we keep ${\ze} (2)$ ($=\sum_{n=1}^\infty  n^{-2}= \frac{\pi^2}{6} $)  as a notation, to indicate that on the M2 brane side this number comes from the sum over the KK  modes of the M2 brane wrapped on  the 11d circle.

The 1-loop correction itself has no terms of order $\gs^2 J^{-2}$ or $\gs^4 J^{-2}$:
its next term is of order $\gs^6 J^{-3}$ (see \rf{16}).
The corrections of order $\gs^2 J^{-2}$ and $\gs^4 J^{-3}$ indicated in \rf{1} may come from the 2-loop M2 brane correction (see \rf{178},\rf{18}).
We compute this correction in the light-cone gauge in Appendix \ref{2006}.
It has no term of order $\gs^2 J^{-2}$ and starts with the term $- 66\, {\ze}(4)\, \gs^4 J^{-3}$ (see \rf{336}).\foot{
A term of order $\gs^2 J^{-2}$ in \rf{1} may then be due only to the relation between the semiclassical spin $J$
and the level of the string state (see \rf{32}),
or to the effects that are not captured by the M2 brane world-volume loop expansion (see section \ref{1005}).}

In string perturbation theory the quantum  correction to the mass of the corresponding   string state has the form
\be \la{2}
\a'\, \Delta M^2 = \gs^2 \big[ {\rm R}(J) + i\, {\rm I}(J) \big] + {\cal O}(\gs^4) \ ,
\ee
where the real functions ${\rm R}$ and ${\rm I}$ are determined by the torus two-point function (Fig. \ref{1101}).
The imaginary part ${\rm I}$ is related to the decay rate of the state.
For the circular string it scales as ${\rm I} \sim J^{-2}$ at large $J$ \ci{Chialva:2003hg,Chialva:2004xm}.
The real part was not known explicitly 
 (the estimate ${\rm R} \sim J^{-3/4}$  found in  \ci{Chialva:2009pg} refers to 
 an average over all states at a given mass level).
 
The conjecture of \ci{Beccaria:2025npl}  was  that ${\rm R}(J) = - 4 {\ze} (2) J^{-1} + ...$ at large $J$,  which  would match 
the corresponding term in \rf{1}. 
Such an agreement would be highly non-trivial, as the two computations are of a very different nature.

On the string side one sums over the physical string states, i.e. 
 over particles in the target space, that propagate in the loop.
This sum is represented by the integral over the modulus of the torus and over the position of one  vertex operator.
%There is no  obvious  map between the two sets of states.

On the M2 brane  side   one considers the quadratic  fluctuations of the world-volume fields near one classical solution.
The dependence on $R_{11}$ comes from the KK modes of these fields on the world-volume circle.
%Let us comment on the nature of the KK modes.
The mode with the KK level $n = \pm 1, \pm 2, ...$ carries the momentum $n/R_{11}$ along the 11th direction and has the mass $m_n = |n| R^{-1}_{11} = |n| (\gs \ls)^{-1}$.\foot{These modes are excitations of the wrapped M2 brane.
%{\bf V2}% begin: footnote on the KK modes and D0-branes
%v1 They should not be identified with the D0-branes of type IIA theory,
%v1 which are the KK modes of the 11d supergravity fields and are not included in the world-volume computation.
In type IIA terms a mode with the KK level $n$ carries $n$ units of D0-brane charge.
The corresponding virtual states are bound states of the string with D0-branes.
They are different from the KK modes of the 11d supergravity fields (the D0-branes and their bound states with the massless fields), which are not included in the world-volume computation.
%{\bf V2}% end
In both cases the states are not perturbative string states. An example where a loop of the KK modes of the 11d supergravity fields reproduces a perturbative string result  is given by 
the local terms in the four-graviton amplitude mentioned above.}
A loop of such heavy states can  %nevertheless 
give terms with positive powers of $\gs$:
in the large mass expansion the coefficients  %of the local terms 
are proportional to $\sum_{n=1}^\infty m_n^{-2} = {\ze} (2) R_{11}^2 = {\ze} (2) \gs^2 \a'$.

\

$\bullet $\ \ \  Let us summarize our main results.
For the  M2 brane  we shall show that for a generic classical string solution
the leading, order $R^2_{11} = \gs^2 \a'$, term in the 1-loop M2 brane effective action is a local functional
which is quartic in the second fundamental form of the string world sheet.
For the circular string it reproduces the term $- 4 {\ze}(2) \gs^2 J^{-1}$ in \rf{1},
and it gives a similar prediction for other solutions, \eg for the circular string that also winds a circle of radius $R$
and for the string with two unequal spins.

We shall find  that the next term in this expansion, of order ${\ze}(4)\, R^4_{11}$, is a total derivative,
so that the 1-loop M2 brane correction to the energy has no term of order $\gs^4$ for any classical solution.

For the circular string we shall also compute the leading terms in the 2-loop M2 brane correction
in the light-cone gauge (Appendix \ref{2006}).
It has no term of order $\gs^2 J^{-2}$, and its leading term is of order $\gs^4 J^{-3}$ (see \rf{336}).

On the string side we will consider the torus two-point function of the string state that corresponds to the circular string.
We will observe that at large $J$ the region where the two vertex operators approach each other (``collision limit'')
gives precisely the term $- 4 {\ze}(2) \gs^2 J^{-1}$,
with ${\ze}(2)$ coming from the volume of the fundamental domain of the modular group.
We will  not prove that this region gives the complete leading term at large $J$,
but this is supported by the numerical evaluation of the two-point function up to $J \sim 10^2$.

The same agreement in the collision limit is found for the circular string with winding at large $R$
and for the string with two unequal spins.
In all these cases the collision limit contribution can be written in a universal form \rf{67},
which coincides with the 1-loop M2 brane expression for a generic classical solution.
It may be interpreted as a local term induced by a handle inserted on the world sheet of a string of large size (see  Appendix \ref{2007}).
%%%%%%%%%%%%%%%% NEW (05.12.26) begin: universal form of the imaginary part
The leading term in the imaginary part of the mass shift also has a universal form, which is determined by the classical radiation of the string.
Both parts follow from a bilocal expression that represents a handle in which only the massless states propagate (see Appendix \ref{2008}).
%%%%%%%%%%%%%%%% NEW (05.12.26) end

%The collision limit contribution may be interpreted as a local term induced by a handle
%inserted on the world sheet of a string of large size (see Appendix \ref{2007}).

We shall also show that the imaginary part of the torus mass shift is given by the rate of the classical radiation of the rotating string
and is suppressed by an extra power of $J^{-1}$ compared to the real part.

\

$\bullet $\ \ \  The paper is organized as follows.
In section \ref{1002} we shall start with a review of the 1-loop correction to the energy of the M2 brane
solution corresponding to  the circular string with two equal spins, and describe its generalization with winding.
We shall then find the leading $R^2_{11}\sim \gs^2$ local correction to the 1-loop M2 brane energy for a generic
string profile, and show that the next, order $R^4_{11}$, correction vanishes.

In section \ref{1003} we shall consider the torus two-point function of the
string state that corresponds to the circular spinning string.
We shall find  the real part of the mass shift at large $J$ in a  ``collision limit'' of the integral, 
compare it with the numerical evaluation of the complete two-point function,
extend it to the case with winding, and  also determine  the leading term in the imaginary part.

Section \ref{1005} will contain a summary and some concluding remarks.
In Appendix \ref{2001} we will present the expressions for the heat kernel coefficients used in section \ref{1002}.
In Appendix \ref{2003} we will summarize the results of  the numerical evaluation of the torus two-point function.
In Appendix \ref{2004} we will consider the generalization to the case of the string with two unequal spins.
In Appendix \ref{2007} we will discuss  the interpretation of the collision limit contribution
to the torus two-point function as a local handle insertion on the tree-level string world sheet.

%%%%%%%%%%%%%%%% NEW (05.12.26) begin: outline, new Appendix
In Appendix \ref{2008} we will find the universal form of the imaginary part of the mass shift for a generic solution
and relate it to the collision limit contribution to the real part of $\Delta M^2$.
%%%%%%%%%%%%%%%% NEW (05.12.26) end
In Appendix \ref{2002} we will comment on other contexts in which the same local 8-derivative
term that controls the leading M2 brane correction found in section \ref{1002} also appears.
In Appendix \ref{2005} we will describe the computation of the 1-loop and 2-loop  corrections to the energy of the circular M2 brane solution
in the light-cone gauge. 
%v2
In Appendix \ref{2009} we will consider  similar computations   for  the bosonic membrane in $D=27$ and the bosonic string in $D=26$.
This example illustrates the role of supersymmetry in the relation between the M2 brane and the string results found in this paper.
In Appendix \ref{2010} we will present the generalization of the local expression \rf{24} to an M2 brane in \adsm and 
discuss some  applications.

%%%%%%%%%%%%%%%%%%%%%%%%%%%%%%%%%%%%%%%%%%%%%%%%%%%%%%%%%%%%%%%%%%%%%%%%%%%%%%%
\section{1-loop correction to energy of semiclassical M2 brane \la{1002}}

\subsection{Classical solutions}

We shall consider the flat  11d background $\mathbb R^{1,9}\times S^1$ where the coordinate $x^{10}$ of the circle has period $2\pi R_{11}$.
The M2 brane tension $T_2$, the 11d Planck length $\lP$ and the parameters of the type IIA string theory are related by
\be \la{3}
T \equiv {1\ov 2\pi \a'} = 2\pi R_{11} T_2 \ , \qquad T_2 = {1\ov (2\pi)^2 \lP^3} \ , \qquad
R_{11} = \gs\, \ls \ , \qquad \lP = \gs^{1/3}\, \ls \ , \qquad \ls=\sqrt{\a'} \ .
\ee
Here $T$ is the tension of the fundamental string that is obtained by the double dimensional reduction of the M2 brane.
The bosonic part of the M2 brane action  \ci{Bergshoeff:1987cm} is
\be \la{4}
S = - T_2 \int d^3 \xi\ \sqrt{- \det g_{\a\b}} \ , \qquad \qquad g_{\a\b} = \del_\a X^M \del_\b X^N\, \eta_{MN} \ ,
\ee
where $\xi^\a = (\uptau, \s, \s')$  and $X^M$ ($M=0,1,...,10$) are the 11d coordinates.

We will  consider   the M2 brane  wrapped on the 11d circle and fix two of the three reparametrizations by the static gauge conditions in the directions 0 and 10,
\be \la{5}
X^0 = \kappa\, \uptau \ , \qquad \qquad X^{10} = R_{11}\, \s' \ , \ \ \ \ \ \qquad \s' \in (0, 2\pi)\  .
\ee
%where $\kappa$ is a constant and $$.
We  will specialize  to  the classical  M2 brane  configurations   which are direct ``uplift''  of the  10d string  solutions, i.e.  for which remaining 9 coordinates $X^m$ 
%solutions that describe a string, \ie for which these coordinates 
do not depend on $\s'$,
\be \la{6}
X^m = X^m (\uptau,\s) \ , \qquad  \qquad m=1,...,9 \ ,\ \ \ \ 
 \qquad \s \in (0, 2\pi) \ .
\ee
Then \rf{4} becomes the Nambu-Goto action of the string with the tension $T$,
\be \la{7}
S = - T \int d^2 \s\ \sqrt{- \det h_{ab}} \ , \qquad \qquad h_{ab} = - \kappa^2\, \delta^0_a \delta^0_b + \del_a X^m \del_b X^m \ ,
\ee
where $h_{ab}$ ($a,b=0,1$) is the induced metric on the world sheet with the coordinates $\s^a=(\uptau,\s)$.

The  conditions \rf{5}  do not  fix  the reparametrizations $\s \to \tilde \s(\uptau,\s)$, 
so that one more gauge condition can be imposed.
We choose  it to be   \be \la{707}
h_{01} = \dot X^m X'^m =0 \ , \ee where dot and prime are the derivatives over $\uptau$ and $\s$  (the  remaining  reparametrization freedom  is  then  $\s \to \tilde \s(\s)$).

Let $E_0$ be the classical target-space energy of the solution, \ie the conserved charge that corresponds to the translations of the target-space time $X^0$.
It is the integral over $\s$ of the energy density
which for the action \rf{7} is $- T \sqrt{-h}\, h^{0a} \del_a X^0$.
In the orthogonal gauge \rf{707}  one has  $h^{00} = - (\kappa^2 - \dot X^m \dot X^m)^{-1}$ and thus 
on a classical solution 
% this density is $T \kappa\, {\cal E}$,
%where ${\cal E}$ is the dimensionless energy density along the string,
\be \la{8} \qquad E_0 = T \kappa \int_0^{2\pi} d \s\ {\cal E} \ , \qquad \qquad 
{\cal E} \equiv \big( X'^m X'^m \big)^{1/2}\, \big( \kappa^2 - \dot X^n \dot X^n \big)^{-1/2} \ ,  \qquad \del_\uptau\, {\cal E} = 0 \ .
\ee
%The last relation is the equation of motion for $X^0$, $\del_a ( \sqrt{-h}\, h^{ab} \del_b X^0 ) = 0$, which expresses the conservation of energy.
%On a classical solution ${\cal E}$ depends only on $\s$.
Under the residual reparametrizations $\s \to \tilde \s(\s)$ it transforms as ${\cal E} \to {\cal E}\, d\s/d\tilde \s$, so that it can be made constant.
Then \rf{8} gives $E_0= \a'^{-1} \kappa {\cal E} $.
Using the freedom in the normalization of $\uptau$ in \rf{5} we choose $\kappa = \a' E_0$, so that ${\cal E}=1$.

As a result, every regular classical solution of this type can be written in the parametrization  where 
\be \la{9}
\dot X^m X'^m = 0 \ , \qquad \qquad \dot X^m \dot X^m + X'^m X'^m = \kappa^2 \ , \qquad \qquad \kappa = \a' E_0 \ .
\ee
%The first condition is a gauge condition. The second one follows from the equations of motion after a choice of the %parametrization.
Eq.  \rf{9} holds only on shell, i.e.  is not a gauge condition for the fluctuations.
%\foot{In the  familiar Polyakov formulation of string theory  the conditions  \rf{9} correspond to the conformal gauge with the residual conformal symmetry used to set $X^0 = \kappa \uptau$.}
In this parametrization the equations of motion are linear and the induced metric is conformally flat,
\be \la{10}
\ddot X^m - X''^m = 0 \ , \qquad \qquad h_{ab} = e^{2 \rho }\, \eta_{ab} \ , \qquad e^{2\rho } = X'^m X'^m \ .
\ee
%In general the conformal factor $\rho $ depends on $\uptau$ and $\s$.
%All solutions below are written in this parametrization, so that their classical energy is $E_0 = \kappa/\a'$.
%For a solution that describes a string at rest the energy is the mass, $E=M$.
The semiclassical expansion of the M2   brane   partition function 
is the expansion near the classical solution in the fluctuations of the world-volume fields.
%{\bf V2}% begin: semiclassical expansion parameter
%v1 We shall assume that  all the parameters of the theory  and of the  classical solution 
%v1 are measured in units of  the string scale $\ls=\sqrt{\a'}$    or string tension
%v1 in \rf{3}  so that $T_2 \sim \gs^{-1}$ and $R_{11} \sim  \gs$. The semiclassical expansion in  powers of $T_2^{-1}$  is thus   well defined   for small $\gs$. 
We shall assume that all the parameters of the theory and of the classical solution are measured in units of the string scale $\ls=\sqrt{\a'}$.
The classical action is proportional to the  dimensionless effective  tension
\be \la{808}
T_2 R_{11} \kappa^2 = \te {1 \ov 2\pi}\, T \kappa^2 \ ,
\ee
and each loop brings one power of its inverse.
This parameter does not depend on $\gs$.
For the  spinning solution considered below it is proportional to the spin, $T_2 R_{11} \kappa^2 = {1 \ov \pi^2}\, J$ (see \rf{14}), so that the M2  brane 
 loop expansion is effectively  the expansion in  large $J$.
%{\bf V2}% end

The loop expansion of the 
target-space energy $E$ of the corresponding  M2 brane  state  may be written as 
\be \la{11}
E = E_0 + {E}_1 + {E}_2 + ... \ ,
\ee
where $E_0$ is the classical energy and ${E}_l$ is the $l$-loop correction.
%{\bf V2}% begin: structure of the loop corrections
%v1 For the   solutions \rf{5},
%v1 $E_l$  takes the form  of  perturbative series in $\gs$. 
For the solutions \rf{5},\rf{6} the classical energy $E_0 =\a'^{-1}  \kappa$ does not depend on $\gs$.
The $l$-loop correction is proportional to $(T_2 R_{11}\kappa^2)^{1-l}$ times a function of the dimensionless ratio  of the radius of the 11d circle to the scale of the classical solution, i.e.
$R_{11} \kappa^{-1} \sim \gs $. 
The dependence on $\gs$  thus enters only through this ratio.
The expansion in small $R_{11} \kappa^{-1} $ then turns each $E_l$ into a series in $\gs$, as discussed below.
%{\bf V2}% end

\subsection{Example: circular string with $J_1=J_2$}

The M2 brane solution that generalizes the circular string rotating in two orthogonal planes is \ci{Giombi:2024itd,Beccaria:2025npl}
\ba
&X^0 = \kappa\, \uptau \ , \qquad X^1 + i X^2 = \ha \kappa\, e^{i (\uptau + \s)} \ , \qquad X^3 + i X^4 = \ha \kappa\, e^{i (\uptau - \s)} \ ,
\qquad X^{10} = R_{11}\, \s' \ , \la{13}\\
&\te \qquad \qquad E_0 = {1 \ov \a'}\k \ , \qquad \qquad J_1=J_2\equiv J = {1 \ov 4 \a'}\k^2 \ , \qquad \qquad \a' E_0^2 = 4 J \ . \la{14}
\ea
Here the induced 3d world-volume metric is flat, $\bar g_{\a\b} = {\rm diag} ( h_{ab}, \ R_{11}^2 )$, \ $h_{ab}=\ha\kappa^2 \eta_{ab}$.

For  stationary solutions  like a rigidly rotating M2 brane or string 
the 1-loop correction is  expressed  in terms of   the characteristic frequencies of the quadratic fluctuation operators as 
\be \la{12}  E_1= { \kappa}^{-1} \rE_1 \ , \qquad \qquad  \rE_1 = \ha \, \big( \sum \omega_{\rm B} - \sum \omega_{\rm F} \big)\ .
\ee
The fluctuation fields are expanded in the Fourier modes $e^{i n \s'}$ along the 3rd  coordinate identified in static gauge 
\rf{5} with the 11d circle (we will   call $n$ the KK level).
The modes with $n=0$  correspond to  the fluctuations of the corresponding 10d  string. 
%{\bf V2}%
Their contribution to \rf{12} is the 1-loop world-sheet correction to the energy in the free superstring theory in flat space.
It vanishes due to the cancellation between the bosons and the fermions \ci{Beccaria:2025npl}.

This is consistent with the standard  spectrum of the free string %, which does not depend on $\gs$
 in which the classical relation $\a' E^2 = 4J$ is modified only by a shift of $J$ of order one (see \rf{32} below).
%{\bf V2}% begin: added
This shift is not seen in the sum of the frequencies.
It is fixed by the relation between the semiclassical spin and the quantum numbers of the string state, which matters for the comparison at the order $\gs^2 J^{-2}$. % (see below \rf{18}).
%{\bf V2}% end
As shown in Appendix \ref{2006}, in the comparison with the string state at the level $N$
the semiclassical parameter $J$ is to be identified with $N$, so that $\a' E_0^2 = 4 J$ becomes $\a' M^2 = 4 N$ in \rf{31},
and not with the spin $N+1$ in \rf{32}.

The modes with $n\not=0$ are 2d fields with masses $m_n= |n| R_{11}^{-1}=|n|(\gs \sqrt{\a'})^{-1} $.
Their contribution to the 1-loop correction to  energy depends only on the dimensionless 
 ratio $\kappa R_{11}^{-1}$  or 
the 
 ratio ${\jJ}$ of the spin to the square of the string coupling, i.e.
\be \la{15}
{E}_1 = \kappa^{-1}  \rE_1({\jJ}) \ , \qquad \qquad
{\jJ} \equiv {J \ov \gs^2} = {\kappa^2 \ov 4 R_{11}^2} \ ,
\ee
where  dimensionless  
$\rE_1$ has the meaning of  world-volume   energy  conjugate to $\uptau$ (cf. \rf{5}).\foot{The  world-volume coordinates are assumed to be dimensionless.} 
In \ci{Beccaria:2025npl} this function was found by replacing the sum over the mode number in the $\s$ direction by an integral.
The resulting expansion at large ${\jJ}$ is\foot{The series has the form $\sum_{r=1}^\infty c_r\, {\ze} (4r-2)\, {\jJ}^{1-2r}$ with rational coefficients $c_r$
and converges for ${\jJ} > 2$.
It represents the part of the 1-loop energy that has an expansion in powers of ${\jJ}^{-1}$.
The complete sum over the discrete modes differs from it by terms that are exponentially small at large ${\jJ}$
(for example, for the level $n=1$ at ${\jJ}=8$ the difference is of order $10^{-10}$).
Such terms are not seen in the expansion at small $\gs$ and are not relevant for what follows.
They are of order $e^{- 2\pi |n| \sqrt{2 \jJ}}$, \ie are non-perturbative in $\gs$,
and correspond to the terms with non-zero winding in the Poisson resummation of the sum over the mode number in the $\s$ direction.}
\be \la{16}
\rE_1 = - 2\, {\ze} (2)\, {\jJ}^{-1} - \tfrac{19}{15}\, {\ze} (6)\, {\jJ}^{-3} + ...
= - 2 {\ze} (2)\, {\gs^2}  J^{-1} - \tfrac{19}{15} {\ze} (6)\, {\gs^6}  J^{-3}+ ... \ .
\ee
For the square of the total energy in \rf{11}  one gets\foot{The leading term in \rf{16} was first found in \ci{Giombi:2024itd} as the flat-space limit of the 1-loop energy of the ``short'' M2 brane in \adsm.}
\be \la{17}
\a' E^2 = 4 J + 2\, \rE_1 + ...
= 4 J - 4 {\ze} (2)\, {\gs^2 }{ J}^{-1}  + ... \ .
\ee
%As was mentioned below \rf{11}, the parameter of the semiclassical M2 brane expansion is the inverse of the effective tension \rf{808}, i.e.  $T_2 R_{11} \kappa^2 = {1\ov \pi^2}  J$.
%{\bf V2}% begin: (2.17),(2.18) and the discussion of the expansions
%v1 The $l$-loop correction in \rf{11} %$\sim T_2^{-l} \sim  \gs^{2l-2}$ 
%v1 may be %v1 then   the term $\gs^2 J^{-1}$ in \rf{17}  may come only from the  1-loop correction.
The $l$-loop correction in \rf{11} may be written in terms of the dimensionless $\rE_l$ as
\be \la{177}
E_l = \kappa^{-1}\, \rE_l \ , \qquad \qquad
\rE_l = \big( T_2 R_{11} \kappa^2 \big)^{1-l} f_l \big( R_{11} \kappa^{-1} \big) \equiv J^{1-l}\, \mre _l(\jJ) \ , \qquad \qquad \mre _1 = \rE_1 \ ,
\ee
where $R_{11} \kappa^{-1} = \ha\, \jJ^{-1/2}$ and the factor $\pi^{2(l-1)}$ that follows from \rf{808} is absorbed into $\mre _l$.
%There are two different expansions here.
The M2  brane  loop expansion is the expansion in $1/J$ at fixed $\jJ$.
The expansion of each $\mre _l$ at large $\jJ = \gs^{-2} J$ is the expansion in $\gs$, which is to be compared with type IIA string perturbation theory.

To the second order in the loop expansion the square of the energy is
\be \la{178}
\a' E^2 = 4 J + 2\, \mre _1 + J^{-1} \big( 2\, \mre _2 + \tfrac14\, \mre _1^2 \big) + \OO(J^{-2}) \ .
\ee
Suppose that the expansion of each $\mre _l$ at large $\jJ$ starts with $\jJ^{-1}$
so that 
\be \la{18}
\mre _l = \sum_{p=1}^\infty c_{l,p}\, \jJ^{-p} \ ,  \qquad \qquad 
\rE_l=
J^{1-l}\, \mre _l = \sum_{p=1}^\infty c_{l,p}\, \gs^{2p}\, J^{1-l-p} \ .
\ee
Then the term of order $\gs^{2p}$, \ie the string $p$-loop correction, receives contributions from all M2 brane loop orders $l$, with the powers $J^{1-l-p}$.
The leading term at large $J$ at each order in $\gs$ is thus given by the 1-loop M2 brane correction
unless the corresponding coefficient $c_{1,p}$ vanishes, as happens for even $p$ (see \rf{16}).
In particular, the term $\gs^2 J^{-1}$ in \rf{17} may come only from the 1-loop correction \rf{16}.
%The 2-loop correction may contribute starting from the order $\gs^2 J^{-2}$.

A priori, the 2-loop correction may contribute starting from the order $\gs^2 J^{-2}$.
The computation in Appendix \ref{2006} shows that for the solution \rf{13} one has
$c_{2,0} =0$   (consistent with assumption in \rf{18}) 
 and also  $ c_{2,1} = 0$ and $c_{2,2} = - \tfrac{137}{4}\, {\ze}(4)$ (see \rf{335}).
Thus, in the regularization used there,  \rf{18} holds for $l=2$ without adding a counterterm, and the 2-loop correction starts at the order $\gs^4 J^{-3}$.

The circular solution \rf{13} has a simple generalization, which we shall also consider below.
Let the 10d  part of the target space 
 be $\mathbb R^{1,8}\times S^1$, \ie  with the  coordinate $X^9$ representing   a circle of radius $R$.
Then  the solution of the form \rf{5},\rf{6}  generalizing \rf{13}  is 
\ba
& X^0 = \kappa\, \uptau \ , \qquad X^9 = R\, \s \ , \qquad X^1 + i X^2 = {\rm a}\, e^{i (\uptau + \s)} \ , \qquad X^3 + i X^4 = {\rm a}\, e^{i (\uptau - \s)} \ , \la{54}\\
&{\rm a } =\ha \sqrt{ \kappa^2 - R^2} \ ,   % \kappa^2 = R^2 + 4\, {\rm a}^2  \ ,
 \qquad J_1=J_2 = J = {{\rm a}^2 \a'^{-1}} \ , \quad
\a' E_0^2 = \a'^{-1} \k^2=  {\rm r}^2 + 4 J \ , \quad {\rm r} \equiv \te {R \ov \sqrt{\a'}} \ . \la{55}
\ea
Here the membrane (string) winds once around the circle and has
 a left-moving wave of amplitude ${\rm a}$ rotating in the plane $(1,2)$ and a right-moving wave rotating in the plane $(3,4)$.
The relation between $\kappa$, $R$ and ${\rm a}$ follows from \rf{9}.
In the   formal limit of $R=0$ (no winding along $X^9$)  this reduces  to  the circular solution \rf{13}.
%The solution is semiclassical if $J \gg 1$.
%The exact 1-loop correction to the energy of this solution is not known.
%Its leading term at small $R_{11}$
The leading term in the 1-loop  correction to the  energy of this solution  is found in the next subsection, see \rf{57}.

\subsection{Leading 1-loop term  as a local correction to string effective action}

The leading term in \rf{16} is the first term of the expansion of the contribution of the KK modes in powers of $R_{11}$, i.e.
 in the inverse masses of these modes.
The analog of it can be found for a  general 
classical solution of the type  \rf{5},\rf{6}  with  $X^m$  being only functions of 2d coordinates $\uptau$ and $\sigma$. 
%but not depending on $\s'$.  

%Let us first define the fluctuation operators.
The 3d world volume is the product of the string world sheet with the metric $h_{ab}$ in \rf{7} and of the $\s'$  circle.
Let ${\rm n}_i^M$ ($i=1,...,8$) be an orthonormal set of vectors normal to the  membrane world volume embedded into 
11d   target space with coordinates $X^M$, i.e. $  {\rm n}_i^M \del_\a X_M =0$.
The  non-zero components of the  second fundamental form  $K^i_{\a\b}$   are 
 given by ($m=1,2,...,9$) %has only the components with the world-sheet indices,
\be \la{19}
K^i_{ab} = {\rm n}_i^M\, \del_a \del_b X_M = {\rm n}_i^m\, \del_a \del_b X^m \ , \qquad \qquad h^{ab} K^i_{ab}=0 \ .
\ee
Here the second relation follows from the equations of motion.
Let us  define the  quadratic combinations of $K^i_{ab} $ (2d indices $a,b$   are   raised with $h^{ab}$)
\be \la{20}
{\cal K}^{ij} \equiv K^i_{ab}\, K^{j\, ab} \ , \qquad \quad {\cal K}^{ii} =-  {\cal R} \ , \qquad \qquad 
{\cal F}_{ab}{}^{ij} \equiv K^i_{ac}\, K^{j}{}_{b}{}^{c} - K^j_{ac}\, K^{i}{}_{b}{}^{c} \ .
\ee
Here ${\cal K}^{ij}$ is a symmetric $8 \times 8$ matrix whose trace is $- {\cal R}$, where ${\cal R}$ is the scalar curvature of the 2d world-sheet metric $h_{ab}$. %{\bf V2}%
 ${\cal F}_{ab}{}^{ij}$  is the curvature of the connection ${\rm n}^M_i \del_a {\rm n}_{Mj}$ in the normal bundle (Ricci equation). 
  % is  given   (via    the Gauss equation)

The gauge on the membrane  fluctuations of $X^M(\xi)$   will be fixed   as in \ci{Giombi:2024itd,Beccaria:2025npl}  by assuming 
%For the fluctuations we use the gauge in which the bosonic fluctuations
 that   they are normal to the world volume,
\be X^M \to X^M + T_2^{-1/2}\, {\rm n}_i^M\, \td X^i\ , \ee
where 
  $\td X^i (\uptau,\s,\s')$  are  the  8  physical  bosonic fluctuations.
 They can be  expanded 
in the Fourier modes in $\s'$,
\be \la{83}
\td X^i (\uptau,\s,\s') = \sum_{n=-\infty}^{\infty} \td X^i_n (\uptau,\s)\ e^{i n \s'} \ , \qquad \qquad \td X^i_{-n} = (\td X^i_n)^* \ , 
\ee
and similarly for the fermionic  fields  (after $\kappa$-symmetry gauge fixing).
%{\bf V2}% begin: added
The fermions are periodic on the 11d circle, so that their KK modes have the same masses $m_n$ as the bosonic ones.
%{\bf V2}% end
The  1-loop correction to the M2 brane  effective action   as a functional of the classical  string 
solution $X^m(\uptau,\s)$ is then 
 %which we write in Euclidean signature, is then 
  given by the sum over   the KK levels $n$, i.e.  over 
   the contributions of the 2d  modes  $\td X^i_n$ and of the corresponding fermionic modes\foot{We use Euclidean signature and suppress  the label $n$ on the quadratic fluctuation operators.}
\be \la{23}
\G_1 = \ha \sum_{n=-\infty}^{\infty} \big( \log \det \Delta_{\rm B} - \ha \log \det \Delta_{\rm F}\big) \ .
\ee
%The term with $n=0$ is the contribution of the string modes, and the terms with $n$ and $-n$ are equal.
 $\Delta_{\rm B}$ and $\Delta_{\rm F}$ are the following 2d operators on the string world sheet,
which act on the Fourier modes with the KK level $n$ (cf. \ci{Giombi:2024itd})
\ba
& \Delta_{\rm B,F} = \hat \Delta_{\rm B,F}   + m_n^2 {\mathrm  1} \ , \qquad \qquad\qquad \ \ \  m_n = {|n|  R_{11}^{-1}} 
 \ , \la{21} \\
&  \hat \Delta_{\rm B}^{ij} = - (\nabla^2)^{ij} - {\cal K}^{ij} \ ,  \qquad \qquad 
\hat \Delta_{\rm F} = - \nabla^2 + \fo {\cal R} - \tfrac{1}{8}\, \r^{ab} \g^{ij}\, {\cal F}_{ab}{}^{ij} 
 \ . \la{22}
\ea
They depend on $n$ only through the mass $m_n$.
Here $\nabla_a$ is the covariant derivative on the world sheet with the metric $h_{ab}$.
In $\hat \Delta_{\rm B}$ it contains the normal bundle connection and acts on $\td X^i_n$.
In $\hat \Delta_{\rm F}$, which is the square of the fermionic  operator $i\r^a \nabla_a$ in the M2 brane action, it contains also the spin connection
and acts on the  physical 16  fermionic 2d fields $\theta_n$   that remain after fixing the $\kappa$-symmetry.\foot{The 
last two terms in $\hat \Delta_{\rm F}$ in \rf{22} are equal to $- \ha \r^{ab} [\nabla_a, \nabla_b]$ (see Appendix \ref{2001}).
This fixes the sign of the last term in $\hat \Delta_{\rm F}$ relative to the normal bundle connection in $\nabla_a$.
It agrees with the explicit form of the square of the Dirac operator for the circular solution \rf{13} given in Appendix G of \ci{Beccaria:2025npl}.}
%This sign does not matter for the leading term \rf{24}, but it is important for the next term discussed below.}
%(we suppress the fermionic indices). 
$\r^{ab}$ and $\g^{ij}$ are the antisymmetrized products of the 2d and the 8d Dirac matrices.

To compute \rf{23} we  may use the standard  proper-time representation  % of the determinant of a 2d operator $\Delta$,
\be \la{84}
\log \det \Delta = - \int_{\epsilon}^\infty {ds \ov s}\ {\rm Tr}\, e^{- s \Delta} \ ,
\ee
where $\epsilon \to 0$ is the  2d  UV cutoff.
%Both  operators \rf{21},\rf{22}   have  the form $\hat \Delta = - \nabla^2 - U$, where 
% $U^{ij} = {\cal K}^{ij}$ for the bosons
%and $U = - \fo {\cal R} - \frac{1}{8} \r^{ab} \g^{ij} {\cal F}_{ab}{}^{ij}$ for the fermions.
The heat kernel has the following expansion at small $s$  \ci{Gilkey:1975iq} (here $\s^a=(\uptau,\s)$)
\ba
& {\rm Tr}\, e^{- s ( \hat \Delta + m^2)} = {e^{- s\,  m^2} \ov 4 \pi\, s} \int d^2 \s\, \sqrt{h}\ \Big[ b_0 + s\, b_2 + s^2 \, b_4 + s^3\, b_6 + {\cal O}(s^4) \Big] \ ,%\qquad b_0 = \mathrm 1 \ , \quad  b_1 =  \tfrac{1}{6} {\cal R}  + U 
\la{85} \\
& \qquad \qquad b_0 = \tr\,  \mathrm 1 \ , \qquad \qquad b_2 = \tr\,  \big( \tfrac{1}{6} {\cal R}  -U\big) \ , \la{88}
\ea
where we assumed that $\hat \Delta = - \nabla^2 +  U$
(both operators in  \rf{22}   have  this form).  %   with 
% $U^{ij} =  {\cal K}^{ij}$ for the bosons
%and $U =-  \fo {\cal R}   -  \frac{1}{8} \r^{ab} \g^{ij} {\cal F}_{ab}{}^{ij}$ for the fermions). 
In \rf{88}   the trace is over the components of the fields. The expressions for the  higher Seeley  coefficients 
 $b_4$ and $b_6$ are given in Appendix \ref{2001}.
Then  %for $m \not= 0$  we get 
\ba
\log \det ( \hat \Delta + m^2) =& - {1 \ov 4\pi} \int d^2 \s\, \sqrt{h}\ \Big\{ \big[ \epsilon^{-1} + m^2 \log (\epsilon\, e^{  \gamma_{E}-1}\, m^2)  \big]\ b_0  -  \log (\epsilon\,e^{  \gamma_{E}}\, m^2)\ b_2   \nonumber \\
& \qquad \ \ \ \qquad \ \ \ \qquad \ \ \ + m^{-2}\ b_4 + m^{-4}\ b_6 + {\cal O}(m^{-6}) \Big\}\ , \la{86}
\ea
where $\epsilon\to 0$ is the proper-time   UV cutoff 
 in \rf{84}    and $\gamma_{E}$ is the Euler constant.
%The terms with the inverse powers of $m$ in \rf{86} apply only to the levels with $n \not= 0$, since $m_0=0$.
%Thus $b_0$ and $b_2$ multiply the quadratic ($1/\epsilon$) and the logarithmic ($\log \epsilon$) 2d UV divergences.
%The same divergences are present in the term with $n=0$.

In the combination that enters \rf{23} the UV divergences cancel. Indeed, 
for the operators \rf{22} we have (see Appendix \ref{2001})
\be \la{119}
b_{p,\rm tot}=b_p (\hat \Delta_{\rm B}) - \ha\, b_p (\hat \Delta_{\rm F})    \ , \qquad \qquad 
b_{0,\rm tot} = 8 - 8 = 0 \ , \qquad \qquad
b_{2,\rm tot}= {\cal R} \ .
\ee
%Thus the terms with $b_0$ cancel for each $n$ due to the equal numbers of the bosonic and the fermionic degrees of freedom.
While    $b_2$ does not cancel  it is  the same for all $n=0, \pm 1, ...$.\foot{This  universal  expression 
$b_{2,\rm tot}= {\cal R}$
is found  for the   type II  GS   string  (i.e. level $n=0$ modes) 
both  in flat and curved    space  \ci{Drukker:2000ep,Giombi:2020mhz}.}
  % for a given $n$.
%However, the coefficient of $\log \epsilon$ is the same for all $n$, so that
Thus  the total logarithmic divergence in \rf{86}  is proportional to
\be \la{87}
\sum_{n=-\infty}^{\infty} 1 = 1 + 2\, {\ze} (0) = 0 \ ,
\ee
where the sum over the KK levels is defined as usual by the Riemann $\zeta$-function ${\ze} $.
This is what should be expected, since the 2d fields here are the modes of the fields of a 3d theory,
which has no logarithmic divergences at one loop.\foot{The same cancellation   mechanism applies  to other M2 brane observables 
at 1-loop order, see, e.g., \ci{Giombi:2023vzu,Seibold:2024oyr}.  If the sum over $n$ is done before the cutoff $\epsilon$ in \rf{84} is removed,
one finds instead a power divergence proportional to $R_{11}\, \epsilon^{-1/2} \int d^2 \s\, \sqrt{h}\, {\cal R}$.
This is the linear divergence of the 3d theory.
It is absent in the prescription \rf{87} and vanishes for the cylinder world sheet.}

Let us split \rf{23} into the contribution $\G^{(0)}_1$  of the level $n=0$ and the contribution of the KK levels with $n \not= 0$,
\ba
& \G_1 = \G^{(0)}_1 +  \G'_1 \ , \qquad 
 \qquad \qquad  \G'_1 = \sum_{n=1}^{\infty} \big( \log \det \Delta_{\rm B} - \ha \log \det \Delta_{\rm F}\big) \ . \la{121}
\ea
Here $\G^{(0)}_1$ is the 1-loop effective action of the  10d type IIA GS string.  %It does not depend on $R_{11}$.
%Since the operators $\hat \Delta_{\rm B}$ and $\hat \Delta_{\rm F}$ are massless,
 On  general grounds,   it   could  be  a non-local functional of the classical solution $X^m(\uptau,\s)$.
 However,   it should be trivial, both in the bosonic Nambu  string  and  the GS  string in the case of flat target space. 
 Indeed, the  1-loop   partition function  of the Nambu action  expanded  near a  classical  solution 
  is equivalent to that of the Polyakov string \ci{Fradkin:1982ge}  which is trivial in the critical dimension 
  (here we  consider cylinder topology). Equivalently, the on-shell effective   action should be gauge-independent, but   choosing a 
   physical (light-cone)   gauge the theory becomes  free,  
    with  the exact spectrum   not receiving non-trivial quantum corrections.\foot{Beyond 1-loop   order  maintaining this equivalence 
    to the  free theory or, equivalently,  
    integrability  of the string theory  requires a special choice of the regularization or the addition of special  local higher-derivative 
     counterterms.
    This is seen on  the example of the S-matrix \ci{Dubovsky:2012sh} of the transverse fluctuations of a long string in flat space computed in the static gauge  %.
%Starting with the Nambu action and using, \eg the dimensional regularization, one may need to add local higher-derivative counterterms
%in order to preserve the integrability, \ie to reproduce the trivial  S-matrix found in the light-cone gauge
  \ci{Conkey:2016qju,Beccaria:2025xry}.
  At 1-loop  order the only possible local counterterm  of right dimension  is proportional to the 2d  curvature 
  (on a classical solution,  $h^{ab} K^i_{ab} =0$ and ${\cal K}^{ii} = - {\cal R}$),  but  $\int d^2 \s\, \sqrt{h}\, {\cal R}=4\pi \chi$ 
  is a topological invariant (furthermore, the Euler number $\chi$ vanishes for the cylinder world sheet).}

  %  Local terms of higher dimension, like $\a' \int d^2 \s\, \sqrt{h}\, \If$ with a numerical coefficient that does not depend on $R_{11}$, may appear starting from the 2-loop order.
%Such a term would give a correction of order $\gs^0\, J^{-1}$ to $\a' E^2$.
%The possibility of such counterterms should thus be taken into account in the comparison beyond the leading order in $1/J$.}

Note that the   contribution of the terms with $\log m^2$ in \rf{86}  % are artifacts of the separation of $m^2$ in \rf{85}   and the 
% large mass expansion. Their   contribution 
 is trivial:  computing $b_2$  for the  operators with  mass   terms 
  in \rf{21}  one finds that $m^2_n$ terms  in $b_{2,\rm tot}$  cancel, i.e. we get the same result as in \rf{119}.\foot{This
   can also be seen directly from \rf{86}:  using that ${\ze} (0) = - \ha$ and ${\ze} '(0) = - \ha \log 2\pi$ one gets 
$
\sum_{n \not= 0} \log  m_n^2  = 2\, {\ze} (0)\, \log ( R_{11}^{-2} ) - 4\, {\ze} '(0) =  2 \log ( 2 \pi R_{11}) .$
This is multiplied by $b_{2,\rm tot}= {\cal R}$   which gives  trivial contribution on a cylinder. 
Note that  for  a compact world sheet  like a disk 
this  would give $e^{- \G_1} \sim R_{11}^{- \chi} \sim \gs^{- \chi}$
(cf. \ci{Giombi:2020mhz}).} %{\bf V2}%

The leading dependence of $\G'_1$ on $R_{11}$ comes from the term with the total coefficient 
$b_{4}$ in \rf{86}. Its  value is  computed in Appendix \ref{2001}, up to a total derivative (see \rf{77})
\be 
b_{4,\rm tot}= \If \ , \qquad \qquad     \If \equiv \ha\, {\cal K}^{ij} {\cal K}^{ij} - \fo\, {\cal F}_{ab}{}^{ij} {\cal F}^{ab\, ij} \ . \la{25}
\ee
It   does not depend  on $n$ so  the sum over the $n\not=0$  KK levels   gives 
\ba 
 \G'_1 = & -\tfrac{1}{4\pi}  {{\ze} (2)\, R_{11}^2 } \int d^2 \s\, \sqrt{h}\ \If + {\cal O}(R_{11}^4) \ , \qquad \qquad \ \ \ \ 
  \la{24}  \\
  &\qquad  \sum_{n=1}^\infty   m_n^{-2} = R_{11}^2 \sum_{n=1}^\infty \tfrac{1}{n^2} = {\ze} (2)\, R_{11}^2 \  . \la{205}
\ea
The expression \rf{24}  applies to any smooth classical M2 brane solution of the form \rf{5},\rf{6}.
%v2
Its generalization to an M2 brane in \adsm is given in Appendix \ref{2010}.

It is the first term of a derivative expansion, valid when the KK mass $\sim R_{11}^{-1}= \gs^{-1}\a'^{-1/2}$
is large compared to the scale of the second fundamental form $K^i_{ab}$ of the world sheet.
For the circular string, for which the induced metric is flat, this is the condition $\jJ = \gs^{-2} J \gg 1$.\foot{Let us mention  that similar sums over KK modes 
appear in the discussion of  1-loop  $R^4$ corrections (or  related scattering amplitudes)  in 11d supergravity.
The usual Seeley coefficient expansion as above captures the terms with positive powers of $\gs$,
\ie the string loop corrections \ci{Russo:1997mk},
while applying a Poisson resummation gives similar terms in the tree-level 10d action \ci{Green:1997as}.
 The  latter  come from terms that are singular at small $R_{11}$ and 
are found by replacing the sum over the KK levels by the sum over the windings of the loop around the circle
\ci{Green:1997as,Herderschee:2026ygp}.
The  winding sum converges for the terms with up to eight derivatives and gives the tree-level string term proportional to ${\ze}(3)\, R_{11}^{-3}$.
In the present M2 brane  case with 3d  world volume 
 the term with $b_{2k,\rm tot}$ is proportional to ${\ze}(3-2k)\, R_{11}^{2k-2}$, so that the winding sum converges only for $k=0$.
The corresponding term, proportional to ${\ze}(3)\, R_{11}^{-2} \int d^2 \s \sqrt{h}\ b_{0,\rm tot}$, would be of order $\gs^{-2}$, but it vanishes according to \rf{119}.
For $k \geq 2$ the winding sum diverges and is defined by the analytic continuation.
It is then equal to the sum over the KK levels, as follows from the relation
$\Gamma (k-1)\, {\ze}(2k-2) = \pi^{2k - 5/2}\, \Gamma (\tfrac32 - k)\, {\ze}(3-2k)$,
which is the functional equation for the Riemann $\ze$-function.
Thus for $k \geq 2$ the convergent representation is the sum over the KK levels used in \rf{24}.}

Let us  consider a stationary  $X^m$  solution, for which the integrand in \rf{24} does not depend on $\uptau$.
Then $\Gamma_1'={\rm E}_1 \int d\uptau$   and   converting to Minkowski  signature  and using that $X^0=\kappa \uptau$ 
we get the 1-loop correction to the target-space energy as  (cf. \rf{15},\rf{16}) 
% the corresponding 1-loop correction to the energy of  this  solution
%Then  $\Gamma_1'={E}_1 \int dt$ with $t = \kappa \uptau$, where the correction ${E}_1$ to the energy is defined at fixed values of the angular momenta
%to the first order, the correction to the energy at fixed charges is minus the correction to the Lagrangian on the classical solution).
%Converting to Minkowski signature we get
\be \la{27}
{E}_1 ={\kappa}^{-1}      {\rm E}_1\ , \qquad \qquad  
   {\rm E}_1=  - \tfrac{1}{4\pi} {{\ze} (2)\, R_{11}^2 } \int_0^{2\pi} d \s\ \sqrt{-h}\ \If \ , \qquad \qquad R_{11}^2 = \gs^2 \a' \ .
\ee
The  local  invariant  $\If$ in \rf{25}  can be written more explicitly in terms of $X^m$ 
 in the parametrization \rf{9},\rf{10}, which exists for any regular solution.
Let $\s^\pm = \uptau \pm \s$, $\del_\pm = \ha (\del_\uptau \pm \del_\s)$, so that $ds^2 = - e^{2\rho } d\s^+ d\s^-$.
Then $K^i_{+-} = {\rm n}_i^m\, \del_+ \del_- X^m =0$ due to the equations of motion in \rf{10}, and \rf{20},\rf{25} give
\be \la{28}
\If = 32\, e^{-8 \rho }\,  K^i_{++} K^i_{++} \,  K^j_{--} K^j_{--}  \ .
\ee
The structure $( K^i_{++} K^i_{--})^2$, which is present separately in ${\cal K}^{ij} {\cal K}^{ij}$ and in ${\cal F}_{ab}{}^{ij} {\cal F}^{ab\, ij}$, cancels.
The term \rf{28} vanishes if the string solution  has only left-moving or only right-moving excitations.\foot{This  should be a consequence of underlying supersymmetry  and 
 is consistent with the absence of  quantum corrections to the masses of the BPS states.}
The vector $\del_\pm^2 X^M$ differs from its normal part by a term proportional to $\del_\pm X^M$, which is null due to \rf{9}.
Thus $K^i_{\pm\pm} K^i_{\pm\pm} = \del_\pm^2 X^m\, \del_\pm^2 X^m$, and using \rf{10} we get ($m$,$k$,$p$ =$1, ...,9$) 
\be \la{29}
\sqrt{-h}\ \If = 32\ { (\del_+^2 X^m\, \del_+^2 X^m)\, (\del_-^2 X^k\, \del_-^2 X^k) \ov (X'^p X'^p)^3 } \ .
\ee
For the circular solution \rf{13},\rf{14}  we have $\del_\pm^2 X^m \del_\pm^2 X^m = \fo \kappa^2$ and $X'^m X'^m = \ha \kappa^2$,
so that $\sqrt{-h}\, \If = 16 \kappa^{-2}$ and
\be \la{30}
{\rm E}_1 = - \tfrac{1}{4\pi} {{\ze} (2) R_{11}^2 }\cdot 2 \pi \cdot 16  \kappa^{-2}
%= - {8\, {\ze} (2)\, R_{11}^2 \ov \kappa^3} 
= - \, 2\, {\ze} (2)\, \gs^2 {J}^{-1}  \ .
\ee
This is the leading term in \rf{16}, which was found in \ci{Beccaria:2025npl} from the explicit characteristic frequencies.
The higher terms in \rf{16} correspond to local terms of higher order in derivatives  in \rf{24}   (with
 the coefficients ${\ze} (6) R_{11}^6$, etc., see below).  

As another example, consider the circular string \rf{54}  with extra  winding on a circle of radius $R$. In this case we have 
$
\del_\pm^2 X^m\, \del_\pm^2 X^m = {\rm a}^2  , \   X'^m X'^m = R^2 + 2\, {\rm a}^2 .$
Then \rf{29} and \rf{27} give
\be \la{56}
\sqrt{-h}\ \If = {32\, {\rm a}^4 \ov (R^2 + 2 {\rm a}^2)^{3}} \ , \qquad \qquad
{\rm E}_1 = - {16\, {\ze} (2)\, R_{11}^2\, {\rm a}^4 \ov \, (R^2 + 2 {\rm a}^2)^{3}} \ .
\ee
The  quantum correction to the mass  of the corresponding  string  state is then 
a function of $J$ and ${\rm r}= { R\ov \sqrt {\a'}}$. Using that 
  $E=E_0 + E_1 + ...= \kappa^{-1} ( \a'^{-1}\kappa^2  + {\rm E}_{1}+ ...)$    we get  %squared is
\be \la{57}
E^2= E_0^2 +  \Delta M^2 \ , \qquad \qquad 
\a'\, \Delta M^2 = 2\, \a' E_0\, {E}_1 + ... = - 32\, {\ze} (2)\, \gs^2\ {J^2 \ov ({\rm r}^2 + 2 J)^3} + ... \ .
\ee
For ${\rm r}=0$ this reduces to  the  leading quantum  term   in \rf{17}.
% For ${\rm r} \not= 0$ it is a function of the two parameters $J$ and ${\rm r}$.

 Let us now  consider   the next term in the  expansion of the effective action $\Gamma_1$ in 
 \rf{23}  in powers of $R_{11}$.
It comes from the term with $b_6$ in \rf{86}, and the corresponding sum over the KK levels is 
\be \la{109}
\ha \sum_{n \not= 0} m_n^{-4} =  {\ze} (4)\, R_{11}^4 \ , \qquad \qquad 
\ze(4)= \sum_{n=1}^\infty  n^{-4} =\tfrac{\pi^4}{90} \ . 
\ee
Then \rf{24} is extended to (cf. \rf{119})
\ba
 \G'_1 = - \tfrac{1}{4\pi} {{\ze} (2)\, R_{11}^2 } \int d^2 \s\, \sqrt{h}\ \If
-  \tfrac{1}{4\pi}  {{\ze} (4)\, R_{11}^4 } \int d^2 \s\, \sqrt{h}\ {\cal I}_6 + {\cal O}(R_{11}^6) \ , \la{110}  \qquad \qquad  b_{6,\rm tot} = {\cal I}_6 % \equiv b_6 \big|_{\rm B} - \ha\, b_6 \big|_{\rm F}
 \ . 
\ea
Using the general expression for $b_6$ \ci{Gilkey:1975iq} (see Appendix \ref{2001}) we find, up to a total derivative,
\ba
{\cal I}_6 &= \tfrac{1}{6}\, {\cal K}^{ij} {\cal K}^{jk} {\cal K}^{ki} + \tfrac{1}{12}\, {\cal R}\, {\cal K}^{ij} {\cal K}^{ij}
- \tfrac{1}{12}\, \nabla_a {\cal K}^{ij}\, \nabla^a {\cal K}^{ij} \nonumber \\
& \ \ \ - \tfrac{1}{12}\, {\cal K}^{ij}\, {\cal F}_{ab}{}^{ik} {\cal F}^{ab\, jk} - \tfrac{1}{24}\, {\cal R}\, {\cal F}_{ab}{}^{ij} {\cal F}^{ab\, ij}
+ \tfrac{1}{24}\, \nabla_c {\cal F}_{ab}{}^{ij}\, \nabla^c {\cal F}^{ab\, ij} \ . \la{112}
\ea
%where ${\cal R} = - {\cal K}^{ii}$.
As in the case of $\If$, the terms that depend only on the curvature ${\cal R}= - {\cal K}^{ii}$ of the world-sheet metric cancel between the bosons and the fermions.

In the conformally flat parametrization of  2d metric  \rf{9} the only non-zero components of $\nabla_c K^i_{ab}$ are $\nabla_+ K^i_{++}$ and $\nabla_- K^i_{--}$,
as follows from the Codazzi equation $\nabla_c K^i_{ab} = \nabla_a K^i_{cb}$ and $K^i_{+-}=0$.
Then \rf{112} takes the form
\ba
{\cal I}_6 &= \tfrac{64}{3}\, e^{-10 \rho}\,  K^i_{++} \nabla_+ K^i_{++} \, K^j_{--} \nabla_- K^j_{--}    + \tfrac{128}{3}\, e^{-12 \rho}\,  K^i_{++} K^i_{++} \,  K^j_{--} K^j_{--} \,  K^k_{++} K^k_{--}  \ . \la{113}
\ea
The structure $( K^i_{++} K^i_{--})^3$, which is present in the separate terms in \rf{112}, cancels.
Like $\If$ in \rf{28}, the expression \rf{113} vanishes if the string solution  has only left-moving or only right-moving excitations.

It turns out   that ${\cal I}_6$ is actually  a total derivative on any classical solution.
Indeed, $K^i_{++} K^i_{++} = \del_+^2 X^m\, \del_+^2 X^m$ depends only on $\s^+$ and $K^i_{--} K^i_{--}$ depends only on $\s^-$.
We also have
\be \la{114}
K^i_{\pm\pm} \nabla_\pm K^i_{\pm\pm} = \ha\, e^{8 \rho}\, \del_\pm \big( e^{- 8 \rho}\, K^i_{\pm\pm} K^i_{\pm\pm} \big) \ , \qquad \qquad
\del_+ \del_- \rho = - e^{- 2 \rho}\, K^i_{++} K^i_{--} \ ,
\ee
where the second relation is  ${\cal R} = - {\cal K}^{ii}$  for the conformally flat metric.
Using this  in \rf{113} we get
\be \la{115}
\sqrt{-h}\ {\cal I}_6 = \tfrac{16}{3}\ \del_+ \big[  K^i_{++} K^i_{++} \ \del_- \big( e^{- 8 \rho}\, K^j_{--} K^j_{--} \big) \big] \ .
\ee
Thus the first subleading term of order $R_{11}^4$ in \rf{110} vanishes for any classical solution of the form \rf{5},\rf{6}. Then 
 the 1-loop energy ${E}_1$ of a stationary solution has no term proportional to ${\ze} (4)\, \gs^4$.
This explains the absence of the term ${\ze} (4)\, {\jJ}^{-2}$ in the expansion \rf{16} for the circular solution, and shows that this is a general property.
%{\bf V2}% begin: order gs^4 after (115)
%v1 In particular, there is no correction of order $\gs^4$ to the mass  in  \rf{57}.
In particular, there is no 1-loop M2 brane correction of order $\gs^4$ to the mass in \rf{57}.

The 2-loop M2  correction  $\mre _2$  and the term $\mre _1^2$ in \rf{178} contribute at the order $\gs^4 J^{-3}$.
For the circular string this gives a prediction for the string theory:
%The real part of
 the genus-2 correction to the mass of this state should  have  no term of order $\gs^4 J^{-2}$, so that its leading term at large $J$ is of order $\gs^4 J^{-3}$.
 The coefficient of this term is found in Appendix \ref{2006}: according to \rf{336}, it is $- 66\, {\ze}(4)$.
 
%{\bf V2}% end

The relation \rf{115} is a non-trivial consequence of the particular values of the coefficients in \rf{112}.

We believe this is again a consequence of underlying supersymmetry of the M2 brane action.\foot{There is an analogy with the 1-loop effective action of the maximally supersymmetric Yang-Mills theory
in a constant abelian background $F$, which is found by integrating out the fields of mass $m$.
Its expansion in $m^{-1}$ starts with the $F^4$ term and has no $F^6$ term.
For example, the term $v^6 r^{-11}$  ($r \sim m$) is absent in the 1-loop interaction  potential between 
two D0-branes with relative velocity $v\sim F_{0i}$ \ci{Becker:1997xw}.
The $F^6$ term appears at two loops, with a coefficient that is fixed by supersymmetry \ci{Paban:1998qy,Buchbinder:2001ui}.
In this analogy the role of $F$ as the basic covariant quantity in the fluctuation operators
is played by the second fundamental form $K^i_{ab}$.
The first derivatives $\del_a X^i$, which correspond to $F$ under the T-duality (see the end of Appendix \ref{2002}),
enter only through the induced metric.
Then the term $\If \sim K^4$ in \rf{24} is the analog of the $F^4$ term, and ${\cal I}_6 \sim K^6$ in \rf{110} is the analog of the $F^6$ term.
Similarly, the term of order $\gs^4$ is absent at one loop and appears at two loops (see Appendix \ref{2006}).}
It is natural to conjecture that all terms of order ${\ze} (4k)\, R_{11}^{4k}$ in the expansion of $\G_1$ vanish for a general classical solution,
so that this expansion has the same form as \rf{16}, \ie contains only the terms ${\ze} (4r-2)\, R_{11}^{4r-2}$.
The first correction to the local functional \rf{24} is then of order ${\ze} (6)\, R_{11}^6$ as was found in the special   case of 
the circular solution  \rf{16}. 
For an M2 brane in \adsm the corresponding term of order $\ze(4)\, k^{-4}$ does not vanish (see Appendix \ref{2010}).

Let us note that each term of the above  large mass expansion is real.
The exact 1-loop energy of a stationary solution could have an imaginary part only if 
some of the frequencies in \rf{12} were complex, \ie if the solution were unstable.
For the circular solution \rf{13},\rf{14} all frequencies are real for ${\jJ} > 2$,   and 
the instability at ${\jJ} < 2$ is not visible in the expansion in $1/{\jJ}$.
%and is not related to the decay of the string state in the string perturbation theory, which happens at any small $\gs$.

The imaginary part of the genus-one mass shift found in section \ref{1009} has thus no counterpart in the world-volume loop expansion near a stable solution.
In the M2 brane description it comes from the coupling to the 11d supergravity fields.
The rate of the classical radiation of these fields by the wrapped M2 brane is equal to the rate of the classical radiation of the NS-NS fields by the string,
and it reproduces the imaginary part \rf{52},\rf{507} (see Appendix \ref{2008}).

%%%%%%%%%%%%%%%%%%%%%%%%%%%%%%%%%%%%%%%%%%%%%%%%%%%%%%%%%%%%%%%%%%%%%%%%%%%%%%%
\section{1-loop  order $\gs^2$  mass shift  for    type IIA string states \la{1003}}

Let us now  compare the above  results to   order $\gs^2$  correction to masses
of  string states with large quantum numbers  coming from 2-point 
torus diagram in 10d  type IIA   string theory. 

\subsection{Mass shift from the torus two-point function}

We are interested in the string states that have a semiclassical description, \ie in heavy strings at   level $N\gg1 $ or  with  large spin $J$.
For such a state the torus correction to the mass should be the
same as the order $\gs^2$  correction  to the energy of the corresponding classical solution.

Let us first recall how the correction to the mass of a string state is related to its two-point amplitude.
Near the mass shell the propagator of a state of mass $M$ has the form $[ k^2 + M^2 + \Sigma(k) ]^{-1}$, where $k$ is the momentum and $\Sigma$ is the self-energy.
The position of the pole is then shifted to $k^2 = - M^2 - \Delta M^2$, where to the leading order
\be \la{91}
\Delta M^2 = \Sigma (k) \Big|_{k^2 = - M^2} \ .
\ee
In string perturbation theory the leading term in $\Sigma$ is of order $\gs^2$
and is given by the genus-one (torus) amplitude with two vertex operators of the state, with the momenta $k$ and $-k$, taken on the mass shell (see   Fig. \ref{1101}). 

Let $V(z,\bar z)$ be the vertex operator of the state, normalized so that the state has unit norm.
On the torus one has to integrate over the modulus 
$\tau$ and over the positions $z_1$, $z_2$ of the two operators.
%The torus is invariant under the translations of $z$.
%This symmetry plays here the same role as the M\"obius symmetry on the sphere:
The correlator depends only on $z \equiv z_1 - z_2$, and the  translational symmetry 
(which plays here the same role as the M\"obius symmetry on the sphere)
 can be used to fix the position of one of the operators, e.g.   $z_2 = 0$.
As a result, the mass shift is given by  (see,  e.g., \ci{DHoker:1988pdl})
\be \la{92}
\a'\, \Delta M^2 = - 8 \pi^3\, \gs^2 \int_\cF d^2 \tau\ \mu(\tau) \int_\Sigma d^2 z\ \big\langle V(z)\ V^*(0) \big\rangle_\tau \ , \qquad \qquad \mu(\tau) = \tau_2^{-5} \ .
\ee
Here $\cF$ is the fundamental domain of the modular group, $d^2\tau = d\tau_1 d\tau_2$, $\Sigma$ is the torus,
%$d^2 z = d ({\rm Re}\, z)\, d ({\rm Im}\, z)$, 
and $V^*$ is the vertex operator of the conjugate state with the momentum $-k$.
$\langle ... \rangle_\tau$ is the correlator of the world-sheet fields on the torus
(summed over the spin structures in the NSR   formalism).\foot{ 
For the  10d  type II string  the non-zero-mode parts of the partition functions of the world-sheet fields cancel after the sum over the spin structures,
and the measure $\mu(\tau) = \tau_2^{-5}$ is the contribution of the zero modes of the 10 coordinates.}
The overall coefficient in \rf{92} is the normalization of the torus amplitude relative to the tree-level one  (see section \ref{1006}).

The integral over $\tau$ in \rf{92} diverges at large $\tau_2$ % for a massive state, 
which reflects the fact that the massive  state is unstable.
It is defined by an analytic continuation \ci{Marcus:1988vs,Witten:2013pra,Sen:2016gqt}, which gives it an imaginary part.
The mass shifts of massive string states were computed in this way for low levels \ci{Sundborg:1988ai,Amano:1988ht,Marcus:1988vs},
and recently for the states of the leading Regge trajectory up to the level 10 using a numerical method \ci{Manschot:2024prc,Bianchi:2026wts}.
The imaginary parts, \ie the decay rates, were studied for the states with large spin in \ci{Iengo:2002tf,Chialva:2003hg,Chialva:2004xm,Iengo:2006gm}.

The state that corresponds to the circular solution \rf{13} belongs to the NS-NS sector of the type II string.
Its vertex operator is the product of the left-moving and right-moving factors \ci{Chialva:2003hg}.
Both vertex operators  in  \rf{92} are taken in the zero picture, with  the left-moving factor   being \ci{Bianchi:2026wts}
\ba
& V_{0} = \Big[ (\zeta \cdot \del X)^{N+1} - i\, k \cdot \psi\ \zeta \cdot \psi\ (\zeta \cdot \del X)^{N} + N\ \zeta \cdot \psi\ \zeta \cdot \del \psi\ (\zeta \cdot \del X)^{N-1} \Big]\, e^{i k \cdot X} \ , \la{33} \\
& \qquad \qquad \zeta \cdot \zeta = \zeta \cdot k =0 \ , \qquad \qquad \a' M^2 = - \a' k^2 = 4 N \ . \la{31}
\ea
Here $X^\mu$ and $\psi^\mu$ are the world-sheet bosons and fermions, $\del = \del_z$, $\zeta_\mu$ is a complex null polarization vector
and $N=1,2,...$ is the level  ($N=0$ is  the massless one).\foot{
We omit the overall constant factor in \rf{33}, which is fixed by the condition that the state has unit norm.}

The right-moving factor is the same with $\del \to \bar \del$, $\psi \to \tilde \psi$ and $\zeta \to \tilde \zeta$.
The left-moving factor carries $N+1$ units of the angular momentum in the plane defined by $\zeta$.
For the circular string the vectors $\zeta$ and $\tilde \zeta$ lie in two orthogonal planes, $\zeta \cdot \tilde \zeta = \zeta \cdot \tilde \zeta^* =0$.
Then the left-moving and the right-moving modes rotate in the two different planes as in \rf{13}, and the state has\foot{For
$N>1$ this state is not in one irreducible representation of the massive little group $SO(9)$.
For a degenerate level the self-energy in \rf{91} is a matrix, and the mass shifts are its eigenvalues.
The two-point function \rf{92} gives its diagonal matrix element in the circular string state.
This diagonal self-energy is the quantity that we compare with the energy of the classical solution, which describes a superposition of the eigenstates.
For the states of the same level and spins discussed in the footnote below \rf{317}
the eigenvalues that dominate this superposition (${\rm j} \sim \sqrt{N}$)
differ from the diagonal matrix element only at the relative order $N^{-1}$.
Assuming that the same applies to the mixing with other states of the level
%v2
 (cf. \ci{Das:2026rqz}),
the leading term at large $N$ is also the shift of an individual pole.}
%We expect this to be the case, but it has not been shown.}
\be \la{32}
J_1=J_2=J= N+1 \ , \qquad \qquad \a' M^2 = 4 N = 4 (J-1) \ .
\ee
%%%%%%%%%%%
Our aim is to find the  mass shift \rf{2} of this state at large $N$ and to compare its real part  with the M2 brane prediction \rf{1}.
%We shall proceed in the following steps.
%(i) We find the correlator in \rf{92} for the state \rf{33},\rf{32} and explain the normalization of \rf{92} (section \ref{1006}).

 We do not know a direct method of evaluating the real part of the resulting modular integral \rf{92} analytically at large $N$.
The trick that we shall use is to consider the ``collision limit''  $z\to 0$ 
   of  the  integral over $z$, \ie the contribution of the region where the two vertex operators approach each other.
At large $N$ this region gives a sharply peaked contribution that can be found explicitly.
We shall see that it gives precisely the M2 brane result \rf{1} (section \ref{1007}).
%The same is true for the generalization of the circular string that also winds a circle.

%We do not have a proof that the collision limit gives the complete leading term at large $N$.
To test   that the collision limit   captures 
 the complete leading term at large $N$     
  we will evaluate the two-point function in  \rf{92} numerically up to $N=100$ (Appendix \ref{2003}).
Below  we  will  find also  the leading  large $N$  term of the imaginary part of \rf{92}  
 (section \ref{1009}).

\subsection{Two-point function of the circular string state \la{1006}}

The torus two-point functions of the states like 
 \rf{33} were found in \ci{Bianchi:2026wts} (see also \ci{Chialva:2003hg}).
Here we review this computation for the polarizations that correspond to the circular string. %and then explain the normalization.

After the sum over the spin structures the contributions of the first two terms in the  brackets in   \rf{33} vanish.
The fermionic correlator in the contribution of the third term is a constant that cancels against the non-zero-mode part of the partition function.
The remaining bosonic correlator contains  %two kinds of factors.
the ``plane-wave''  $\langle e^{ikX(z)}  e^{-ik X(0)}\rangle$
 factor  $[\chi(z,\tau)]^{4N}$ where 
\be \la{34}
\chi(z,\tau) = e^{- \pi \tau_2^{-1}({\rm Im}\, z)^2}\, \Big| {\theta_1(z|\tau) \ov \theta_1'(0|\tau)}\Big| \ , 
\ee
where $\theta_1$ is the Jacobi theta function.
Each contraction of $\zeta \cdot \del X$ in one operator with $\zeta^* \cdot \del X$ in the other gives the factor
\be \la{35}
{\cal P}(z,\tau) \equiv - 2\, \del_z^2 \ln \chi(z,\tau) = \wp(z|\tau) + \tfrac{1}{3} \pi^2\, \hat {\cal E}_2(\tau) \ , \qquad \qquad \hat {\cal E}_2 = {\cal E}_2 - \te {3 \ov \pi }\tau^{-1}_2\ .
\ee
Here  $\wp$ is the Weierstrass function and ${\cal E}_2$ is the second Eisenstein series, so that ${\cal P} \to z^{-2}$ for $z \to 0$.
The contractions of the left-moving $\del X$ with the right-moving $\bar \del X$, which on the torus are due to the zero mode,
are proportional to $\zeta \cdot \tilde \zeta$ or $\zeta \cdot \tilde \zeta^*$ and are absent for the circular string state.
There are $N-1$ contractions of the factors $\zeta \cdot \del X$ in the third term in \rf{33} in each of the left-moving and the right-moving sectors.  As a result,\foot{The factor $N^2$ is the product of $N^4$ from the coefficient of the third term in \rf{33}
in the two sectors of the two operators, of $[(N-1)!]^2$ from the number of contractions,
and of $(N!)^{-2}$ from the normalization of the state.} 
%Taking into account the coefficient $N$ of this term and the norm of the state, one finds
\be \la{93}
\big\langle V(z)\ V^*(0) \big\rangle_\tau = N^2\ \big[\chi(z,\tau)\big]^{4 N}\ \big| {\cal P}(z,\tau)\big|^{2 (N-1)} \ .
\ee
Then \rf{92} gives
\ba
& \a'\, \Delta M^2 = - 8 \pi^3\, \gs^2\, N^2\, {\cal M}_N \ , \la{37} \qquad \qquad   {\cal M}_N = \int_\cF {d^2 \tau \ov \tau_2^5} \int_\Sigma d^2 z\ \big[\chi(z,\tau)\big]^{4 N}\ \big| {\cal P}(z,\tau)\big|^{2 (N-1)} \ . 
\ea
Let us now  comment on  the  factor $- 8 \pi^3 \gs^2$ in \rf{92}. %  and $N^2$ in \rf{37}.
Consider  the four-point amplitude of the massless states,
which has the same kinematic prefactor at the tree  and 1-loop order % level and at genus one,
\ba
& {\cal A} = {\rm C}\, \rK_{\rm L} \rK_{\rm R}\, \Big[ \cT(\tis,\tit,\tiu) + 2 \pi\, \gs^2 \int_{\cF} {d^2 \tau \ov \tau_2^2}\ F(\tis,\tit,\tiu\, |\, \tau) + {\cal O}(\gs^4)\Big] \ , \la{38}\\
& \cT = - { \G(-\tis)\, \G(-\tit)\, \G(-\tiu) \ov \G(1+\tis)\, \G(1+\tit)\, \G(1+\tiu)} \ , \qquad \qquad
F = \int_{\Sigma} \prod_{i=1}^3 {d^2 z_i \ov \tau_2}\ \prod^4_{i<j=1} \big[ \chi(z_{ij},\tau)\big]^{\a' k_i\cdot k_j} \ . \la{39}
\ea
Here $\tis = - \fo \a' (k_1+k_2)^2$, $\tit = - \fo \a' (k_1+k_4)^2$, $\tiu = - \fo \a' (k_1+k_3)^2$ with $\tis+\tit+\tiu=0$,
${\rm C}$ is a normalization constant, $\rK_{\rm L}$ and $\rK_{\rm R}$ are the kinematic factors that depend on the polarizations and the momenta,
$z_i$ are the positions of the 4 vertex operators with $z_4=0$ and $z_{ij}=z_i - z_j$.
The relative coefficient $2\pi \gs^2$ of the two terms   is related to the 
% fixed by the known 
 coefficients of the $R^4$ term in the type II effective action \ci{Green:1997tv,Green:1999pv}.
%Here $\gs$ is the standard string coupling, for which $R_{11}= \gs \ls$.

The massive string states appear as the poles of the tree-level term in \rf{38} at $\tis = N$.
If the mass of a state is shifted as in \rf{91}, the pole is shifted to $\tis = N + \fo \a' \Delta M^2$.
At order $\gs^2$ this gives a double pole, which must be present in the genus-one term,
\be \la{40}
{1 \ov N - \tis + \fo \a' \Delta M^2} = {1 \ov N- \tis} - {\fo\, \a'\, \Delta M^2 \ov (N- \tis)^2} + ... \ .
\ee
Thus $\a' \Delta M^2$ is minus 4 times the ratio of the coefficient of the double pole of the genus-one term to the residue of the tree-level term.
The double pole comes from the region $z_1 \to z_2$, $z_3 \to z_4$ of the integral in \rf{39}, where $F$ reduces to a torus two-point function.

To select the contribution of one state we consider the terms with the highest power of $\tiu$ at the pole.
They are due to the states with the maximal spin at the level $N$, which are  represented by  \rf{33} with $\tilde \zeta = \zeta$.
For these terms we find that  the tree-level and  the 1-loop  terms in the bracket in \rf{38}  contribute respectively 
\be \la{41}
{\rm tree}={\tiu^{2(N-1)} \ov (N!)^2\, (N - \tis)} \ , \qquad \qquad \hbox{1-loop}={2 \pi^3\, \gs^2\ \tiu^{2(N-1)}\, \ov \big[(N-1)!\big]^2\, (N - \tis)^{2}} {\cal M}'_N \ .
\ee
Here ${\cal M}'_N$ is the integral \rf{37} with the additional contributions of the mixed contractions that are present for $\tilde \zeta=\zeta$ \ci{Bianchi:2026wts}.
The ratio gives $\a' \Delta M^2 = - 8 \pi^3 \gs^2 N^2 {\cal M}'_N$. % \ie both factors in \rf{37}.

The states with $\zeta$ and $\tilde \zeta$ in orthogonal planes have the same vertex operators with different polarizations, so that the same normalization  should  apply
 to them  (the norm of the state contains no mixed contractions of $\del X$ with $\bar\del X$).
 This explains the overall normalization in 
    $\a' \Delta M^2 = - 8 \pi^3 \gs^2 N^2 {\cal M}_N$  
   in   \rf{37}.\foot{Note  that at the  level 
$N=1$ all states of the level form one supermultiplet, and \rf{37} with ${\rm Im}\, {\cal M}_1 = \frac{1}{210}$ \ci{Bianchi:2026wts}
gives the decay rate $\varGamma = \frac{2 \pi^3}{105} \gs^2 \a'^{-1/2}$,
which agrees with the one found from the residue of the tree-level amplitude and the two-body phase space.}

\subsection{Large spin expansion:  collision limit \la{1007}}

We are interested in the large $N$ limit of  the expression in \rf{37}.
Let us write the integrand of \rf{37} as $\chi^4\, ( \chi^2 |{\cal P}|)^{2(N-1)}$.
 The function $\chi^2 |{\cal P}|$ is equal to 1 at $z=0$ and has a local maximum there.
The key observation is  that   for large $N$ this gives a sharply peaked contribution of the region near $z=0$, i.e. in the collision limit where the two vertex operators approach each other.
Using the expansions near $z=0$
\ba
\te  \big[\chi(z,\tau)\big]^4 = |z|^4\, \big[ 1 - {2 \pi \ov \tau_2} |z|^2 - \tfrac{2}{3} \pi^2\, {\rm Re} \big( \hat {\cal E}_2(\tau)\, z^2 \big) + {\cal O}(z^4) \big] \ , \quad  \ln \big( \chi^2\, |{\cal P}| \big) = - {\pi \ov \tau_2}\, |z|^2 + {\cal O}(z^4) \ , \la{43}
\ea
we get
\be \la{44}
\big[\chi\big]^{4 N}\, \big| {\cal P}\big|^{2 (N-1)} = |z|^4\, \exp \big( - 2 \pi N\, \tau_2^{-1} |z|^2 \big)\, \big[ 1 + ... \big] \ .
\ee
Thus the contribution of this region comes from $|z|^2 \sim \tau_2N^{-1}$.
The Gaussian integral gives\foot{The corrections in \rf{44} do not change \rf{45} at the relative order $N^{-1}$.
The integrand is $|z|^4 \exp ( - 2 \pi N \tau_2^{-1} |z|^2 )\, |{\rm A}_N(z)|^2$, where ${\rm A}_N$ is holomorphic in $z$ and
$
\log {\rm A}_N = - \tfrac{1}{3} \pi^2\, \hat {\cal E}_2\, z^2
+ \tfrac{1}{18} \pi^4 N\, \big( {\cal E}_4 - \hat {\cal E}_2^2 \big)\, z^4 + ... \ .
$
Here ${\cal E}_4$ is the fourth Eisenstein series.
For $|z|^2 \sim \tau_2 N^{-1}$ both terms are of order $N^{-1}$, and they vanish after the integration over the phase of $z$.
At fixed $\tau$ the right-hand side of \rf{45} is then multiplied by $1 + \delta(\tau)\, N^{-2} + ...$, where
$
\delta = \tfrac{1}{3} \pi^2 \tau_2^2\, \big| \hat {\cal E}_2 \big|^2
+ \tfrac{5}{72} \pi^4 \tau_2^4\, \big| {\cal E}_4 - \hat {\cal E}_2^2 \big|^2 \ .
$
Since $\delta \to \tfrac{17}{6} \pi^2 \tau_2^2$ at large $\tau_2$, this expansion applies only for $\tau_2 \ll N$.
Thus a correction of relative order $N^{-1}$ to \rf{46} may come only from the region $\tau_2 \gtrsim N$,
which is also the origin of the imaginary part (section \ref{1009}).}
\be \la{45}
\int_{\mathbb C} d^2 z\ |z|^4\, \exp \big( - 2 \pi N\, \tau_2^{-1} |z|^2 \big) = { \tau_2^3 \ov 4 \pi^2\, N^3} \ .
\ee
The power of $\tau_2$ is such that the remaining integrand in \rf{37} is the modular invariant measure.
Integrating over the fundamental domain we then get a factor of  its volume, i.e.
\iffa
On the M2 brane side the locality follows from the large mass expansion of the determinants of the KK modes.
On the string side the collision contribution has the same local form in the examples considered here.
A more detailed interpretation of this contribution in terms of the intermediate string states would require an off-shell prescription for the factorization, which we do not attempt.
\fi
\be \la{46}
{\cal M}_N \Big|_{\rm coll} = {1 \ov 4 \pi^2\, N^3} \int_\cF {d^2 \tau \ov \tau_2^2} = {1 \ov 12 \pi\, N^3} \ .
\ee
Then \rf{37} gives
\be \la{47}
\a'\, \Delta M^2 \Big|_{\rm coll} = - {2 \pi^2 \ov 3}\, {\gs^2 \ov N} = - {4\, {\ze} (2)\, \gs^2 \ov N} \ .
\ee
This is the M2 brane result \rf{17} with the semiclassical parameter $J$ identified with the level $N$.
In terms of the spin $J = N+1$ in \rf{32} the two expressions differ at the order $\gs^2 J^{-2}$.
%Since in \rf{32}  one has $N=J-1$, the leading term at large $J$ is $- 4 {\ze} (2) \gs^2 J^{-1}$.

Thus the collision limit of the  torus integral gives the  $J^{-1}$ 
coefficient predicted by the M2 brane semiclassical result \rf{17}.
The number ${\ze} (2)$ appears here as $\frac{\pi}{2}$ times the volume of the 
fundamental domain $\cF$.
On the M2 brane side it comes from the sum $\sum_n n^{-2}$ over the KK levels.

%Let us comment on the meaning of this contribution.
Let us note that the  region $z \to 0$ is a boundary of the moduli space of the torus with two punctures
where the 2-point amplitude  factorizes  into  sum of 3-point functions times    tadpoles. 
The terms that would correspond 
 to the  vacuum amplitude and to the tadpoles of the massless states are singular at $z=0$
 but they 
 vanish by supersymmetry: after the sum over the spin structures the integrand behaves as $|z|^4$.\foot{Near $z=0$ the product of the two weight  $(1,1)$ vertex operators 
can be expanded in operators $O_h$ of the weights $(h,h)$ that carry zero momentum,
$V(z,\bar z)\, V^*(0) = \sum_h C_h\, |z|^{2h-4}\, O_h(0)$.
The two-point function on the torus is then $\sum_h C_h\, |z|^{2h-4}\, \langle O_h \rangle_\tau$.
The term with $h=0$ is the contribution of the identity operator.
Its coefficient $C_0$ is the norm of the state, and $\langle 1 \rangle_\tau$ is the partition function on the torus,
so that this term is the product of the tree-level two-point function and the torus vacuum amplitude.
In the bosonic string it corresponds to the factorization on the tachyon at zero momentum.
In the type II string there is no such physical state: the term $|z|^{-4}$ cancels in the sum over the spin structures, \ie it vanishes together with the vacuum amplitude.
The terms with $h=1$ are the contributions of the massless states at zero momentum, \ie correspond to  the factorization on the massless pole.
They are proportional to $|z|^{-2}$ times the torus one-point functions  of the massless fields, which also vanish.
For the two-point function \rf{93} all terms up to the order $|z|^{2}$ are absent, and the expansion starts with $|z|^4$.}
The collision limit isolates the remaining regular short-distance contribution.
% which is not constrained in this way.
Its coefficient has the form similar to the one  for a local term in a genus-one effective action:
it is proportional to the volume of the modular region $\cF$, like  the coefficient of the $R^4$ term.

The computation above  does not show
 that \rf{46} is the complete leading term of ${\cal M}_N$ at large $N$.
For the part of $\cF$ with $\tau_2 < 2$ the function $\chi^2 |{\cal P}|$ is smaller than 1 away from $z=0$, and the Gaussian evaluation above is a standard Laplace estimate.
For larger $\tau_2$ the integral \rf{37} is defined by the analytic continuation,
and we do not have an analytic estimate of the continued 
contribution of this region. % (see Appendix \ref{2003}).
Thus the extension of the collision term to the whole of $\cF$, which gives the volume in \rf{46}, is an assumption. 
To test  it we evaluated ${\cal M}_N$ numerically for $N$ up to 100 (see Appendix \ref{2003}).
%The method and the results are described in Appendix \ref{2003}.
The ratio of the real part of ${\cal M}_N$ to the collision term \rf{46} grows monotonically with $N$ and reaches $0.992$ at $N=100$.
Its extrapolation to large $N$ gives
\be \la{48}
\lim_{N \to \infty} 12 \pi N^3\, {\rm Re}\, {\cal M}_N = 1.00 \pm 0.01 \ .
\ee
%The quoted range is the spread among the fits specified in Appendix \ref{2003}. It is not a statistical confidence interval or a rigorous bound.
%These extrapolations 
This supports the statement  that the collision term \rf{47} is the leading term 
of the real part of the mass shift at large $J$.

One can similarly use the  collision limit to   evaluate the 1-loop mass shift in the case 
%The collision limit can be applied also to the string state that corresponds to
of  the circular string with winding \rf{54}.
Here  we consider type II string theory on $\mathbb R^{1,8}\times S^1$ where the circle has radius $R$.
A state with the momentum number ${\rm m}$ and the winding number ${\rm w}$ has the compact left and right momenta and the mass
\be \la{58}
\pL = {{\rm m} \ov R} + {{\rm w} R \ov \a'} \ , \qquad \pR = {{\rm m} \ov R} - {{\rm w} R \ov \a'} \ , \qquad \qquad
M^2 = \pL^2 + {4 \ov \a'}\,{\cal N}_{\rm L} = \pR^2 + {4 \ov \a'}\,{\cal N}_{\rm R} \ ,
\ee
where ${\cal N}_{\rm L},{\cal N}_{\rm R}=0,1,2,...$ are the left and right oscillator levels counted from the massless level.
The states that correspond to the solution \rf{54} have
\be \la{59}
{\rm w}=1 \ , \qquad {\rm m}=0 \ , \qquad {\cal N}_{\rm L}={\cal N}_{\rm R}=N \ , \qquad \qquad \a' M^2 = {\rm r}^2 + 4 N \ , \qquad  {\rm r} = \tfrac{1}{\sqrt {\a'}}  R\ . 
\ee
Their vertex operators are given by \rf{33} with the 10d momentum replaced by $(k^i, \pL)$ in the left-moving factor
and by $(k^i, \pR)$ in the right-moving factor, where $k^i$ is the 9d momentum.
The polarization vectors $\zeta$ and $\tilde \zeta$ lie in two orthogonal planes, as for the circular string.
The ``plane-wave'' factor and the contractions of $\del X$ in the two-point function are then the same as in \rf{37}.

The only new element is the contribution of the compact direction.
The sum over the momentum and winding numbers of the states propagating in the loop \ci{Green:1982sw,DHoker:1988pdl} gives,
after the Poisson resummation in the momentum number, the additional factor
\be \la{60}
\Theta(z,\tau) \equiv \sum_{{\rm m},{\rm w}\in \mathbb Z} \exp \Big[ - \pi {\rm r}^2  \tau^{-1}_2\, \big| z + {\rm w}\, \tau - {\rm m}\big|^2 \Big] \ .
\ee
%This is the sum over the world-sheet instantons.
Since the rest of the integrand is doubly periodic, the sum in \rf{60} unfolds the integral over the torus into the integral over the complex plane.
As a result, instead of \rf{37} we get
\be \la{61}
\a'\, \Delta M^2 = - 8 \pi^3\, \gs^2\, N^2 \int_\cF {d^2 \tau \ov \tau_2^5} \int_{\mathbb C} d^2 z\ \exp \Big[ - {\pi {\rm r}^2 } \tau_2^{-1}\, |z|^2 \Big]\,
\big[\chi(z,\tau)\big]^{4 N}\ \big| {\cal P}(z,\tau)\big|^{2 (N-1)} \ .
\ee
For $N=1$ this expression can also be derived as in section \ref{1006} from the double pole of the four-point amplitude of two BPS winding states and two massless states.

Let the radius be large compared to string scale, i.e.  ${\rm r} \gg 1$.
The collision region near $z=0$ in \rf{61} gives, using \rf{44}, the Gaussian integral \rf{45} with $2 \pi N$ in the exponent replaced by $\pi ({\rm r}^2 + 2 N)$.
Integrating over $\tau$ as in \rf{46} we get
\be \la{62}
\a'\, \Delta M^2 \Big|_{\rm coll} = - 16 \pi\, \gs^2\ {N^2 \ov ({\rm r}^2 + 2 N)^3} \int_\cF {d^2 \tau \ov \tau_2^2}
= - 32\, {\ze} (2)\, \gs^2\ {N^2 \ov ({\rm r}^2 + 2 N)^3} \ .
\ee
This is the same function of the two parameters as in the M2 brane result \rf{57}, with $J \to N$.

%%%%%%%%%%%%%%%%%%%%
Let us stress   that the limit of large ${\rm r}$ used here is a priori different from the limit of large $N$ used above,
although according to \rf{59} both mean a large mass $M$ of the string state.
The two limits play different roles.
At fixed $N$  and large $\rm r$ the Gaussian factor in \rf{61} already localizes the collision region, with the width $|z| \sim \sqrt{\tau_2}\, {\rm r}^{-1}$.
The limit of large $N$ is what makes the state semiclassical.
%As for the circular string, this is the result of the collision limit, and the contribution of the region of large $\tau_2$ has not been estimated analytically.

The  assumption that  ${\rm r} \gg 1$ is essential.
Since the factor $[\chi]^{4N} |{\cal P}|^{2(N-1)}$ in \rf{61} is doubly periodic in $z$,
it has the same peak as at $z=0$ at every point $z = {\rm m} + {\rm w}\, \tau$ of the lattice.
The Gaussian factor in \rf{61} suppresses the contributions of the points other than $z=0$ only if ${\rm r}$ is large,
and this suppression is not uniform at large $\tau_2$.
If $N \to \infty$ at fixed ${\rm r}$, all of them contribute, and the volume of $\cF$ in \rf{62} is replaced by \ci{Angelantonj:2011br}
\be \la{63}
\int_\cF {d^2 \tau \ov \tau_2^2}\ \Theta(0,\tau) = \tfrac{\pi}{ 3}\, \big( 1 + {\rm r}^{-2} \big) \ .
\ee
The additional term comes from the terms with ${\rm w} = 0$, ${\rm m} \not= 0$ in \rf{60},
\ie from the region $\tau_2 \sim {\rm r}^2$ where the light string states in the loop propagate around the circle.\foot{
It effectively corresponds to the combination $\gs^2 + \gs'^2$, where $\gs' ={\rm r}^{-1} \gs$ is the coupling of the T-dual string theory.
The contribution of the states with non-zero winding number in the loop is exponentially small for ${\rm r} \gg 1$.
The additional term is thus an effect of the exchange of the light bulk modes around the circle.
It is not captured by the Gaussian fluctuations of the M2 brane near the solution \rf{54}.
Thus the comparison of \rf{57},\rf{62} applies for ${\rm r} \gg 1$.}

%%%%%%%%%%%%%%%%%%%%%%%%%

\subsection{Imaginary part \la{1009}}

According to \rf{37}, the mass shift is proportional to $N^2 {\cal M}_N$.
The numerical values of ${\rm Im}\, {\cal M}_N$ in Appendix \ref{2003} scale as $N^{-4}$ at large $N$,
so that ${\rm Im}\, \Delta M^2 \sim \gs^2 N^{-2}$, \ie ${\rm I} \sim J^{-2}$ in \rf{2}.
The imaginary part of the mass shift determines the decay rate $\varGamma$ of the state,
\be \la{94}
\varGamma = - {1 \ov M}\ {\rm Im}\, \Delta M^2 \ .
\ee
For the circular string state with large $J$ the dominant decay is the emission of the massless states \ci{Chialva:2003hg,Chialva:2004xm}.
At large spin  $J$ its rate should be given by the classical radiation of the rotating string.
%Let us compute this rate and compare it with \rf{37}.
Let us compute this rate and compare it with the one that follows, according to \rf{94},
from the imaginary part of the torus mass shift  in \rf{37}.

The fundamental string couples to all massless NS-NS fields:  the metric, the $B$-field and the dilaton. 
% through the Nambu-Goto action,
%to the antisymmetric tensor through the Wess-Zumino term, and to the dilaton.
Let the metric be $\eta_{\mu\nu} + 2 \varkappa_{10} h_{\mu\nu}$, where $h_{\mu\nu}$ is canonically normalized
(here  $2 \varkappa_{10}^2 = (2\pi)^7 \gs^2 \a'^4$).
Then the rate of the emission of a massless state with the polarization tensor $\eps^{\rm L}_\mu \eps^{\rm R}_\nu$ and the momentum $k$ by a classical string is  \ci{Weinberg:1972kfs,Chialva:2004xm}
\be \la{49}
\varGamma = {1 \ov {\cal T}} \sum_{\eps} \int {d^9 k \ov (2\pi)^9\, 2 \omega}\ |{\rm A}|^2 \ , \qquad
{\rm A} = 4 \varkappa_{10}\, T\, \eps^{\rm L}_\mu \eps^{\rm R}_\nu \int d^2 \s\ \del_+ X^\mu\, \del_- X^\nu\, e^{- i k \cdot X} \ ,
\ee
where ${\cal T}$ is the total time, $\omega = k^0$, and the sum is over all physical NS-NS polarizations.\foot{The symmetric traceless, antisymmetric and trace parts of $\eps^{\rm L}_\mu \eps^{\rm R}_\nu$ correspond to the graviton, the antisymmetric tensor and the dilaton.}
For the circular solution \rf{13} the amplitude ${\rm A}$ factorizes into left and right parts, each of which is expressed in terms of the Bessel functions.
The emission is at the discrete frequencies $\omega = 2{\nN}/\kappa$ where  ${{\nN}}=1,2,...$  and  $\kappa= 2 \sqrt{\a' J}$  as in \rf{14}.
After the sum over the polarizations and the integral over the modulus of $k$ one finds
\ba
& \varGamma = 16\, \gs^2\, \a'^2  \kappa^{-5}\, {\gamma} \ , \qquad \qquad
{\gamma} \equiv {\te {1 \ov \pi}} \sum_{{{\nN}}=1}^\infty{\nN}^7 \int d\Omega_8\ W_{{\nN}}(v_1)\, W_{{\nN}}(v_2) \ , \la{50} \\
& W_{{\nN}}(v) \equiv \big[ J_{{\nN}}'({{\nN}} v) \big]^2 + \big( v^{-2} - 1 \big) \big[ J_{{\nN}}({{\nN}} v) \big]^2 \ . \la{51}
\ea
Here $J_{{\nN}}$ is the Bessel function, $v_1$ and $v_2$ are the lengths of the projections of the unit vector $k/\omega$ on the two planes of rotation,
and $d\Omega_8 = \frac{32}{3} \pi^4\, v_1 v_2\, (1 - v_1^2 - v_2^2)^{3/2}\, dv_1 dv_2$ is the measure on the unit sphere in 9 dimensions, with $v_1^2 + v_2^2 \leq 1$.
%The quantity ${\gamma}$ is a pure number.
The sum over ${{\nN}}$ converges exponentially, and the numerical evaluation of the integrals gives the following value of the constant $\gamma$
\be \la{95}
{\gamma} = 33.40 \ . 
\ee
Using \rf{94} with $M =\a'^{-1}  \kappa$ and $\kappa^2 \simeq 4 \a' N$ at large $N$ (see \rf{14},\rf{32}),
 we get from \rf{50} the prediction for the imaginary part of the mass shift at large $N$,
\be \la{52}
- {\rm Im}\ \a'\, \Delta M^2 = \kappa\, \varGamma = 16\, \gs^2\, \a'^2 \kappa^{-4}\, {\gamma} = {\gamma}\ N^{-2} {\gs^2 } \ .
\ee
According to \rf{37} this is equivalent to $N^4\, {\rm Im}\, {\cal M}_N \to \frac{1}{8 \pi^3}\, {\gamma} = 0.1346$.
The extrapolation of the numerical values of $N^4\, {\rm Im}\, {\cal M}_N$ to large $N$ gives a number % in the range $0.134$--$0.136$ (Appendix \ref{2003}), 
which is consistent with this prediction (see Appendix \ref{2003}).
%This comparison concerns the extrapolated limit: at $N=100$ the computed value is $0.1223$.

Thus the imaginary part of the torus two-point function agrees with the classical radiation rate, i.e. in \rf{2} we should  have  for large $J$ 
\be \la{53}
{\rm I}(J) = - {\gamma} J^{-2} + ... \ .
\ee
This agreement is also a check of the normalization in  \rf{37} at large $N$ %, including the factor $N^2$,
and of the analytic continuation used in the numerical evaluation, since the real and the imaginary parts come from the same sums.
The correspondence between the decay of this state and the classical radiation of the rotating string, and the scaling of the lifetime as $\gs^{-2} M^5$,
were established in \ci{Chialva:2003hg,Chialva:2004xm}.
The numerical coefficient of the lifetime was also found in \ci{Chialva:2004xm} from the sum of the quantum decay rates,
in a different normalization of the string coupling. %, and we did not attempt to compare it with \rf{95}.
What is new here is the classical rate \rf{50},\rf{95} expressed in terms of the standard string coupling $\gs$
and its comparison with the imaginary part of the torus two-point function \rf{37}.

%%%%%%%%%%%%%%%% NEW (05.12.26) begin: general rate and M2 brane radiation
The rate \rf{50} is a special case of a general expression that applies to any classical solution of the form \rf{9},\rf{10}
(see \rf{505},\rf{506} in Appendix \ref{2008}).
The same rate is found for the classical radiation of the 11d supergravity fields by the wrapped M2 brane (see Appendix \ref{2008}).
The source does not depend on $x^{10}$, so that only the modes with zero momentum along the 11d circle are emitted.
These are the NS-NS fields of the 10d theory, with $\varkappa_{11}^2 = 2\pi R_{11}\,  \varkappa_{10}^2$ and $2 \pi R_{11} T_2 = T$.
The sum over the polarizations of the 11d graviton and 3-form reproduces the sum over $\eps^{\rm L}_\mu \eps^{\rm R}_\nu$ in \rf{49}, see \rf{520}.
Thus on the M2 brane side the counterpart of the 
 imaginary part of the mass shift is a tree-level effect of the coupling to the bulk fields
and not of the 3d world-volume loops.

%What is new here is the explicit coefficient in terms of the standard string coupling and its comparison with the torus two-point function.

Combining \rf{47} and \rf{52}, the real and the imaginary parts of the  mass shift at large $J$  are  %can be written as
\ba
& {\rm Re}\ \a'\, \Delta M^2 = - {4\, {\ze} (2)\, \gs^2 \ov J}\, \big[ 1 + ... \big] \ , \qquad \qquad  %\delta_{\rm R}(J) \to 0 \ , \nonumber \\
 {\rm Im}\ \a'\, \Delta M^2 = - {{\gamma}\, \gs^2 \ov J^2}\, \big[ 1 +... \big] \ . \la{82}
\ea
The leading real term has the status of the collision limit prediction supported by the numerical extrapolation.
%The form of the correction $\delta_{\rm R}(J)$ is not determined by our data.
The  %ratio of the imaginary part to the real part is $\frac{1}{4 {\ze} (2)}\, {\gamma}\, J^{-1} = 5.08\, J^{-1}$.
%Thus the 
imaginary part is thus  suppressed by $J^{-1}$ compared to the real one. %, but it can be neglected only for $J \gg 5$.
%The implications for the comparison with the M2 brane result are discussed in section \ref{1005}.

%%%%%%%%%%%%%%%%%%%%%%%%%%%%%%%%%%%%%%%%%%%%%%%%%%%%%%%%%%%%%%%%%%%%%%%%%%%%%%%
%%%%%%%%%%%%%%%%%%%%%%%%%%%%%%%%%%%%%%%%%%%%%%%%%%%%%%%%%%%%%%%%%%%%%%%%%%%%%%%
\section{Summary and concluding remarks \la{1005}}

In this paper we compared the 1-loop correction to the energy of a semiclassical M2 brane wrapped on the 11d circle
with the genus-one  correction to the mass of the corresponding type IIA string state with large quantum numbers.

\

$\bullet $\ \ \  On the M2 brane side considering a solution  wrapped on 11d circle 
 and having generic profile $X^m(\uptau,\sigma)$  in 9 dimensions (cf. \rf{5},\rf{6}) 
 we found that the leading $R_{11}$-dependent term in the 1-loop effective action is the local functional \rf{24},
which is quartic in the second fundamental form of the string world sheet.
For a stationary classical string solution  
 it gives the universal  1-loop correction \rf{27} to the  M2 brane energy ($R_{11}=\gs \sqrt{\a'} $)
 %\foot{This is the same as the 1-loop  M2 brane expression for % in \rf{27},\rf{29}
%  $\a' \Delta M^2=2 \a' E_0 {E}_1$  in \rf{57}   with $E_0= \a'^{-1} \kappa$ and   ${E}_1$ given by  \rf{27},\rf{29}.}
\ba \la{89}
\a' \Delta M^2 &=\a' E^2 - \a' E^2_0 =  2\, \rE_1 + ...\ ,  \qquad \qquad 
 {\rm E}_1=  - \tfrac{1}{4\pi} {{\ze} (2)\, \gs^2 {\a'} } \int_0^{2\pi} d \s\ \sqrt{-h}\ \If \ , \qquad \qquad   \\
 &\qquad 
 \sqrt{-h}\ \If = 32\ { (\del_+^2 X^m\, \del_+^2 X^m)\, (\del_-^2 X^k\, \del_-^2 X^k) \ov (X'^p X'^p)^3 } \ , \la{809}\ea
where $\del_\pm  X=\ha (\del_\uptau \pm \del_\s) X$, $X'= \del_\s X$. 
This  expression generalizes  explicit results  found for particular solutions: 
(i)  the circular spinning  string \rf{13},\rf{14} 
with $J_1=J_2=J$ (it reproduces the result \rf{1} of \ci{Giombi:2024itd,Beccaria:2025npl});
(ii) solution with extra winding parameter  on spatial  circle \rf{54}--\rf{57}; 
(iii)  solution with two unequal spins \rf{65}--\rf{99},\rf{66}.

The next term in  the expansion of 
$\rE_1$,   of order ${\ze}(4)\, R_{11}^4$, is a total derivative  \rf{115} and  thus vanishes for any classical solution.

The local expression \rf{24} has a generalization to an M2 brane in \adsm (Appendix \ref{2010}).
It reproduces the coefficients of $\ze(2)\, k^{-2}$ found in \ci{Giombi:2024itd,Beccaria:2025npl} for all the solutions considered there
and gives them as exact functions of the parameters of the solutions.
In this case the term of order $\ze(4)\, k^{-4}$ does not vanish.

For the circular $J_1=J_2$  string solution we also computed the 2-loop  correction to the M2 brane  energy
using the light-cone gauge (see Appendix \ref{2006}).
We found that it has no term of order $\gs^2 J^{-2}$ and that its leading term is of order $\gs^4 J^{-3}$, see \rf{336}.\foot{The resulting prediction for the leading large $J$ term in the genus-two correction to the mass
of the corresponding string state is $\a' \Delta M^2 = - 66\, {\ze}(4)\, \gs^4 J^{-3}$.
More generally, if the higher-loop M2 brane corrections have the structure \rf{18},
the terms of order $\gs^{4p-2} J^{1-2p}$ in the 1-loop correction \rf{16}
should be the leading large $J$ contributions at genus $2p-1$.}
%This gives the prediction $\a' \Delta M^2 = - 66\, {\ze}(4)\, \gs^4 J^{-3} + ...$ for the leading large $J$ term
%in the genus-two correction to the mass of the corresponding string state.

 %see  and vanishes for any classical solution, see \rf{115}.

On the type IIA  string side we considered the torus two-point function \rf{37} of the state that corresponds to the  spinning  string. 
  In the limit of large $J$ the 
 integral over the difference of 2d coordinates of the two  vertex operator  insertion points  $z=z_1-z_2$   is expected to be dominated by the 
 collision limit of  small $z$.
  For the circular spinning  string   this  limit  gives  
    ${\rm R}(J) = - 4 {\ze}(2) J^{-1} + ...$  for the  real part  of  mass shift in \rf{2}. This is 
 the same as  the  1-loop M2 brane  expression  in \rf{1}, with ${\ze}(2)$ appearing  here 
 as $\frac{\pi}{2}$ times the volume of the fundamental domain $\cF$.
The same agreement holds for the circular string
 wound  on $S^1$  of  large radius, \rf{57} and \rf{62},
and for the string with two unequal spins (Appendix \ref{2004}).

\

$\bullet $\ \ \ In all these cases the result for the  mass-shift  integral  computed in the 
  collision limit can be written in the following universal  form (see \rf{37},\rf{47}, \rf{61},\rf{62},\rf{103},\rf{105})
\ba\no 
\a'\, \Delta M^2 \Big|_{\rm coll} &= - {\te {8 \pi^3\,  \ov \a'^2} }\gs^2\int_\cF {d^2 \tau \ov \tau_2^5} \int d^2 z\ |z|^4\, \ \int_0^{2\pi} {d\s \ov 2\pi}\ 
 e^{ -{\pi \ov \a' \tau_2}   |z|^2 
 X'^p X'^p  } \, 
(\del_+^2 X^m\, \del_+^2 X^m)\, (\del_-^2 X^k\, \del_-^2 X^k) 
\\
&= - {32\, {\ze} (2)\,  \, \gs^2\, \a' } \int_0^{2\pi} {d\s \ov 2\pi} \ { (\del_+^2 X^m\, \del_+^2 X^m)\, (\del_-^2 X^k\, \del_-^2 X^k) \ov (X'^p X'^p)^3 } \ .  \la{67}
 \ea
This suggests that the relation between the collision limit of the torus two-point function of a semiclassical string state
and the  universal  form of the M2 brane 1-loop   correction  \rf{89},\rf{809}   should be  general.

To  derive  \rf{67}   directly  one would   need to consider a  torus 2-point   function of string vertex  operators representing  generic 
 string state  parametrized  by $X^m(\uptau,\sigma)$.  A way to do this,  discussed in   Appendix \ref{2007}, 
   is to  use the  representation 
 of the torus  correction  in terms of a handle  operator inserted on the tree-level world sheet
(cf. \ci{Ooguri:1987pk,Ooguri:1987rj,Ellwanger:1988ew,Tseytlin:1990vf,Tseytlin:1990mv,Skliros:2019bqr}).
The collision  limit corresponds to the  case when the effective size of the string described by  $X^m$ is large.

The factor $\tau_2^{-5} \exp \big( - \a'^{-1} \tau_2^{-1} \pi\, X'^p X'^p\, |z|^2 \big)$  in the first line of \rf{67}  then  comes   from  the zero-mode part
of the propagator of a closed string state in a handle of the length $\tau_2$,
whose ends are attached at the points of the world sheet separated by $\Delta X^2 = 4 \pi^2 X'^p X'^p\, |z|^2$ in the target space (see \rf{402}--\rf{404}). 
For a string of large size the two ends are thus close to each other, $|z|^2 \sim \a' \tau_2\, (X'^p X'^p)^{-1} \ll 1$,
and the handle is equivalent to a local operator.

The terms of lower dimension cancel in the sum over the spin structures,
which leaves, in the examples considered,  the factor $|z|^4$ and the product of $\del_+^2 X^m \del_+^2 X^m$ and $\del_-^2 X^k \del_-^2 X^k$.
In this sense \rf{24} is the leading local term induced by a handle on the world sheet of a macroscopic type II string.
This applies for $\tau_2 \ll \a'^{-1} X'^p X'^p$, while longer handles give non-local contributions and the imaginary part
%%%%%%%%%%%%%%%% NEW (05.12.26) begin: cross-reference
(see Appendix \ref{2008}).%
%%%%%%%%%%%%%%%% NEW (05.12.26) end
%%%%%%%%%%%%%%%%%%%%

Let us note  that the resulting local term should then give the correct mass shift 
not only for semiclassical string states but also  for the states with few quanta.
For example, consider the string wound on a circle of radius $R=\sqrt {\a'} \,  {\rm r}$ in the state with one left-moving and one right-moving
quantum of momentum $R^{-1}$, \ie the state \rf{59} with $N=1$.
The first-order correction to its energy due to the local 8-derivative term in the Lagrangian 
in  \rf{107} is $\delta E = - 16\, {\ze}(2)\, \gs^2 \a'^3 R^{-7}$.
The resulting mass shift $\a' \Delta M^2 = - 32\, {\ze}(2)\, \gs^2\, {\rm r}^{-6}$ is the leading term at large ${\rm r}$ in \rf{62} with $N=1$.
In this case the collision limit is controlled by the large radius and not by the large level,
and the shift is the same for all polarizations, so that there is no mixing with other states. % (cf. \ci{Das:2026rqz}). 

\

$\bullet $\ \ \ The torus mass shift has also an imaginary part  $\sim \gs^2 J^{-2}$
 given by the rate of the classical radiation of the massless states by the rotating string, see \rf{53}.
It is suppressed by $J^{-1}$ compared to the real part,
\ie in the M2 brane expansion in $J^{-1}$ at fixed ${\jJ} = \gs^{-2} J $ it is of the order of the 2-loop correction.
Thus its presence  does not contradict the reality of the 1-loop M2 brane result.
On the M2 brane side it is reproduced by the classical radiation of the 11d supergravity fields (see below and Appendix \ref{2008}).

%%%%%%%%%%%%%%%% NEW (05.12.26) begin: universal form of the imaginary part and bilocal relation
Like the real part in \rf{67}, the leading term in the imaginary part has a universal form for a generic classical solution.
Let us write the solution in the parametrization \rf{9},\rf{10} as $X^m = X^m_+ (\s^+) + X^m_- (\s^-)$,
where $\del_\pm X^m = \ha \kappa\, {\rm t}^m_\pm (\s^\pm)$ and ${\rm t}_\pm$ are unit vectors.
Then, as shown in Appendix \ref{2008}, the rate of the classical radiation of the massless states  for large $N = \fo \a' M^2$ gives\foot{Here $\hat k$ is the unit vector in the direction of the momentum of the emitted massless state,
and $\nN$ labels its frequency $\omega = 2 \nN  \kappa^{-1}$, which is a multiple of the frequency $2\kappa^{-1}$ of the periodic motion of the string.}
\ba
& {\rm Im}\ \a'\, \Delta M^2 = - {\gs^2 \ov N^2}\ {1 \ov \pi} \sum_{\nN=1}^\infty \nN^7 \int d\Omega_8\ {\cal W}^+_\nN (\hat k)\, {\cal W}^-_\nN (\hat k) \ , \la{68} \\
& {\cal W}^\pm_\nN = \big| {\rm I}_\pm \big|^2 - \big| \hat k \cdot {\rm I}_\pm \big|^2 \ , \qquad \qquad
{\rm I}_\pm = \oint {ds \ov 2\pi}\ {\rm t}_\pm (s)\ \exp \Big[ i\, \nN\, \big( s - \tfrac{2}{\kappa}\, \hat k \cdot X_\pm (s) \big) \Big] \ . \la{69}
\ea
%Here $\hat k$ is the unit vector in the direction of the emitted state and $\nN$ is the number of the harmonic.
For the circular string \rf{68} reduces to \rf{50}--\rf{52}.

The universal expressions \rf{67} and \rf{68} are related: both follow from the bilocal expression
\ba
& \a'\, \Delta M^2 \simeq - {2\, \gs^2 \ov \pi\, \a'^2} \int_\cF {d^2 \tau \ov \tau_2^5} \int d^2 z\
\big\langle\, {\cal C} (\s, \td \s)\ \exp \big[ -\te  { ( X - \td X )^2 \ov 4 \pi \a' \tau_2 } \big] \big\rangle \ , \la{81} \\
& {\cal C} (\s, \td \s) = \big( \del_+ X^\mu\, \del_+ \td X_{\mu} \big)\, \big( \del_- X^\nu\, \del_- \td X_{\nu} \big) \ . \la{96}
\ea
Here $X = X (\s)$ and $\td X = X (\td \s)$, where $\s^a$ and $\td \s^a$ are the two points of the world sheet separated by $2 \pi z$,
and $\del_\pm \td X$ are the derivatives over $\td \s^\pm$.  The contractions in \rf{96} are with the 10d Minkowski metric
and the average is over the position of the first point. 

Eq. \rf{81}  represents  the insertion of a handle with the zero-mode propagator \rf{402} in which only the massless states propagate,
and ${\cal C}$ is the product of the two massless vertex operators at its ends summed over the polarizations.
For small $z$ the vertex ${\cal C}$ is proportional to $|z|^4$ times the numerator in \rf{67}, and \rf{81} becomes the first line of \rf{67}.
For large $\tau_2$ the integral over $\tau_2$ gives the massless propagator in 10 dimensions.
Then \rf{81} becomes the tree-level exchange of the massless fields between two points of the world sheet (cf. \ci{Buonanno:1998kx,Damour:1999aw}),
and its imaginary part is \rf{68}.
The coefficients in these two limits, which are fixed respectively by the normalization of the torus two-point function and by the gravitational coupling, are in agreement.
Thus the coefficients ${\ze}(2)$ and $\gamma$ of the real and the imaginary parts in \rf{82} have a common origin.

As an example, in Appendix \ref{2008} we apply \rf{67} and \rf{68} to the general solution with one harmonic \ci{Iengo:2006gm},
which includes the string with two unequal spins and the pulsating rings.
Both expressions are finite if the two spins are non-zero.
They diverge when one of the spins vanishes: in this case the string has a fold at some moment of time and can break,
so that the collision limit does not give the leading term.
%%%%%%%%%%%%%%%% NEW (05.12.26) end

%an imaginary part requires a continuum of final states, while the world-volume fluctuations have a discrete spectrum.
%An imaginary part of the energy requires a continuum of on-shell final states,
%while the quadratic fluctuations of the fields on the compact world volume have a discrete spectrum.

On the string side the leading decay channel of a heavy state is the emission of a massless closed string state
together with the transition to a massive state at a nearby level $N - \nN$, $\nN \ll N$.
The decay into two massless states is exponentially suppressed at large $N$.
In the M2 brane description the decay is due to the emission of the 11d supergravity fields  into the bulk.
The strength of the corresponding coupling, $2 \pi R_{11}\, \varkappa_{11}^2\, T_2^2 = \varkappa_{10}^2\, T^2 \sim \gs^2 \a'^2$,
is of the same order in $\gs$ as the leading term in \rf{1}.
As shown in Appendix \ref{2008}, the wrapped M2 brane emits only the modes with zero momentum along the 11d circle,
and the rate of their classical radiation is equal to that of the string.
It thus reproduces the imaginary part \rf{68}.
Beyond the leading order in $J^{-1}$ the M2 brane counterpart of the torus mass shift
therefore includes, in addition to the world-volume loops, the tree-level exchange of the 11d supergravity fields (\ie point-like M2 branes).   The dissipative part of this exchange is the radiation in \rf{53}.
Its non-dissipative part may give also a real contribution of the same order $\gs^2 J^{-2}$.\foot{The expectation value of the mass operator found in Appendix \ref{2006} has no term of order $\gs^2 N^{-2}$,
so that a term of this order in the real part of the mass shift may be due to such effects.
The KK modes of the 11d supergravity fields do not couple at the tree level to the M2 brane
that is wrapped uniformly on the 11d circle.
The exchange of the massless modes combined with a loop of the world-volume KK modes
should be of order $\gs^4 J^{-4}$, \ie subleading to the term $\gs^4 J^{-3}$ in \rf{336}.}

\

$\bullet $\ \ \ 
We do not have a  general 
 proof that the collision limit  should give the complete leading term of the real part of the mass shift  of a circular string 
 at large $J$.
This would require  a control over the analytically continued contribution of the region of large modulus of the torus.
%\ie showing that ${\rm Re}\, {\cal M}_N - \frac{1}{12 \pi} N^{-3} = o(N^{-3})$.
The numerical evaluation of the complete two-point function up to $J \sim 10^2$ in Appendix \ref{2003}
supports this.
%the extrapolation \rf{48} of the ratio to the collision term is consistent with 1, with the spread among the fits of about $1\%$.
%It would be interesting  to derive \rf{67} from the vertex operators of a general semiclassical  string state in the limit of large scale  of the solution (i.e. $\kappa \gg \sqrt{\a'}$, cf. \rf{9}). 
Another open question is about   possible  mixing of the circular string state with other states at the same level
(cf. \ci{Das:2026rqz}).
The mass shifts are the eigenvalues of the self-energy matrix, while \rf{37} is its diagonal element,  %it remains to be shown that 
but the  mixing  is expected to be suppressed  at the leading order in $J^{-1}$. %in the large scale or large $J$ 
% limit. % not to change the leading term.

%We do not have an explanation of 
Finally, let us stress that the agreement of the leading terms in the 1-loop  M2 brane 
energy and  the real part of the  genus-one  string mass shift  is non-trivial. 
The KK modes of the world-volume  3d fluctuations 
 that are summed over on the M2 brane side
are very different from the type II string states that propagate in the   torus amplitude.
The $\zeta(2)$  coefficient of the local term \rf{809}  originates from  the KK sum 
 $\sum_n n^{-2}$ on one side and the  volume of  the modular region 
 $\cF$ on the other.
This local  term  may be  effectively protected  by underlying supersymmetry  (cf. Appendix \ref{2002}).

The role of supersymmetry in this relation is illustrated by the bosonic case discussed in Appendix \ref{2009},
where the analogous local terms on the two sides have unrelated coefficients.

\iffa 
\foot{The comparison also assumes that the higher M2 brane loops do not contribute at order $\gs^2 J^{-1}$, as discussed below \rf{18}.
Under the same assumption, the terms of order $\gs^{4p-2} J^{1-2p}$ in \rf{16} 
should be the leading large spin contributions at genus $2p-1$,
%while the leading genus-two contribution should be of order $\gs^4 J^{-3}$ and come from the 2-loop M2 brane correction (see Appendix \ref{2006}).
while the leading genus-two contribution is of order $\gs^4 J^{-3}$ and comes from the 2-loop M2 brane correction,
which gives $\a' \Delta M^2 = - 66\, {\ze}(4)\, \gs^4 J^{-3} + ...$ (see Appendix \ref{2006}).
}
\fi

\iffa 
There are several directions for future work.
One is to understand the folded string limit of the solution with unequal spins in Appendix \ref{2004},
where the semiclassical expansion breaks down near the folds.
Another is the case of a finite radius of the circle in section \ref{1007}, where the strings that wind the circle in the loop contribute.
Finally, the leading $1/k^2$ corrections to the energies of the M2 branes in \adsm found in \ci{Giombi:2024itd,Beccaria:2025npl}
should be given by a generalization of \rf{24} to the curved background, which would be useful to find explicitly.
\fi

\section*{Acknowledgements}
We thank  S. Kurlyand  and J. Russo for  important  discussions  and suggestions.
This work was supported by the STFC grant ST/X000575/1  and  STFC Consolidated Award UKRI4230: Abdus Salam Centre for Theoretical Physics at Imperial College London.
Some of  the computations in  this paper were assisted  by  ChatGPT   and Claude models.

%%%%%%%%%%
%%%%%%%%%%%%%%%%%%%%%%%%%%%%%%%%%%%%%%%%%%%%%%%%%%%%%%%%%%%%%%%%%%%%%%%%%%%%%%%
\appendix
\section{Heat kernel coefficients \la{2001}}

Here we present  the heat kernel (Seeley) coefficients used  to derive \rf{24},\rf{25} and \rf{110},\rf{112}.
Consider a  covariant second-order operator in two dimensions  with curved metric acting on a multiplet of fields,
\be \la{70}
\Delta = - \nabla^2 +U \ , \qquad \qquad [\nabla_a, \nabla_b] = {\rm F}_{ab} \ ,
\ee
where $U$ is a matrix potential and ${\rm F}_{ab}$ is the matrix curvature of the  connection implicit in  the covariant derivative $\nabla_a$.
The first four coefficients in the expansion \rf{85} of the heat kernel of such an operator  are \ci{Gilkey:1975iq}
\ba
& b_0 = \tr\, \mathrm 1 \ , \qquad \qquad b_2 =\tr\, \big(\tfrac{1}{6}\, {\cal R} - U\big) \ , \la{71}\\
& b_4 =\tr\big( \ha\, U^2 - \tfrac{1}{6}\, {\cal R}\, U + \tfrac{1}{12}\, {\rm F}_{ab}\, {\rm F}^{ab} + \tfrac{1}{60}\, {\cal R}^2 \big)+ \hbox{total derivative} \ , \la{72} \\
& b_6 =\tr\big(  \tfrac{1}{630}\, {\cal R}^3 - \tfrac{1}{280}\, \nabla_a {\cal R}\, \nabla^a {\cal R} - \tfrac{1}{6}\, U^3 + \tfrac{1}{12}\, {\cal R}\, U^2 - \tfrac{1}{60}\, {\cal R}^2\, U
- \tfrac{1}{12}\, \nabla_a U\, \nabla^a U + \tfrac{1}{30}\, \nabla_a {\cal R}\, \nabla^a U \nonumber \\
& \qquad \quad - \tfrac{1}{12}\, U\, {\rm F}_{ab}\, {\rm F}^{ab} + \tfrac{1}{40}\, {\cal R}\, {\rm F}_{ab}\, {\rm F}^{ab}
- \tfrac{1}{120}\, \nabla_c {\rm F}_{ab}\, \nabla^c {\rm F}^{ab}  %\nonumber \\& \qquad \quad 
 \big)+ \hbox{total derivative} \ , \la{116}
\ea
where ${\cal R}$ is the scalar curvature of the 2d metric $h_{ab}$.
The expression \rf{116}  follows from 
 the general expression for $b_6$ of \ci{Gilkey:1975iq} (see also Appendix B of \ci{Bastianelli:2000hi})
specialized to two dimensions, where the curvature tensor is ${\cal R}_{abcd} = \ha {\cal R}\, (h_{ac} h_{bd} - h_{ad} h_{bc})$,
and simplified by integrating by parts.\foot{As a check, for the Laplace operator on the unit sphere $S^2$, where ${\cal R}=2$,
\rf{116} gives $b_6/b_0 = \frac{4}{315}$, and for the square of the Dirac operator on $S^2$ it gives $b_6/b_0 = - \frac{1}{252}$.
These are the values that follow from the known spectra of these operators.}

For the bosonic operator $\hat \Delta_{\rm B}$  in \rf{22} defined on the scalar fields $\td X^i$ ($i=1,...,8$)  we have 
\be \la{73}
U^{ij} =- {\cal K}^{ij} \ , \qquad \qquad ({\rm F}_{ab})^{ij} = {\cal F}_{ab}{}^{ij} \ ,
\ee
with ${\cal K}^{ij}$ and ${\cal F}_{ab}{}^{ij}$ defined in \rf{20}.
Using  that $\tr\, U = -{\cal K}^{ii} =  {\cal R}$, $\tr\, 1=8$,  we get (dropping total derivatives)
\ba
\hat \Delta_{\rm B}:\qquad & b_2  = \tfrac{1}{3}\, {\cal R} \ , \qquad \qquad
b_4  = \ha\, {\cal K}^{ij} {\cal K}^{ij} - \tfrac{1}{12}\, {\cal F}_{ab}{}^{ij} {\cal F}^{ab\, ij} - \tfrac{1}{30}\, {\cal R}^2 \ , \la{74} \\
& b_6  = \tfrac{1}{6}\, {\cal K}^{ij} {\cal K}^{jk} {\cal K}^{ki} + \tfrac{1}{12}\, {\cal R}\, {\cal K}^{ij} {\cal K}^{ij}
- \tfrac{1}{12}\, \nabla_a {\cal K}^{ij}\, \nabla^a {\cal K}^{ij}
- \tfrac{1}{12}\, {\cal K}^{ij}\, {\cal F}_{ab}{}^{ik} {\cal F}^{ab\, jk} \nonumber \\
& \qquad \qquad - \tfrac{1}{40}\, {\cal R}\, {\cal F}_{ab}{}^{ij} {\cal F}^{ab\, ij}
+ \tfrac{1}{120}\, \nabla_c {\cal F}_{ab}{}^{ij}\, \nabla^c {\cal F}^{ab\, ij}
- \tfrac{1}{252}\, {\cal R}^3 + \tfrac{1}{210}\, \nabla_a {\cal R}\, \nabla^a {\cal R} \ . \la{117}
\ea
The fermionic operator in \rf{22} is the square of the Dirac operator $i\r^a \nabla_a$,
where $\nabla_a$ contains the 2d spin connection and the normal bundle connection.
Thus it has the form \rf{70} with
\be \la{75}
{\rm F}_{ab} = \fo\, {\cal R}_{abcd}\, \r^{cd} + \fo\, {\cal F}_{ab}{}^{ij}\, \g^{ij} \ , \qquad \qquad
U =- \ha\, \r^{ab}\, {\rm F}_{ab} =  \fo\, {\cal R} - \tfrac{1}{8}\, \r^{ab} \g^{ij}\, {\cal F}_{ab}{}^{ij} \ .
\ee
The relation between $U$ and ${\rm F}_{ab}$ follows from $(\r^a \nabla_a)^2 = \nabla^2 + \ha \r^{ab} [\nabla_a, \nabla_b]$.
Here the 16 components of the fermionic field are the product of a 2d spinor and an 8-component spinor of $SO(8)$ ($\r^a$ and $\g^i$ act respectively 
 on the first and the second factor).
The trace over the 16 components  %with the weight $\ha$, as in \rf{23}, 
gives
\ba
\hat \Delta_{\rm F}:\qquad &  b_2  = - \tfrac{4}{3}\, {\cal R} \ , \qquad \qquad
 b_4  = \tfrac{1}{3}\, {\cal F}_{ab}{}^{ij} {\cal F}^{ab\, ij} - \tfrac{1}{15}\, {\cal R}^2 \ , \la{76} \\
&  b_6  = \tfrac{1}{30}\, {\cal R}\, {\cal F}_{ab}{}^{ij} {\cal F}^{ab\, ij}
- \tfrac{1}{15}\, \nabla_c {\cal F}_{ab}{}^{ij}\, \nabla^c {\cal F}^{ab\, ij}
- \tfrac{1}{126}\, {\cal R}^3 + \tfrac{1}{105}\, \nabla_a {\cal R}\, \nabla^a {\cal R} \ . \la{118}
\ea
Thus the  total combinations $ b_{p,\rm tot} =  b_p (\hat \Delta_{\rm B}) - \ha\,  b_p (\hat \Delta_{\rm F}) $ 
    are as in \rf{119},\rf{112} 
%The terms with ${\cal R}^2$ cancel in the difference of the coefficients $b_4$, which is
\ba \la{77}
 &b_{2,\rm tot} = {\cal R} \ , \qquad \qquad 
 b_{4,\rm tot}  = \ha\, {\cal K}^{ij} {\cal K}^{ij} - \fo\, {\cal F}_{ab}{}^{ij} {\cal F}^{ab\, ij} \equiv  \If \ , \\
& b_{6,\rm tot}  = \tfrac{1}{6}\, {\cal K}^{ij} {\cal K}^{jk} {\cal K}^{ki}  %{\bf V2}%
 + \tfrac{1}{12}\, {\cal R}\, {\cal K}^{ij} {\cal K}^{ij}
- \tfrac{1}{12}\, \nabla_a {\cal K}^{ij}\, \nabla^a {\cal K}^{ij} \nonumber \\
& \ \ \ \qquad - \tfrac{1}{12}\, {\cal K}^{ij}\, {\cal F}_{ab}{}^{ik} {\cal F}^{ab\, jk} - \tfrac{1}{24}\, {\cal R}\, {\cal F}_{ab}{}^{ij} {\cal F}^{ab\, ij}
+ \tfrac{1}{24}\, \nabla_c {\cal F}_{ab}{}^{ij}\, \nabla^c {\cal F}^{ab\, ij}\equiv {\cal I}_6 \ . \la{1102}
\ea
Note that   ${\cal R}^2$ terms cancelled  in  $b_{4,\rm tot} $ in \rf{77}  and similarly 
  ${\cal R}^3$ and $\nabla_a {\cal R} \nabla^a {\cal R}$ cancelled in  $b_{6,\rm tot} $ in \rf{1102}.
  %We dropped total derivative terms in $ b_{4,\rm tot}$ and $ b_{6,\rm tot}$. 

\section{Numerical evaluation of the torus two-point function \la{2003}}

Here we describe the numerical evaluation of the integral ${\cal M}_N$ in \rf{37}.
% and its results, which were used in section \ref{1003}.
Let us first comment on why the collision limit of section \ref{1007} is not sufficient to prove that \rf{46} is the complete leading term.
%Let us first  comment on  why the collision limit of section \ref{1007} does not by itself give the complete leading term.
The function $\chi^2 |{\cal P}|$ is smaller than 1 away from $z=0$ only for $\tau_2 < 2$.
It is equal to 1 at $\tau = 2i$, $z=i$, and for larger $\tau_2$ it grows exponentially in the middle of the torus.
This growth is the reason for the divergence of \rf{37} at large $\tau_2$.
It is due to the pairs of the intermediate states that are on shell, \ie to the decay channels. %(figure \ref{1101}).
After the analytic continuation their contribution is finite and has  an  imaginary part.
The part of $\cF$ with $\tau_2 > 2$ contains the fraction $\frac{3}{2\pi} \approx 48\%$ of its volume.
Thus about one half of the coefficient in \rf{46} is supplied by the region where the integral is defined only by the continuation.
%The statement that \rf{46} is the leading term therefore requires an estimate of the continued contribution of the region of large $\tau_2$, which we do not have.

We computed ${\cal M}_N$  using the method of \ci{Manschot:2024prc,Bianchi:2026wts}.
The region $\tau_2 >1$ is treated analytically by expanding the integrand in the contributions of the pairs of the intermediate states
and continuing the integrals over $\tau_2$, which are incomplete Gamma functions.
The region $\tau_2<1$ is integrated numerically.
The results are given in the following table.

{\small 
\begin{center}
\begin{tabular}{l|ccccccc}
$N$ & 1 & 5 & 9 & 19 & 30 & 31 & 32 \\
\hline
$12 \pi\, N^3\, {\rm Re}\, {\cal M}_N$ & 0.0842 & 0.6080 & 0.7876 & 0.9120 & 0.95189 & 0.95402 & 0.95599 \\
$N^4\, {\rm Im}\, {\cal M}_N$ & 0.0048 & 0.0424 & 0.0628 & 0.0876 & 0.10068 & 0.10151 & 0.10231 \\
\hline \hline
$N$ & 33 & 34 & 35 & 36 & 37 & 38 & 39 \\
\hline
$12 \pi\, N^3\, {\rm Re}\, {\cal M}_N$ & 0.95783 & 0.95955 & 0.96117 & 0.96267 & 0.96409 & 0.96542 & 0.96668 \\
$N^4\, {\rm Im}\, {\cal M}_N$ & 0.10307 & 0.10379 & 0.10448 & 0.10514 & 0.10577 & 0.10638 & 0.10696 \\
\hline \hline
$N$ & 40 & 49 & 63 & 80 & 100 & & \\
\hline
$12 \pi\, N^3\, {\rm Re}\, {\cal M}_N$ & 0.96786 & 0.97604 & 0.98350 & 0.98852 & 0.99187 & & \\
$N^4\, {\rm Im}\, {\cal M}_N$ & 0.10752 & 0.11167 & 0.11609 & 0.11960 & 0.12234 & &
\end{tabular}
\end{center}
}

%The  first   entry   is the ratio of the real part to the collision-limit  term \rf{46}. It grows monotonically towards 1.
The first line is the ratio of the real part to the collision term \rf{46}. It grows monotonically towards 1.
To extrapolate to large $N$ we fitted the 15 values with $30 \leq N \leq 100$ by the functions
\ba
& {\rm c} + a N^{-1} + b N^{-2} \ , \qquad {\rm c} + a N^{-1} + b N^{-2} + d N^{-3} \ , \qquad
{\rm c} + a N^{-1} + b N^{-2} \ln N + d N^{-2} \ , \nonumber \\
& {\rm c} + a N^{-1} \ln N + b N^{-1} + d N^{-2} \ , \qquad {\rm c} + a N^{-1/2} + b N^{-1} + d N^{-3/2} \ , \qquad
{\rm c} + a N^{-3/2} + b N^{-5/2} \ . \nonumber
\ea
The resulting constants ${\rm c}$ are between $0.990$ and $1.005$, which we summarize as  \rf{48}.
The lowest value comes from the fit that allows a term $N^{-1/2}$.

The range in \rf{48} is the spread among these fits.
The data do not fix the form of the first correction.
For $30 \leq N \leq 100$ the product $N\, (1 - 12 \pi N^3\, {\rm Re}\, {\cal M}_N)$ decreases from $1.44$ to $0.81$,
while $N^{3/2}\, (1 - 12 \pi N^3\, {\rm Re}\, {\cal M}_N)$ stays between $7.9$ and $8.3$.
Thus the data are compatible with the absence of the term of relative order $N^{-1}$ (cf. the footnote to \rf{45}).
%The constants are between $0.990$ and $1.005$, which we summarized in  \rf{48}.
%The lowest value comes from the fit that allows a term $N^{-1/2}$.
%The data do not determine the form of the first correction to \rf{46}, and the quoted range is only the spread among these fits.
%The uncertainty in \rf{48} is the spread among these fits.
%The coefficient of $N^{-1}$ is not determined by the data:
%its values in the first three fits are $-1.1$, $-0.7$ and $-0.3$, and the last fit, which has no such term, is of a similar quality.
%Thus the data do not fix the term of order $\gs^2 N^{-2}$ in the real part of the mass shift.

The second line grows slowly with $N$, which is consistent with ${\rm Im}\, {\cal M}_N \sim N^{-4}$.
Apart from the last one, which has no term $N^{-1}$ and a much larger residual,
the same fits give the constants between $0.134$ and $0.136$.
This is to be compared with the value $\frac{1}{8 \pi^3}\, {\gamma} = 0.1346$
that follows from the coefficient \rf{95} in the classical radiation rate \rf{50}.

\section{Solution  with unequal spins \la{2004}}

Here we consider one more example  in which the M2 brane correction \rf{27} can be compared with the collision limit of the torus two-point function:
the M2 brane  solution 
 that  corresponds to the string  that rotates in two orthogonal planes with unequal spins.

The classical solution of the form \rf{5},\rf{6} is ($0 < \b \leq \frac{\pi}{4}$) 
\ba
& X^1 + i X^2 = \kappa \cos \b\, \sin \s\ e^{i \uptau} \ , \qquad \qquad X^3 + i X^4 = \kappa \sin \b\, \cos \s\ e^{i \uptau} \ , \la{65} \\
& \ \ \ \ J_1 =\ha \a'^{-1}   {\kappa^2 \cos^2 \b } \ ,\qquad \qquad  \qquad J_2 = \ha \a'^{-1}{\kappa^2 \sin^2 \b } \ ,\la{677} \\
% \qquad
& \a' E_0^2 =\a'^{-1} \kappa^2=  2 (J_1 + J_2) \ , \qquad \ \ \  \ q \equiv \cos 2 \b = {J_1 - J_2 \ov J_1 + J_2} \ . \la{99}
\ea
It satisfies \rf{9} and interpolates between the circular string  with equal spins 
($\b = \frac{\pi}{4}$, $q=0$) and the folded spinning string ($\b \to 0$, $q \to 1$).

For this solution $\del_\pm^2 X^m \del_\pm^2 X^m = \fo \kappa^2$, while the induced 3d world-volume metric is not flat,
\be \la{100}
\bar g_{\a\b} = {\rm diag} \big( h_{ab}, \ R_{11}^2 \big) \ , \qquad \quad
h_{ab} = e^{2\rho}\, \eta_{ab} \ , \qquad \quad
e^{2\rho} = X'^m X'^m = \ha \kappa^2\, \big( 1 + q \cos 2 \s \big) \ .
\ee
Then \rf{29} and \rf{27} give  the 1-loop  correction to the  M2  brane energy as
\be \la{101}
{E}_1 = - 8\, {\ze} (2)\, R_{11}^2  \kappa^{-3} \int_0^{2\pi} {d \s \ov 2\pi}\ ( 1 + q \cos 2 \s )^{-3}
= - 8\, {\ze} (2)\, R_{11}^2 \kappa^{-3}\ {1 + \ha q^2 \ov (1 - q^2)^{5/2}} \ .
\ee
The corresponding correction to the mass squared given by  $\a' \Delta M^2 = 2 \a' E_0 {E}_1$  as in \rf{57} is
\be \la{66}
\a'\, \Delta M^2 = - {8\, {\ze} (2)\, \gs^2 \ov J_1 + J_2}\ {1 + \ha q^2 \ov (1 - q^2)^{5/2}}
= - {{\ze} (2)}\, \gs^2\ { (J_1+J_2)^2\, (3 J_1^2 + 2 J_1 J_2 + 3 J_2^2) \ov 8(J_1 J_2)^{5/2}} \ .
\ee
For $J_1=J_2=J$ this reduces to  the 1-loop  correction in  \rf{17}.

On the string side 
the left-moving and the right-moving parts of \rf{65} correspond to the vertex operator \rf{33} with  the level $N= \ha(J_1+J_2) -1$  and the  polarization vectors  defined as follows. 
Let  %$0 < \b \leq \frac{\pi}{4}$, and let
$e_1$, $e_2$ be the complex null vectors associated with the two planes of rotation,
normalized so that $e_a \cdot e_b = 0$ and $e_a \cdot e_b^* = \delta_{ab}$ ($a,b=1,2$). Then
\ba
& \zeta = - i \cos \b\ e_1 + \sin \b\ e_2 \ , \qquad \qquad \tilde \zeta = i \cos \b\ e_1 + \sin \b\ e_2 \ , \nonumber \\
& \zeta \cdot \tilde \zeta = 0 \ , \qquad \qquad |\zeta| = |\tilde \zeta| = 1 \ , \qquad \qquad |\zeta \cdot \tilde \zeta^*| = q \ . \la{102}
\ea
%These vectors are neither equal nor orthogonal.
For a generic $\b$ the corresponding quantum state is a superposition of the eigenstates of $J_1$ and $J_2$,
and its identification with the classical solution with the ratio of the spins in \rf{99} 
applies   in the limit of  large $J_1,J_2$    when  $N\approx \ha(J_1+J_2) \gg 1$.
%statement about large $N$.

The torus  two-point function is found as in section \ref{1006}.
The sums over the spin structures are done separately in the left-moving and the right-moving sectors and are the same as for the circular string state:
only the third term in \rf{33} contributes in each sector.
%The contractions of $\del X$ with $\bar \del X$, which are due to the zero mode, do not depend on the spin structures and do not affect this.
Since $\zeta \cdot \tilde \zeta = 0$,  mixed contractions of $\del X$ with $\bar \del X$ 
are possible only between the two vertex operators.

Let $m$ of the $N-1$ factors $\zeta \cdot \del X$ in one operator be contracted with the factors $\zeta^* \cdot \del X$ in the other.
Then there are also $m$ contractions in the right-moving sector and $N-1-m$ mixed contractions of each of the two types.
The number of such contractions is
\be \la{106}
\binom{N-1}{m}^4\, (m!)^2\, \big[ (N-1-m)! \big]^2 = \big[ (N-1)! \big]^2\, \binom{N-1}{m}^2 \ ,
\ee
and each pair of the mixed contractions gives the factor $(\pi\, \tau_2^{-1})^2\, |\zeta \cdot \tilde \zeta^*|^2$.
With the same coefficient $N$ of the third term in \rf{33} and the same norm of the state as in \rf{93}, we then  get 
%the correlator is $N^2$ times the integrand of the following integral.
instead of \rf{37}  %we then get
\be \la{103}
{\cal M}^{(q)}_N = \int_\cF {d^2 \tau \ov \tau_2^5} \int_\Sigma d^2 z\  \chi^{4N} \sum_{m=0}^{N-1} \binom{N-1}{m}^2\, \big| {\cal P} \big|^{2m}\, \big( q\, \pi\, \tau_2^{-1} \big)^{2(N-1-m)} \ ,
\ee
where 
%with the same normalization \rf{37} and with 
$N\approx \ha(J_1 + J_2)$   in the large spin limit. 
%For $q=0$ this is \rf{37}.

Assuming  that  for large $N$ the integral is again   dominated by 
the collision region  $z=0$, the sum in \rf{103} becomes $|{\cal P}|^{2(N-1)}$ times the Bessel function $I_0 ( 2 \pi q N |z|^2 \tau_2^{-1} )$.
For $q < 1$ the integral over $z$ that replaces \rf{45} is
\be \la{104}
\int_{\mathbb C} d^2 z\ |z|^4\, \exp \big( - 2 \pi N\, \tau_2^{-1} |z|^2 \big)\ I_0 \big( 2 \pi q N\, \tau_2^{-1} |z|^2 \big)
= { \tau_2^3 \ov 4 \pi^2\, N^3}\ {1 + \ha q^2 \ov (1 - q^2)^{5/2}} \ .
\ee
Integrating over $\tau$ as in \rf{46} we get
\be \la{105}
\a'\, \Delta M^2 \Big|_{\rm coll} = - {4\, {\ze} (2)\, \gs^2 \ov N}\ {1 + \ha q^2 \ov (1 - q^2)^{5/2}} \ .
\ee
With $J_1 + J_2 = 2N$ at large $N$ this  matches 
 the M2 brane expression in  \rf{66}.\foot{We
%As for equal spins, the statement that this is the complete leading term of the real part requires a control over the analytically continued contribution of the region of large $\tau_2$.
 also evaluated \rf{103} numerically for $q = 0.3$ and $q = 0.5$ and $N$ up to 48, as in Appendix \ref{2003}.
The values of $12 \pi N^3\, {\rm Re}\, {\cal M}^{(q)}_N$ grow with $N$, and their extrapolations to large $N$ are $1.34$ and $2.3$, respectively.
This is consistent with the values $1.323$ and $2.309$ of the factor $(1 + \ha q^2) (1 - q^2)^{-5/2}$ in \rf{105}. %, and clearly different from the value 1 of the equal-spin case.
%%%%%%%%%%%%%%%% NEW (05.12.26) begin: imaginary part for unequal spins
The imaginary part of \rf{103} at large $N$ is given by the universal expression \rf{507},
which was checked against the exact values of ${\rm Im}\, {\cal M}^{(q)}_N$ (see Appendix \ref{2008}).}
%%%%%%%%%%%%%%%% NEW (05.12.26) end

The expressions \rf{66} and \rf{105} diverge in the folded string limit $q \to 1$, \ie $J_2 \to 0$.
Near this limit the curvature radius at the tips of the string is of order $\kappa \sin^2 \b$.
The semiclassical description of the string requires that it is large compared to $\sqrt{\a'}$, which gives the condition $J_2 \gg \sqrt{J_1}$.
The derivative expansion that leads to \rf{24} requires in addition that it is large compared to $R_{11}$.
Thus the expansion at large spins and fixed $q$ is not uniform at $q \to 1$.

%%%%%%%%%%%%%%%%%%%%%%%%%%%

\section{Collision limit contribution  from   handle operator  insertion \la{2007}}
Here we comment on the interpretation of the term \rf{67} found in the collision limit of the genus-one integral, \ie of the local functional in  \rf{24},
as the contribution of a handle operator  inserted on the world sheet of genus zero.

String amplitudes on a higher genus  surface  may be represented in terms of a bilocal ``handle'' operator 
inserted on a surface of lower genus
\ci{Ooguri:1987pk,Ooguri:1987rj,Ellwanger:1988ew,Tseytlin:1990vf,Tseytlin:1990mv,Skliros:2019bqr}.
At  genus-one    order the correction to a genus-zero correlator of some  collection of  vertex operators ${\cal O}$ is given by the connected part of $\langle {\cal O}\, {\cal H}_1 \rangle_0$, i.e.\foot{A covariant description of string states associated with a
general classical profile is provided by the coherent-state
construction of \ci{Hindmarsh:2010if,Skliros:2011si};
type II superstring extensions were given in \ci{Aldi:2019osr} (cf. also \ci{Ichinose:1986vj}). 
For comparison with a mass shift at a specified level, the
coherent vertex should be further projected onto that level.}
\be \la{401}
\langle \OO \rangle = \langle \OO \rangle_0  +  \langle \OO {\cal H}_1  \rangle_0 + ... \ , 
\qquad \qquad    {\cal H}_1 =\gs^2  \int d \mu \ \sum_{A,B} {\rm V}_A (u)\ {\rm G}^{AB} (\qq)\ {\rm V}_B (v) \ .
\ee
Here $u$ and $v$ indicate  the positions of the two ends of the handle, $\qq = e^{2 \pi i \tau}$ 
 is the modular (sewing)  parameter, ${\rm V}_A$ is a complete set of local operators and 
${\rm G}^{AB}$ is the effective propagator of the corresponding states. 
The integration   measure $d\mu$ includes integration over $u,v$ and the modular parameter. 
% is the measure that includes the ghost factors.
A local part of ${\cal H}_1$  will produce  a term of order $\gs^2$ in the string effective action.

Two limits of  $ {\cal H}_1$ in  \rf{401} are well known.
The first is the small-handle one, corresponding to $u \to v$, which produces a sum of local operators.
The measure for the separation $z$ of the two ends is $d^2 z\, |z|^{-4}$, and an operator of dimension $(h,h)$ enters with the factor $|z|^{2h}$.
The integral over $z$ is then logarithmically divergent at small $|z|$ for $h=1$ and convergent for $h>1$.
The logarithm for $h=1$ is the renormalization of the string sigma model by the tadpoles of the massless states.
These are absent in type II string theory in flat space.
For $h>1$ the integral is dominated by larger values of $|z|$, where the expansion in local operators does not apply.
Thus this limit does not determine the coefficient of a higher-derivative term like \rf{24}.

The second limit  is the long thin handle one,  corresponding to $\qq  \to 0$ with $|u-v| \not=0 $.  It  describes the exchange of light string states and   corresponds to a  non-local contribution on  the string world sheet.

The collision limit of section \ref{1007} corresponds to a third limit, in which the effective size of the string is large.
Let $\kappa$ be the scale of the classical solution, $X^m = \kappa\, {\rm x}^m$, and $\bak \equiv \a'^{-1/2} \kappa \gg 1$
(for the solution in \rf{13},\rf{14} one has  $\bak^2 = 4 J$).

A handle with the sewing parameter $\qq = e^{2 \pi i \tau}$ is equivalent to the insertion of the closed string propagator
$\qq^{L_0}\, \bar \qq^{\bar L_0}$ summed over a complete set of states created at its two ends $u$ and $v$ (see, e.g., \ci{Polchinski:1988jq}).
For a state with the momentum $p^\m$ ($\m=0,1,...,9$) 
 one has $L_0 + \bar L_0 = \ha \a' p^2 +$  oscillator part.
Then $|\qq|^{L_0 + \bar L_0}$ contains the factor $\exp ( - \pi \a' \tau_2\, p^2 )$.
The operators that create this state at the two ends contain $e^{i p \cdot X(u)}$ and $e^{- i p \cdot X(v)}$.
Evaluated on the classical string background, they give $e^{i p \cdot \Delta X}$, where $\Delta X^\m = X^\m (u) - X^\m (v)$.
The integral over the momentum flowing through the handle is thus
\be \la{402}
{\rm K}_0 = \int {d^{10} p \ov (2\pi)^{10}}\ \exp \big( - \pi \a' \tau_2\, p^2 + i p \cdot \Delta X \big)
= ( 4 \pi^2 \a' \tau_2 )^{-5}\, \exp \Big( - { \Delta X^2 \ov 4 \pi \a' \tau_2 } \Big) \ .
\ee
This is the heat kernel of the 10d Laplacian, \ie the propagator of the center of mass of the closed string in the handle.
For $\Delta X = 0$ it is the familiar factor $( 4 \pi^2 \a' \tau_2 )^{-5}$ in the torus partition function \ci{Polchinski:1998rq}.
The dependence on $\Delta X$ is the counterpart of the non-holomorphic term in the propagator on the torus,
which also comes from the integral over the loop momentum \ci{DHoker:1988pdl}.

If the ends of the handle are at the points of the world sheet separated by $|\Delta \s^a|^2 = 4 \pi^2  |z|^2 $,  $z = z_1 + i z_2$,
then in the parametrization \rf{9},\rf{10}, after the continuation to the Euclidean world sheet,
we get $\Delta X^2 = \Delta X^\mu \Delta X^\mu = 4 \pi^2\, X'^p X'^p\, |z|^2 + ...$.
%then in the parametrization \rf{9},\rf{10} we get $\Delta X^2 = 4 \pi^2\, X'^p X'^p\, |z|^2 + ...$.
Thus \rf{402} is the same, up to a constant factor,  as  $\tau_2^{-5} \exp \big( - \a'^{-1} \tau_2^{-1} \pi\, X'^p X'^p\, |z|^2 \big)$ in \rf{67}.
The Gaussian factor in \rf{44}, which came from the non-holomorphic term in the propagator on the torus, has therefore a simple meaning:
a handle of the length $\tau_2$ can connect only the points with $\Delta X^2 \lesssim \a' \tau_2$, \ie with
\be \la{403}
|z|^2 \sim \tau_2\, \bak^{-2} \ .
\ee
In contrast to the small handle limit, here the dependence on $\bak z$ is kept in the exponent and only the remaining factors are expanded in the derivatives of $X^m$.
This is the origin of the inverse power of the  conformal factor of the 
induced metric $e^{2\rho} = X'^p X'^p$ in \rf{29},
which cannot appear if the two ends of the handle are simply set equal.

In general, the local part of \rf{401} should then have the expansion
\be \la{404}
{\cal H}_{1, \rm loc} =  \gs^2\, \big[ \bak^2 {\cal A}_0 [{\rm x}] + {\cal A}_1 [{\rm x}] + \bak^{-2} {\cal A}_2 [{\rm x}] + ... \big]
 \ ,
\ee
where ${\cal A}_0$ is the  world-sheet  area,   %(a renormalization of the string tension),
${\cal A}_1$ contains the intrinsic curvature and the terms proportional to the equations of motion,
and ${\cal A}_2$ contains the invariants that are quartic in the second fundamental form.

In type II superstring theory the operators with $h < 4$ cancel in the sum over the spin structures
(in the light-cone GS description a non-zero one-point function on the torus requires 8 left-moving and 8 right-moving
fermionic zero modes, \ie an operator of dimension at least $(4,4)$),
so that the expansion at small $z$ starts with $|z|^{2h-4} = |z|^4$.

%In type II  superstring theory the integrand in \rf{401} vanishes as $|z|^4$ at $z \to 0$ after the sum over the spin structures. %(see footnote in section \ref{1007}).
As a result,   ${\cal A}_0$ and ${\cal A}_1$ are absent and ${\cal A}_2$  represents  the leading local term.
For the states considered in section \ref{1003} and Appendix \ref{2004}
the sums over the spin structures in the left-moving and the right-moving sectors give, respectively,
$\del_+^2 X^m \del_+^2 X^m$ and $\del_-^2 X^k \del_-^2 X^k$.
%%%%%%%%%%%%%%%% NEW (05.12.26) begin: relation to the massless vertex operators
This structure is the short-distance limit of the product of the two massless vertex operators at the ends of the handle
summed over the polarizations (see \rf{510},\rf{511}).
%%%%%%%%%%%%%%%% NEW (05.12.26) end
%\ie only the first of the two structures discussed in Appendix \ref{2002}.

The integral over $z$ of $|z|^4$ times the Gaussian factor is proportional to $\tau_2^3\, ( X'^p X'^p )^{-3}$,
and the remaining integral over $\tau$ gives the volume of the modular region $\cF$.
We thus  end up with 
the   local term in  \rf{67}, \rf{24}.\foot{The estimate \rf{403} is consistent with $|z| \ll 1$
only for $\tau_2 \ll \bak^2$.
Thus the local term comes from the region $\tau_2 < \tau_*$
where $1 \ll \tau_* \ll \bak^2$.
For $\tau_2 \gtrsim \bak^2$ the handle is long, and its
contribution is non-local and contains the imaginary part
discussed in section \ref{1009}.
The matching of the two regions, in which the dependence
on $\tau_*$ should cancel, is the same problem as the
control over the region of large $\tau_2$ mentioned in
section \ref{1005}.
To establish that \rf{24} gives the complete leading local
part of ${\cal H}_1$ at large $\bak$, one would need to
compute the genus-one two-point function of the type II
vertices mentioned above, projected onto a fixed mass
level, and extract its large-$\bak$ asymptotics.
In the handle description, the corresponding calculation
would use a type II extension of the construction of
\ci{Skliros:2019bqr}, with the two ends of the handle kept
separate as in \rf{403}.}

%%%%%%%%%%%%%%%% NEW (05.12.26) begin: new Appendix
\section{Imaginary part and bilocal form of the mass shift   for  a generic solution \la{2008}}

Here we show that the leading term in the imaginary part of the genus-one mass shift also has a universal form
that applies to a generic classical string solution.
We also show that it is related to the collision limit expression \rf{67} for the real part:
both follow from a bilocal expression that represents a handle in which only the massless states propagate.

In the parametrization \rf{9},\rf{10} a solution is the sum of the left-moving and the right-moving parts,
and the constraints in \rf{9} are equivalent to $\del_\pm X^m \del_\pm X^m = \fo \kappa^2$.
Thus we may set
\be \la{501}
X^m = X^m_+ (\s^+) + X^m_- (\s^-) \ , \quad \del_\pm X^m = \ha \kappa\ {\rm t}^m_\pm (\s^\pm) \ , \quad {\rm t}_\pm \cdot {\rm t}_\pm = 1 \ , \quad
X^m_\pm = \ha \kappa\ x^m_\pm (\s^\pm) \ .
\ee
Here ${\rm t}_\pm = x'_\pm$ are two closed curves on the unit sphere $S^8$.
We consider a string without winding in its rest frame, so that $x_\pm$ are periodic.
Then $X'^m X'^m = \ha \kappa^2\, ( 1 - {\rm t}_+ \cdot {\rm t}_- )$ and $\del_\pm^2 X^m \del_\pm^2 X^m = \fo \kappa^2\, {\rm t}'_\pm \cdot {\rm t}'_\pm$,
so that \rf{67} takes the form
\be \la{502}
\a'\, \Delta M^2 \Big|_{\rm coll} = - {4\, {\ze}(2)\, \gs^2 \ov N}\
\big\langle { |{\rm t}'_+|^2\, |{\rm t}'_-|^2 \ov ( 1 - {\rm t}_+ \cdot {\rm t}_- )^3 } \big\rangle \ , \qquad \qquad N \equiv \fo \a' M^2 = \fo \a'^{-1} \kappa^2 \ ,
\ee
where the average is over $\s^+$ and $\s^-$.
For a solution that is not stationary this includes the average over $\uptau$.\foot{This is the natural extension of \rf{27}.
The functional \rf{24} is local on the world sheet,
and the shift of the energy of a periodic motion at fixed values of the action variables is the average of the perturbation over the period.}
The expression \rf{502} is finite if the curves ${\rm t}_+$ and ${\rm t}_-$ do not intersect, \ie if $X'^m X'^m$ does not vanish.

%\subsection*{Imaginary part}

\

$\bullet $\ \ \  Let us consider the amplitude \rf{49} for the emission of a massless state with the momentum $k^\mu = (\omega, \omega \hat k)$, $\hat k \cdot \hat k = 1$,
by the string described by \rf{501}.
The exponent $- k \cdot X$ is the sum of a function of $\s^+$ and a function of $\s^-$, so that the amplitude factorizes.
The emission is at the frequencies $\omega = 2 \nN  \kappa^{-1} $ with $\nN = 1, 2, ...$, and
\ba
& {\rm A} = 2 \pi^2\, \varkappa_{10}\, T\, \kappa^2 \sum_{\nN} \delta \big( \ha \omega \kappa - \nN \big)\
\eps^{\rm L}_\mu\, {\rm I}^\mu_+ \ \eps^{\rm R}_\nu\, {\rm I}^\nu_- \ , \la{503} \\
& {\rm I}^\mu_\pm (\nN, \hat k) = \oint {ds \ov 2\pi}\ {\rm t}^\mu_\pm (s)\ \exp \big[ i\, \nN\, \big( s - \hat k \cdot x_\pm (s) \big) \big] \ , \qquad \qquad
{\rm t}^\mu_\pm = (1, {\rm t}^m_\pm) \ . \la{504}
\ea
Here $k_\mu {\rm I}^\mu_\pm = 0$, since $k_\mu {\rm t}^\mu_\pm$ is proportional to the derivative of the exponent.
Then the sum over the polarizations in \rf{49} factorizes, and we find the following generalization of \rf{50},\rf{51}
\ba
& \varGamma = 16\, \gs^2\, \a'^2 \kappa^{-5}\, \gamma [X] \ , \qquad \qquad
\gamma [X] = {\te {1 \ov \pi}} \sum_{\nN=1}^\infty \nN^7 \int d\Omega_8\ {\cal W}^+_\nN (\hat k)\, {\cal W}^-_\nN (\hat k) \ , \la{505} \\
& {\cal W}^\pm_\nN (\hat k) = {\rm I}^\mu_\pm\, {\rm I}^*_{\pm \mu} = \big| {\rm I}_\pm \big|^2 - \big| \hat k \cdot {\rm I}_\pm \big|^2 \ . \la{506}
\ea
Thus ${\cal W}^\pm_\nN$ is the square of the part of the 9-vector ${\rm I}^m_\pm$ that is orthogonal to $\hat k$.
For the circular string ${\rm t}_\pm$ are the unit circles in the two planes of rotation.
In this case ${\cal W}^\pm_\nN = W_\nN (v_{1,2})$, where $W_\nN$ is the function in \rf{51}, and \rf{505} reduces to \rf{50}.

 The resulting universal form of the imaginary part of the mass shift at large $N$ is (cf. \rf{94})
\be \la{507}
{\rm Im}\ \a'\, \Delta M^2 = - \kappa\, \varGamma = - \gamma [X]\ {\gs^2 \ov N^2} \ .
\ee
Like \rf{50}, this  applies when the decay is dominated by the emission of the massless states with $\nN \ll N$ \ci{Chialva:2003hg,Chialva:2004xm,Iengo:2006gm}.\foot{For 
%v2
the bosonic string, the power of the massless radiation emitted by the first-harmonic
coherent states was computed in \ci{Skliros:2013pka}.
It is equal to the classical result found in the low-energy effective theory of \ci{Dabholkar:1989jt}.}
%See also \ci{Skliros:2013pka} for a discussion of the relation between the decay of coherent string states and the classical radiation.}
The sum over $\nN$ in \rf{505} converges exponentially if the curves ${\rm t}_+$ and ${\rm t}_-$ do not intersect,
which is the same condition as for \rf{502}.
If they intersect, the string has a cusp or a fold at some moment of time.
Then the sum is cut off only at $\nN \sim N$, and the classical expression \rf{505} does not apply (cf. \ci{Iengo:2006if}).

\

%\subsection*{Exchange of the massless fields and bilocal form of the mass shift}

$\bullet $\ \ \   The rate \rf{505} is equal to $2\, {\rm Im}\, S_{\rm eff} / {\cal T}$,
where $S_{\rm eff}$ is the tree-level effective action for the string
that is found by integrating out the massless NS-NS fields \ci{Buonanno:1998kx,Damour:1999aw}
and ${\cal T}$ is the total time as in \rf{49}.
% The rate \rf{505} is twice the imaginary part of the tree-level effective action for the string
%that is found by integrating out the massless NS-NS fields \ci{Buonanno:1998kx,Damour:1999aw}.
With the source that corresponds to \rf{49} and the propagator ${3\, i \ov 2 \pi^5}\, (x^2 + i \varepsilon)^{-4}$ of a massless field in 10 dimensions
the corresponding mass shift is
\ba
& \a'\, \Delta M^2 \Big|_{\rm exch} = - 384\, i\, \gs^2\, \a'^2\  \int_0^{2\pi} d\s \int d^2 \td \s\   \big\langle{ {\cal C} (\s, \td \s) \ov [ (X - \td X)^2 + i \varepsilon ]^4 } \big\rangle \ , \la{508} \\
& {\cal C} (\s, \td \s) = \big( \del_+ X^\mu\, \del_+ \td X_{\mu} \big)\, \big( \del_- X^\nu\, \del_- \td X_{\nu} \big)
= \tfrac{1}{64}\, \kappa^4\, \big| \Delta {\rm t}_+ \big|^2\, \big| \Delta {\rm t}_- \big|^2 \ . \la{509}
\ea
Here $X = X (\s)$ and $\td X = X (\td \s)$ are the values of the solution at the two points $\s^a = (\uptau, \s)$ and $\td \s^a = (\td \uptau, \td \s)$ of the world sheet,
$\del_\pm \td X$ are the derivatives over $\td \s^\pm = \td \uptau \pm \td \s$, and $\Delta {\rm t}_\pm = {\rm t}_\pm (\td \s^\pm) - {\rm t}_\pm (\s^\pm)$.
The contractions in ${\cal C}$ are with the 10d Minkowski metric,
the integral over $\td \s^a$ is over the whole world sheet and the average is over $\uptau$.
The coefficient in \rf{508} follows from $2 \varkappa_{10}^2 = (2\pi)^7 \gs^2 \a'^4$ and $T = (2\pi \a')^{-1}$,
\ie $16\, \varkappa_{10}^2\, T^2 \cdot {3 \ov 2 \pi^5} = 384\, \gs^2 \a'^2$.

\iffa 
The imaginary part of \rf{508} is determined by the on-shell part of the propagator,
which is proportional to $\delta (p^2)$ in the momentum space, and is equal to \rf{507}.
The real part is determined by the half-sum of the retarded and the advanced propagators,
which has support at the points with the light-like separation, $(X - \td X)^2 = 0$.
It is the self-energy of the string due to the massless fields.
\fi

In the momentum space the propagator in \rf{508} is $(p^2 - i \varepsilon)^{-1}$, where $p^2 = - p_0^2 + \vec p^{\,2}$, and
\be \la{530}
{1 \ov p^2 - i \varepsilon} = {\rm P}\, {1 \ov p^2} + i \pi\, \delta (p^2) \ .
\ee
The $\delta$-function term puts the exchanged massless state on shell.
It gives the imaginary part of \rf{508}, which is the square of the emission amplitude \rf{49} integrated over the phase space, \ie \rf{507}.\foot{Consider a canonically normalized massless scalar $\varphi$ in $D$ dimensions coupled to a real classical source $J(x)$,
with the action $\int d^D x\, \big( - \ha\, \del^\mu \varphi\, \del_\mu \varphi + J \varphi \big)$.
Integrating out $\varphi$ with the Feynman boundary conditions gives $e^{i S_{\rm eff}}$, where
\be
 S_{\rm eff} = \ha \int d^D x\, d^D \td x\ J(x)\, \Delta_F (x - \td x)\, J(\td x) = \ha \int {d^D p \ov (2\pi)^D}\ {|\td J (p)|^2 \ov p^2 - i \varepsilon} 
\ , \qquad  \td J (p) = \int d^D x\ e^{- i p \cdot x} J(x) \ . \nonumber
\ee
In $D=10$ the Feynman propagator is $\Delta_F (x) = {3\, i \ov 2 \pi^5}\, (x^2 + i \varepsilon)^{-4}$, as in \rf{508}.
Only the $\delta$-function term in \rf{530} contributes to the imaginary part, and the two roots $p_0 = \pm |\vec p|$ give equal contributions, so that
\be \no
2\, {\rm Im}\, S_{\rm eff} = \int {d^{D-1} k \ov (2\pi)^{D-1}\, 2 \omega}\ |\td J (k)|^2 \ , \qquad \qquad k = (\omega, \vec k) \ , \qquad \omega = |\vec k| \ .
\ee
Since $i \td J (k)$ is the amplitude of the emission of one quantum with the momentum $k$,
%the right-hand side of \rf{532} is the mean number $\bar n$ of the emitted quanta.
the right-hand side of this relation is the mean number $\bar n$ of the emitted quanta.
Thus $|e^{i S_{\rm eff}}|^2 = e^{- \bar n}$ is the probability that nothing is emitted.
For a periodic source $\bar n = \varGamma\, {\cal T}$.
For a stationary solution $S_{\rm eff} = - \Delta E\, {\cal T}$, so that ${\rm Im}\, \Delta E = - \ha \varGamma$.
This is \rf{94} with $\Delta M^2 = 2 M \Delta E$.
For the string $J$ is replaced by the sources of the metric, the $B$-field and the dilaton,
and $|\td J (k)|^2$ summed over the polarizations is $|{\rm A}|^2$ in \rf{49}.}

This is the optical theorem in the semiclassical limit.
In the torus two-point function the imaginary part comes from cutting a long handle through a massless state and a heavy state $H'$.
For a semiclassical state the heavy line is replaced by the classical world sheet.
The two three-point functions $\langle H' | V | H \rangle$ and $\langle H | V^\dagger | H' \rangle$, summed over $H'$,
then become the two massless vertex operators evaluated on the classical solution at the two points $\s$ and $\td \s$ in \rf{508}.
The principal part in \rf{530} is the half-sum of the retarded and the advanced propagators,
which has support at the points with the light-like separation, $(X - \td X)^2 = 0$.
It gives the real part of \rf{508}, \ie the self-energy of the string due to the massless fields.

After the rotation of $\td \uptau$ to the Euclidean time the factor $i$ in \rf{508} is absorbed in the measure.
The resulting integral is singular at the real values of the Euclidean time where $(X - \td X)^2$ vanishes
(for the solution \rf{13} at $\td \s = \s$ and $| \td \uptau_{\rm E} - \uptau_{\rm E} | \approx 2.98$).
It is defined by the analytic continuation, as the integral in \rf{37}.
% is the self-energy of the string due to the massless fields.
For a string of the size $\sqrt{\a' N}$ it is of order $\gs^2 N^{-2}$, \ie of the same order as the imaginary part
(cf. the footnote to \rf{45}).

The  combination ${\cal C}$ vanishes at coincident points, which is related to the absence of the renormalization of the tension
of the fundamental string \ci{Dabholkar:1989jt,Buonanno:1998kx}.
Since $\del_+ X^\mu \del_+ X_\mu = 0$ and $\del_+ X^\mu \del_+^2 X_\mu = 0$, its expansion in $\Delta \s^\pm = \td \s^\pm - \s^\pm$ starts with
\be \la{510}
{\cal C} (\s, \td \s) = \fo\, \big( \del_+^2 X^m\, \del_+^2 X^m \big)\, \big( \del_-^2 X^k\, \del_-^2 X^k \big)\, \big( \Delta \s^+ \Delta \s^- \big)^2 + ... \ ,
\ee
which has the same structure as the numerator in \rf{67}.
This suggests that the real part \rf{67} and the exchange term \rf{508} are the two limits of one expression.

Let the two points be separated by $2 \pi z$ on the Euclidean world sheet, \ie $\Delta \s = \td \s - \s = 2 \pi\, {\rm Re}\, z$ and $\Delta \uptau_{\rm E} = 2 \pi\, {\rm Im}\, z$, and consider
\be \la{511}
\a'\, \Delta M^2 \simeq - {2\, \gs^2 \ov \pi\, \a'^2} \int_\cF {d^2 \tau \ov \tau_2^5} \int d^2 z\
\big\langle\, {\cal C} (\s, \td \s)\ \exp \big[ - { ( X - \td X )^2 \ov 4 \pi \a' \tau_2 } \big] \big\rangle \ ,
\ee
where the average is over the position of the first point.
The exponential factor is the zero-mode part \rf{402} of the propagator in the handle,
and ${\cal C}$ is the product of the two massless vertex operators at the ends of the handle summed over the polarizations.
Thus \rf{511} is the insertion of a handle in which only the massless states propagate, with its modulus integrated over the fundamental domain.

For small $z$ we have $\Delta \s^+ \Delta \s^- = - (2\pi)^2 |z|^2$ and $(X - \td X)^2 = 4 \pi^2 X'^p X'^p |z|^2$, so that
${\cal C} \to 4 \pi^4\, |z|^4\, (\del_+^2 X^m \del_+^2 X^m)\, (\del_-^2 X^k \del_-^2 X^k)$ according to \rf{510}.
Then \rf{511} is the first line of \rf{67}, and the integral over $\cF$ gives the factor ${\ze}(2)$.

For $(X - \td X)^2 \gg \a'$ the integral over $\tau$ is dominated by large $\tau_2$, where
\be \la{515}
\int_0^\infty {d \tau_2 \ov \tau_2^5}\ \exp \big[ - { (X - \td X)^2 \ov 4 \pi \a' \tau_2 } \big] = { 6\, (4 \pi \a')^4 \ov [ (X - \td X)^2 ]^4 }
\ee
is the proper-time representation of the massless propagator.
With $d^2 z \to  (2\pi)^{-2} d^2 \td \s$ and the average over $\s$ written as $\int_0^{2\pi} {d \s \ov 2\pi}$
the expression \rf{511} then becomes \rf{508}, with the same coefficient:
$- {2 \ov \pi \a'^2} \cdot 6\, (4 \pi \a')^4 \cdot (2\pi)^{-3} = - 384\, \a'^2$.

Thus the coefficient of the collision term \rf{67}, which is fixed by the normalization of the torus two-point function \rf{37},
and the coefficient of the exchange term \rf{508}, which is fixed by the gravitational coupling, are in agreement.
This relates the coefficient ${\ze}(2)$ of the real part to the coefficient $\gamma$ of the imaginary part in \rf{82}.
For the circular string one can check that the integrand of \rf{511} is the leading form of the exact integrand in \rf{37}
both at small $z$ for any $\tau$ and at large $\tau_2$.\foot{For the solution \rf{13} one has ${\cal C} = \fo \kappa^4\, |\sin \pi z|^4$ and
$(X - \td X)^2 = \kappa^2\, [ (2 \pi\, {\rm Im}\, z)^2 + 1 - {\rm Re} \cos (2 \pi z )]$.
For large $\tau_2$ the integrand in \rf{37} becomes
$\pi^{-4}\, |\sin \pi z|^4\, \exp [ - 4 \pi N \tau_2^{-1} ({\rm Im}\, z)^2 ]\ |1 - (\pi \tau_2)^{-1} \sin^2 \pi z|^{2(N-1)}$,
where the last factor is equal to $\exp [ - N (\pi \tau_2)^{-1} ( 1 - {\rm Re} \cos (2 \pi z) ) ]$ for $|\sin^2( \pi z)| \ll \tau_2 N^{-1/2}$.}

Eq. \rf{511} is established only in these two limits.
The integral over $z$ at large $\tau_2$ is defined by the analytic continuation, as in \rf{37}.
The massive states in the handle are not suppressed for $\tau_2 \sim 1$,
and the fact that at small separation the leading term is given by the massless vertex ${\cal C}$ is a property of the two-point functions \rf{37},\rf{103}.
%We did not show that \rf{511} captures the complete term of order $\gs^2 N^{-2}$ in the real part of the mass shift.

%\subsection*{Solutions with one harmonic}

\

$\bullet $\ \ \  As an example, let us consider the general solution with only the first harmonic excited \ci{Iengo:2006gm}.
In this case ${\rm t}_+$ and ${\rm t}_-$ are the unit circles in two planes ${\rm P}_+$ and ${\rm P}_-$,
and up to rotations the solution is labelled by the level $N$ and the two spins $J_1$, $J_2$ with $J_1 + J_2 \leq 2 N$.
One finds
\ba
& X'^m X'^m = \ha \kappa^2\, \big( 1 - a \cos 2 \s - b \cos 2 \uptau \big) \ , \la{512} \\
&\te  a = {J_1^2 - J_2^2 \ov 4 N^2} \ , \qquad \qquad
b = \big[ \big( 1 - {(J_1 - J_2)^2 \ov 4 N^2} \big) \big( 1 - {(J_1 + J_2)^2 \ov 4 N^2} \big) \big]^{1/2} \ . \la{514}
\ea
For $b = 0$ this is the solution \rf{65} with two unequal spins (with $a = q$ after a shift of $\s$), and for $a = 0$ it is a pulsating ring with $J_1 = J_2 = J < N$.
Since $|{\rm t}'_\pm| = 1$, the expression \rf{502} gives
\be \la{513}
\a'\, \Delta M^2 \Big|_{\rm coll} = - {4\, {\ze}(2)\, \gs^2 \ov N}\ F (a,b) \ , \qquad \qquad
F = \ha \int_0^\infty du\ u^2\, e^{-u}\, I_0 (a u)\, I_0 (b u) \ ,
\ee
where $I_0$ is the modified Bessel function.
For $b = 0$ this is \rf{66},\rf{105}.
For the pulsating ring, where $b^2 = 1 - J^2 N^{-2}$, it gives $\a' \Delta M^2 = - 2\, {\ze}(2)\, \gs^2 N^2 (3 N^2 - J^2)\, J^{-5}$.
In the imaginary part \rf{507} we get ${\cal W}^\pm_\nN = W_\nN (v_\pm)$, where $v_\pm$ are the lengths of the projections of $\hat k$ on ${\rm P}_\pm$,
so that $\gamma$ is also a function of $a$ and $b$.
Both $F$ and $\gamma$ are symmetric under $a \leftrightarrow b$.

For the solution \rf{65} with unequal spins the numerical evaluation of \rf{505} gives $\gamma = 33.40 + 295.1\, q^2 + 1111\, q^4 + ...$\ .
According to \rf{37},\rf{507}, this is a prediction for the imaginary part of the two-point function \rf{103} at large $N$,
\be \la{516}
N^4\ {\rm Im}\, {\cal M}^{(q)}_N \ \to \ {\te {1 \ov 8 \pi^3}}\, \gamma = 0.1346 + 1.190\, q^2 + 4.48\, q^4 + ... \ .
\ee
We checked this prediction.
The imaginary part of \rf{103} comes from a finite number of terms in the expansion of the integrand in powers of $e^{2 \pi i \tau}$,
and it can be found exactly for a given $N$.
The extrapolation of its values for $N \leq 120$ to large $N$ gives $0.1346 + 1.189\, q^2 + 4.47\, q^4 + ...$, in agreement with \rf{516}.

Both $F$ and $\gamma$ are finite for $J_2 \not= 0$ and diverge for $J_2 \to 0$, when the planes ${\rm P}_+$ and ${\rm P}_-$ have a common direction.
This is the case of the folded string and, more generally, of the ``squashing ellipse'' solution of \ci{Iengo:2006gm}, which has a fold at some moment of time.
Then the string can break, the imaginary part of the mass shift is not suppressed at large $N$ \ci{Iengo:2006gm},
and the collision limit \rf{67} does not give the leading term.
%%%%%%%%%%%%%%%%

%v2

\

$\bullet $\ \ \ The amplitude ${\rm A}$ in \rf{49} is the semiclassical limit of a heavy-heavy-light three-point function on the sphere.\foot{Its AdS analog is discussed in 
 \ci{Zarembo:2010rr,Costa:2010rz,Roiban:2010fe}.}
The massless vertex operator is evaluated on the classical solution created by the heavy states.
The term with a given $\nN$ in \rf{503} describes the emission of a massless state with the energy $\omega = 2 \nN \kappa^{-1}$.
By energy conservation the heavy state of mass $M$ then goes over into a heavy state of mass $M - \omega$.
The recoil energy is of relative order $N^{-1}$ and is neglected here.
At large $N$ one has $\a' M^2 \simeq 4N$ and $\kappa \simeq \a' M$.
A change of the level by $\Delta N$ thus changes the mass by $\Delta M = 2 \kappa^{-1} \Delta N$.
Hence the emission of the harmonic $\nN$ is the transition from the level $N$ to the level $N - \nN$.

%Since $\del M / \del N = 2 \kappa^{-1}$ at large $N$, the harmonic $\nN$ in \rf{503} is the transition to a state at the level $N - \nN$.
%The decay into two massless states corresponds to $\nN = N$ and is exponentially suppressed at large $N$.

The same rate is found  from the classical radiation of the 11d supergravity fields by the wrapped M2 brane.
Let the 11d metric be $\eta_{MN} + 2 \varkappa_{11} h_{MN}$ and the 3-form be $C_{MNP} = \sqrt2\, \varkappa_{11}\, {\rm C}_{MNP}$,
where $h_{MN}$ and ${\rm C}_{MNP}$ are canonically normalized and $\varkappa_{11}^2 = 2\pi R_{11}\, \varkappa_{10}^2$.
The action \rf{4} with the Wess-Zumino term $q\, T_2 \int C_3$, $q = \pm 1$, gives the linear coupling
\be
S_{\rm int} =  - \varkappa_{11} T_2 \int d^3 \xi\ \big[  \sqrt{-g}\, g^{\a\b}\, \del_\a X^M \del_\b X^N\, h_{MN}(X)  - \tfrac{\sqrt2\, q}{6} \varepsilon^{\a\b\gamma}\, \del_\a X^M \del_\b X^N \del_\gamma X^P\, {\rm C}_{MNP}(X)\big] \ . \la{517}
\ee
For the solutions \rf{5},\rf{6} the integrand depends on $\s'$ only through $X^{10} = R_{11} \s'$.
Hence the KK modes with the momentum $n R_{11}^{-1} \neq 0$ along the circle are not emitted.
For $n = 0$ the integral over $\s'$ gives the factor $2\pi R_{11} T_2 = T = (2\pi \a')^{-1}$.
The amplitude that follows from \rf{517} is then
\be
 {\rm A}^{(11)} = 2 \varkappa_{11} T \int d^2 \s\ \hat \eps_{\mu\nu}\, \del_+ X^\mu \del_- X^\nu\ e^{- i k \cdot X} \ , \qquad  \hat \eps_{\mu\nu} = 2\, \eps_{\mu\nu} + \eps_{10\, 10}\, \eta_{\mu\nu} - \sqrt2\, q\, \eps_{\mu\nu\, 10} \ . \la{519}
\ee
Here $\eps_{MN}$ and $\eps_{MNP}$ are the polarizations of the 11d graviton and 3-form,
normalized as $\eps_{MN} \eps^{* MN} = 1$, $\eps^M{}_M = 0$ and $\frac{1}{3!}\, \eps_{MNP} \eps^{* MNP} = 1$
(the RR components $\eps_{\mu\, 10}$ and $\eps_{\mu\nu\lambda}$ do not couple).

Let $T^{MN}$ be the Fourier transform of the source $\sqrt{-g}\, g^{\a\b} \del_\a X^M \del_\b X^N$ in \rf{517}.
It is conserved, so that the sum over the 44 graviton states is $T^{MN} T^*_{MN} - \tfrac19\, |T^M{}_M|^2$.
For the wrapped solutions the trace term cancels the contribution of $\eps_{10\, 10}$.
Adding the 84 states of the 3-form we find
\be \la{520}
\sum_{44 + 84} \big| {\rm A}^{(11)} \big|^2 = 2\pi R_{11}\, \sum_{64} \big| {\rm A} \big|^2 \ ,
\ee
where on the right-hand side ${\rm A}$ is the string amplitude \rf{49} summed over the 64 NS-NS polarizations $\eps^{\rm L}_\mu \eps^{\rm R}_\nu$.
The factor $2\pi R_{11}$ is cancelled by the phase-space integral over the momentum along the circle, which is $(2\pi R_{11})^{-1} \sum_n$.\foot{In 10d terms the 11d polarization $\eps_{MN} \propto P_{MN} - 9\, \delta^{10}_M \delta^{10}_N$,
where $P_{MN}$ is the projector on the 9 directions transverse to $k$ (including $x^{10}$), describes the dilaton.
The traceless polarizations in the 8 directions transverse to $k$ and $x^{10}$ describe the 10d graviton, and $\eps_{\mu\nu\, 10}$ describes the $B$-field.}
Eq. \rf{520} holds pointwise in $k$ and for any solution of the form \rf{5},\rf{6}.
Thus the rate of the classical radiation of the wrapped M2 brane is \rf{505}, and the corresponding imaginary part of the mass shift is \rf{507}.
For the circular solution \rf{13} eq.  \rf{520}  with explicit 11d polarizations gives  again  $\gamma = 33.40$.
%Of this rate $53\%$ is carried by the graviton, $46\%$ by the $B$-field and $1\%$ by the dilaton.

The amplitude ${\rm A}^{(11)}$ enters in the same way through the term in the M2 brane effective action
that comes from the tree-level exchange of the 11d supergravity fields between two points of the world volume,
\be \la{521}
S^{(11)}_{\rm eff} = \ha \int d^3 \xi\, d^3 \td \xi\ J^{(11)} (\xi)\, \Delta^{(11)}_F \big( X(\xi) - X(\td \xi) \big)\, J^{(11)} (\td \xi) \ .
\ee
Here $J^{(11)}$ stands for the sources of $h_{MN}$ and ${\rm C}_{MNP}$ in \rf{517}, and the tensor indices are suppressed.
On ${\mathbb R}^{1,9} \times S^1$ the propagator is the sum over the KK modes with the masses $m_n = |n| R_{11}^{-1}$,
\be \la{522}
\Delta^{(11)}_F (x, y) = {1 \ov 2\pi R_{11}} \sum_{n \in \ZZ} e^{i n y / R_{11}} \int {d^{10} p \ov (2\pi)^{10}}\ {e^{i p \cdot x} \ov p^2 + m_n^2 - i \varepsilon} \ .
\ee
The term \rf{521} is not part of the world-volume loop expansion.
It is of order $\varkappa_{11}^2 T_2^2\, 2\pi R_{11} = \varkappa_{10}^2 T^2$, \ie of the same order in $\gs$ as \rf{24}.
For the solutions \rf{5},\rf{6} the source does not depend on $\s'$, and the integrals over $\s'$ and $\td \s'$ keep only the term with $n = 0$ in \rf{522}.
Then \rf{521} becomes the bilocal expression \rf{508}, including its real part.
The imaginary part of \rf{521} comes from the term $i \pi\, \delta (p^2 + m_n^2)$ in \rf{522}, \ie from the emission of the on-shell 11d states.
According to \rf{520} it is equal to \rf{507}.
Thus the imaginary part of the mass shift is reproduced on the M2 brane side by the coupling to the 11d supergravity fields,
which provide the continuum of final states.
The real part \rf{17} comes instead from the 1-loop world-volume determinant, which is real for a stable solution.

\iffa
In the same way, the bilocal exchange of the 11d fields between two points of the M2 brane world volume reduces to \rf{508},
since the integrals over $\s'$ and $\td \s'$ remove the KK modes of the propagator.
Thus on the M2 brane side the imaginary part of the mass shift is a tree-level effect of the coupling to the 11d supergravity fields,
while the leading real part \rf{17} comes from the 1-loop 3d world-volume determinant.
\fi

%%%%%%%%%%%%%%%%%%%%%%%%%%%%%%

\section{On  the term  $\If\sim (\del \del X)^4$   in the string effective action \la{2002}}

The local term  in  \rf{24} with $\If$ given by \rf{25},\rf{28} appears also in other contexts.

Consider  a long straight string   in flat space $\mathbb R^{1, D-1}$ and choose 
 the static gauge $X^a = \s^a$ ($a=0,1$),   with  the rest of $D-2$ coordinates $X^i(\s)$ describing  the  transverse 
 fluctuations of the string.
To the leading order in the fluctuations the induced metric is flat and 
the second fundamental form  is $K^i_{ab} = \del_a \del_b X^i$.
Then the $K^4$ term in  \rf{28}  reduces to % which was derived using the equations of motion, gives
\be \la{97}
\If = 32\, \big( \del_+^2 X^i\, \del_+^2 X^i \big)\, \big( \del_-^2 X^j\, \del_-^2 X^j \big) + ... \ , \qquad \qquad \del_\pm = \ha (\del_0 \pm \del_1) \ ,
\ee
where dots stand for the terms of higher order in $X^i$ and  the terms proportional to the leading-order equations of motion $\del_+ \del_- X^i =0$ (which can be removed by a field redefinition).
%This is a quartic interaction with eight derivatives, which couples two left-moving and two right-moving modes of the string.

%\paragraph{Effective action of a long string.}
The invariants that are quartic in the second fundamental form are allowed eight-derivative interactions
in the effective action of a long string  (see, e.g., \ci{Aharony:2011gb,Aharony:2013ipa}).
%Their coefficients are not fixed by the target-space Lorentz symmetry alone.
There are two  such structures, $(K_{++} \cdot K_{++}) (K_{--} \cdot K_{--})$ and $(K_{++} \cdot K_{--})^2$.
The combination $\If$ in \rf{28} contains only the first of them.
%Thus \rf{24} is a particular term of this type, with the coefficient $\frac{1}{4\pi} {\ze} (2) R_{11}^2$ found from the M2 brane theory.

\

$\bullet $\ \ \ The term \rf{24} is induced at one loop when the long 
Green-Schwarz (GS) string is viewed as a limit of  the M2 brane wrapped on the 11d circle.
This can be checked using the 1-loop scattering amplitude of the transverse fluctuations
on the infinite M2 brane with the world volume $\mathbb R^{1,1} \times S^{1}_{R_{11}}$ \ci{Seibold:2024oyr}.
In terms of the canonically normalized fields $\bar X^i = \sqrt{T}\, X^i$, \rf{24} and \rf{97} give
% in Minkowski signature the interaction
\be \la{107}
\Delta {\cal L} = a_4\, \big( \del_+^2 \bar X^i\, \del_+^2 \bar X^i \big)\, \big( \del_-^2 \bar X^j\, \del_-^2 \bar X^j \big) + ... \ , \qquad \quad
a_4 = 8\,\pi^{-1}  {\ze} (2)\, R_{11}^2  \, T^{-2} = 32 \pi\, {\ze} (2)\, \gs^2\, \a'^3 \ .
\ee
Let the amplitude of the scattering of two fluctuations with the indices $i,j$ into two fluctuations with the indices $k,l$ be  represented as 
$A\, \delta_{ij} \delta_{kl} + B\, \delta_{ik} \delta_{jl} + C\, \delta_{il} \delta_{jk}$.
The tree-level   contribution of 
the vertex \rf{107} %couples two left-moving and two right-moving modes and 
has only  the transmission part, $\Delta A = \Delta C = 0 $, 
\be \la{108}
  \Delta B = \tfrac{1}{64}\, a_4\, s^4 =\tfrac{1}{8\pi}  {\ze} (2)\, R_{11}^2  T^{-2}\ s^4 \ ,
\ee
where $s$ is  the 2d Mandelstam variable. 
 This is the term of order $R_{11}^2$  that appears in the small $R_{11}$ expansion of the 1-loop   M2-brane 
scattering amplitude in  \ci{Seibold:2024oyr}.
%where the term of order $R_{11}^0$ is the 1-loop amplitude on the GS string.}
This check tests the tensor structure of the local term \rf{97} and not only its value on a particular classical solution.

\iffa 
%%%%%%%%%%%%%%%%%%%%
Another check is the energy of the string wound on the circle of radius $R$ in the state with one left-moving
and one right-moving quantum with the momenta $p_{\rm L} = p_{\rm R} = R^{-1}$, \ie the state \rf{59} with $N=1$.
For the fields in \rf{107} one has $\langle : \del_\pm^2 \bar X^i \del_\pm^2 \bar X^i : \rangle = (2 \pi R)^{-1} p_{\rm L,R}^3$,
so that the first-order correction to the energy is $\delta E = - 16\, {\ze}(2)\, \gs^2 \a'^3 R^{-7}$.
This gives $\a' \Delta M^2 = - 32\, {\ze}(2)\, \gs^2\, {\rm r}^{-6}$, which is the leading term at large ${\rm r}$ in \rf{62} with $N=1$.
%%%%%%%%%%%%%%%%%%
\fi 

\

%\paragraph{D-string action.}
$\bullet $\ \ \ The same term   \rf{97}  appears also  in the  effective action of the D-string. 
The low-energy  expansion of the 
disk amplitude of four massless open string states on a D-brane   corresponds  to the 
quartic term Dirac-Born-Infeld  action    with  the momentum-dependent factor 
%imes a function of the Mandelstam variables $s,t,u$,
%whose expansion in the abelian case is
\be \la{78}
1 + \tfrac{1}{24} \pi^2 \a'^2\, (s^2 + t^2 + u^2) + ... \ , \qquad \qquad s+t+u=0 \ .
\ee
In the case of the  D1-brane with the tension $T_{\rm D1} = (2\pi \a' \gs)^{-1}$   this  corresponds to 
the following term in the D1  effective action 
%Applied to the scattering of the transverse fluctuations of the D-string with the tension $T_{\rm D1} = (2\pi \a' \gs)^{-1}$,
%this implies that the D-string action contains the term
\be \la{79}
\Delta S_{\rm D1} = \tfrac{1}{4\pi} {{\ze} (2)\, \a' \ \gs^{-1}} \int d^2 \s\, \sqrt{-h}\ \If \ .
\ee
This is the 2d flat-space  part  of the  full  curvature-squared correction to the D-brane action \ci{Bachas:1999um,Wyllard:2001ye,Howe:2003sa}.

In type IIB theory the D-string at coupling $\td g$ is S-dual to the fundamental string at coupling $\gs = \td g^{-1}$.
The  string-frame metrics of the two descriptions are related by the constant factor $\gs^{-1}$.
Since the integral of $\sqrt{-h}\, \If$ has dimension of (length)$^{-2}$,
the term \rf{79} taken at the coupling $\td g= \gs^{-1}$ becomes the following term in the action of the fundamental string at coupling $\gs$
\be \la{80}
\Delta S_{\rm F1} = \tfrac{1}{4\pi} {{\ze} (2)\, \a'\, \gs^2 } \int d^2 \s\, \sqrt{-h}\ \If \ .
\ee
This has the same form and the same coefficient as the term in the 1-loop M2 brane effective action \rf{24}
(written in Minkowski signature), which is related  to the type IIA string.

The term \rf{80} is obtained from the weakly coupled D-string, \ie it refers to the type IIB fundamental string at large $\gs$.
The same coefficient is found for the type IIA string from the torus two-point function at small $\gs$ and from the M2 brane computation.
This suggests that this coefficient is not renormalized, \ie is protected by supersymmetry, and is the same in the two theories.

\

$\bullet $\ \ \ Let us comment on why such a protection may be expected.
Under the T-duality in a transverse direction the coordinate $X^i$ becomes a component of the vector field on the D-brane.
Then $\del_a X^i$ corresponds to the field strength $F$, and the second fundamental form $K^i_{ab} = \del_a \del_b X^i$ to $\del F$.
The counterpart of the $F^4$ term is the 4-derivative term in the Nambu action itself
(a constant $\del_a X^i$ describes a rotated flat brane, and the dependence on it is fixed by the Lorentz symmetry).
Thus  the term \rf{97} is the counterpart of the $(\del F)^4$ term,
\ie of the leading derivative correction to the Born-Infeld action that corresponds to the $\a'^2$ term in the amplitude in \rf{78}.

In a theory that has only 16 linearly realized supersymmetries, like the maximally supersymmetric Yang-Mills (SYM) theory,
the $F^4$ term is an integral over half of the superspace and is not renormalized beyond one loop \ci{Dine:1997nq}.
The $(\del F)^4$ term is an integral over the full superspace and is not expected to be protected there.
The brane action has in addition 16 non-linearly realized supersymmetries,
which relate the $(\del F)^4$ term to other terms of the same order, including the curvature-squared terms of \ci{Bachas:1999um}.

In the case of the D3-brane it was argued in \ci{Green:2000ke} that the coefficient of the $(\del F)^4$ and $(\del \del X)^4$ terms
is a modular function of the coupling that contains only the tree-level term proportional to ${\ze}(2)\, \gs^{-1}$,
the 1-loop term and the D-instanton corrections.
It is natural to expect that the term \rf{24} is protected  in the same sense. %for the same reason.
One indication is that $\If$ in \rf{28} vanishes on the purely left-moving or right-moving waves, which are BPS configurations.
This is similar to the $F^4$ term in four dimensions, which has the form $F_+^2 F_-^2$
in terms of the self-dual and the anti-self-dual parts of $F$ and vanishes on the self-dual fields  (cf.  \ci{Duff:1979bk}).

%%%%%%%%%%%%%%%%%%%%%%%%%%%%%%%%%%%%%%
\section{\la{2005}Energy of semiclassical M2  brane  in the light-cone gauge}

Here we describe the computation of loop corrections to the energy of the circular M2 brane solution \rf{13} in the light-cone gauge
of \ci{Bergshoeff:1987qx,deWit:1988wri}.

At  1-loop order   we will find 
 the same result \rf{16} as the computation in the static gauge of \ci{Beccaria:2025npl}
 but the light-cone gauge approach  has  several useful features:
 the $n=0$ sector is the free light-cone superstring,
the rotations in the planes $(1,2)$ and $(3,4)$ are realised linearly,
and the 1-loop correction to the mass is the expectation value of an effective Hamiltonian of the string modes.

The computation at 2-loop order is  non-trivial and  is structurally different from  2-loop 
 M2  brane  computations   in the static gauge \ci{Beccaria:2025xry,Beccaria:2025ahf,Tseytlin:2026ctl}
  due to the presence of  cubic interaction  vertices.

\subsection{1-loop correction \la{20055}}

We choose the light-cone directions as $X^\pm = \tfrac{1}{\sqrt 2} ( X^0 \pm X^9 )$.
%The light-cone gauge  is fixed   by $X^+ = \tfrac{1}{\sqrt 2} \kappa\, \tau$.
The transverse coordinates are  $X^i$ ($i=1,...,8$) and the coordinate $X^{10}$ of the 11d circle.
It is convenient to use the dimensionless coordinates $\XX^a$ ($a=1,...,9$) and the parameter $\mm$ defined by
\be \la{301}
\XX^i = \tfrac{\sqrt 2}{\kappa}\, X^i \ , \qquad \XX^9 = \tfrac{\sqrt 2}{\kappa}\, X^{10} \ , \qquad \qquad
\mm \equiv {\kappa \ov \sqrt 2\, R_{11}} \ . %= \sqrt{2 \jJ} \ ,
\ee
For the equal-spin solution $\mm=  \sqrt{2 \jJ}  $  where $\jJ$ was defined  in \rf{15}.
In the light-cone gauge $X^+ = \tfrac{1}{\sqrt 2} \kappa\, \uptau$ the M2 brane action \ci{deWit:1988wri} takes the form ($\xi=(\uptau,\s,\s')$)
\ba
& \qquad \qquad S = {\k^2\ov 8 \pi^2\a'} \int d^3 \xi\ L \ , \la{302} \\
L &= \ha \big( \del_\uptau \XX^a - \mm \{ {\vv}, \XX^a \} \big)^2 - \fo\, \mm^2\, \{ \XX^a, \XX^b \}^2
+ \tfrac{i}{2}\, \theta^T \big( \del_\uptau \theta - \mm \{ {\vv}, \theta \} \big) + \tfrac{i}{2}\, \mm\, \theta^T \g_a \{ \XX^a, \theta \} \ , \la{303} \\
& \qquad \qquad \{ F, G \} \equiv \del_\s F\, \del_{\s'} G - \del_{\s'} F\, \del_\s G \ . \la{304}
\ea
Here $\theta$ is a real 16-component spinor of $SO(9)$ and $\g_a$ are real symmetric $16 \times 16$ Dirac matrices.
The field ${\vv}$ is the gauge field of the area-preserving diffeomorphisms of the surface with the coordinates $(\s,\s')$, which are the residual symmetry in  the light-cone gauge.
They act as $\delta \XX^a = \mm \{ \eta, \XX^a \}$, $\delta \theta = \mm \{ \eta, \theta \}$ and $\delta {\vv} = \del_\uptau \eta+ \mm \{ \eta, {\vv} \}$.
%The overall factor in \rf{302} follows from \rf{3},\rf{14}.

The mass of the state is given by the Hamiltonian $H$ that corresponds to \rf{303},
\be \la{305}
\a' M^2 = 2 H \ .
\ee

The M2 brane wrapped on the 11d circle is described by (cf. \ci{deWit:1997zq,Sekino:2001ai})
\be \la{306}
\XX^9 = \mm^{-1} \s' + Y \ ,
\ee
where $Y$ is periodic in $\s'$.
Then \rf{303} becomes
\ba
L &= \ha \big( \dot \XX^i - \mm \{ {\vv}, \XX^i \} \big)^2 + \ha \big( \dot Y - {\vv}' - \mm \{ {\vv}, Y \} \big)^2
- \ha \big( \XX'^i - \mm \{ Y, \XX^i \} \big)^2 - \fo\, \mm^2\, \{ \XX^i, \XX^j \}^2 \nonumber \\
& \quad + \tfrac{i}{2}\, \theta^T \big( \dot \theta - \mm \{ {\vv}, \theta \} \big) - \tfrac{i}{2}\, \theta^T \g_9 \big( \theta' - \mm \{ Y, \theta \} \big)
+ \tfrac{i}{2}\, \mm\, \theta^T \g_i \{ \XX^i, \theta \} \ . \la{307}
\ea
The brackets $\{.,.\}$ defined in \rf{304} vanish for the fields that do not depend on $\s'$.
Thus for such fields and for $Y = {\vv} = 0$ the Lagrangian \rf{307}  becomes the 
 quadratic one  of the type IIA superstring in the light-cone gauge.

%\subsection{Quadratic action of the KK modes}

%In the inertial frame the 8 bosonic and the 8 fermionic modes with the momentum $k$ in $\s$ have the same frequency $|k|$.
%This is the cancellation mentioned below \rf{14}.
Let us consider a general configuration $\bar \XX^i (\uptau, \s)$ of the string coordinates and denote
its derivatives as 
\be \la{309}
V^i = \del_\s \bar \XX^i \ , \qquad \qquad W^i = \del_\uptau \bar \XX^i \ .
\ee
Let us expand the fields  in the Fourier modes in $\s'$ as in \rf{83} (both bosons and fermions are assumed to be periodic). 
We fix the residual gauge symmetry by the condition $Y = 0$ for the modes with $n = 0$ and by the condition $\bar \XX'^i \td \XX^i = 0$ for the KK modes of the fluctuation $\td \XX^i = \XX^i - \bar \XX^i$.
The corresponding ghosts decouple.
%We shall assume that the fermions are periodic in $\s'$.
Since the $n=0$ sector is free, its contribution to the 1-loop energy vanishes.

The part of \rf{307} that is quadratic in the KK modes of $\td \XX^i$, $Y$, ${\vv}$ and $\theta$ is
(here $F'\equiv \del_\s F$) 
\ba
L'&= \ha \big( \dot \XXX^i + \mm\, \del_{\s'} {\vv}\, V^i \big)^2 + \mm\, W^i \big( \del_{\s'} {\vv}\, \XXX'^i - {\vv}'\, \del_{\s'} \XXX^i \big) + \ha \big( \dot Y - {\vv}' \big)^2 \nonumber \\
& \quad - \ha \big( \XXX'^i + \mm\, \del_{\s'} Y\, V^i \big)^2 - \mm\, V^i \big( \del_{\s'} Y\, \XXX'^i - Y'\, \del_{\s'} \XXX^i \big)
- \ha\, \mm^2 \big[ V^j V^j\, \del_{\s'} \XXX^i\, \del_{\s'} \XXX^i - ( V^i \del_{\s'} \XXX^i )^2 \big] \nonumber \\
& \quad + \tfrac{i}{2}\, \theta^T \dot \theta - \tfrac{i}{2}\, \theta^T \g_9\, \theta' + \tfrac{i}{2}\, \mm\, \theta^T \g_i V^i\, \del_{\s'} \theta \ . \la{310}
\ea
%Thus the KK modes couple only to the derivatives of the string coordinates.
On the mode with the KK level $n$ one has $ \del_{\s'} \to i n$.
The field ${\vv}$ has no kinetic term and can be eliminated.
For the solution \rf{308} considered below, for which $V^i V^i = 1$,
the remaining fields have the mass $\bar m_n = |n|\, \mm$
(which is the same as the mass $m_n$ in \rf{21} in the units of the world-sheet metric $h_{ab} = \ha \kappa^2 \eta_{ab}$).

The solution \rf{13}   may be written as 
\be \la{308}
\bar \XX^i = \tfrac{1}{\sqrt 2}\, \big( \cos (\uptau + \s) , \ \sin (\uptau + \s) , \ \cos (\uptau - \s) , \ \sin (\uptau - \s) , \ 0, 0, 0, 0 \big) \ , \qquad \qquad Y = {\vv} = 0 \ .
\ee
Its energy is $H = 2 J$, in agreement with \rf{14} and \rf{305}.
For this solution 
 the coefficients in \rf{310} are constant in the frame that rotates with the solution.
In this frame $V^i$ and $W^i$ have the following 
 constant components in the basis of the radial and the angular directions of the two planes,
 $
 V^i= \tfrac{1}{\sqrt 2} ( 0, 1, 0, -1, 0, 0, 0, 0 )$, $ W^i= \tfrac{1}{\sqrt 2} ( 0, 1, 0, 1, 0, 0, 0, 0 )$, 
and the derivatives of the fluctuations are shifted by the generators of the rotations.
The fermions are rotated as $\theta = \exp \big[ - \ha (\uptau + \s)\, \g_{12} - \ha (\uptau - \s)\, \g_{34} \big]\, \td \theta$.

Let $\w$ and $p$ be the frequency and the momentum in $\s$ in the rotating frame.
%and let $M \equiv \bar m_n$.
For the fluctuations in the 4 directions orthogonal to the two planes one finds $\w^2 = p^2 + \bar m_n^2$.
The remaining bosonic fields give one more mode with $\w^2 = p^2 + \bar m_n^2$ and three modes with
\be \la{311}
\w^2 = p^2 + \bar m^2_n + {\rm u} \ , \qquad \qquad
{\rm u}^3 - 8\, {\rm u}^2 - \big( 16 p^2 + 8 \bar m^2_n - 16 \big)\, {\rm u} + 32 \bar m_n^2 = 0 \ , \qquad 
\ \ \   \bar m_n \equiv  |n|\, \mm\ . 
\ee
The fermionic frequencies are the eigenvalues of the matrix
\be \la{312}
H_F = \tfrac{i}{2}\, ( \g_{12} + \g_{34} ) - p\, \g_9 - \tfrac{i}{2}\, \g_9\, ( \g_{12} - \g_{34} ) \pm \tfrac{1}{\sqrt 2}\, \bar m_n\, ( \g_2 - \g_4 ) \ ,
\ee
where the sign is that of $n$,  and $\g_2$, $\g_4$ are the Dirac matrices that correspond to the angular directions of the two planes.
The resulting frequencies  are
\be \la{313}
\w^2 = p^2 + \bar m_n^2 + 1 \pm \sqrt{ 4 p^2 + 2 \bar m_n^2 } \ ,
\ee
each with the multiplicity 4.
They  are the same as in the static gauge.

According to \rf{305} the 1-loop correction to the mass is 
\be \la{777}
\a' \Delta M^2 = 2 H_1\ , \qquad \qquad 
H_1 =  \sum_{n}   H_{1,n}   \ , \qquad \ \ \   H_{1,n}  =\ha  \sum_p  \big( \sum \w_{\rm B} - \sum \w_{\rm F} \big) \ , \ee
where $H_1$  is the same as $\rE_1$ in \rf{12}.
%(here $w$ are the frequencies denoted by $\omega$ in \rf{12}).
Replacing the sum over $p$ by the integral one finds for the contribution of  KK level $n$
\be \la{314}
H_{1,n}=\ha \int_{-\infty}^{\infty} dp\ \big( \sum \w_{\rm B} - \sum \w_{\rm F} \big) = - {2  \bar m_n^{-2}} - \tfrac{76 }{15\,}   \bar m_n^{-6} + {\cal O}(\bar m_n^{-10}) \ .
\ee
The sum over $n \not= 0$ with $\bar m_n^2 = 2 n^2 \jJ$ then gives the   same result as in  \rf{16}.

%\subsection{Effective Hamiltonian of the string modes}

Let us note that in  the light-cone  gauge the 1-loop correction to the  M2 brane     energy has a simple interpretation.
The  energy of the KK modes in a given configuration of the string modes defines the

 effective Hamiltonian $\Delta H$ of the string.\foot{The question of whether the KK modes of the wrapped light-cone supermembrane correct the string action at small $R_{11}$
was addressed in \ci{Sekino:2001ai}.
There the terms of order $R_{11}^0$, $R_{11}$ and the 1-loop terms of order $R_{11}^2$ were shown to cancel
in a formal expansion in which the propagators of the KK modes are ultra-local.
The finite term of order $R_{11}^2$ in \rf{24} comes from the momenta of the order of the KK mass
and is not captured by such an expansion.}
According to \rf{310} it depends on the string coordinates only through their derivatives 
$V^i$ and $W^i$ in \rf{309}.
The 1-loop correction to the mass of a string state is then the expectation value of $2\, \Delta H$ in this state,  which for a state of a large level $N$ is approximated by
 its  value on the classical solution.

At the leading order in the inverse mass of the KK modes $\Delta H$ should be given by the local functional  as in \rf{27},\rf{29}.
We checked this by computing the second variation of the 1-loop effective action of the KK modes near $\bar \XX^i$  directly from \rf{310}.
On the solutions of the string equations it agrees with the second variation of \rf{29}.
%This  check of \rf{27} that does not use the heat kernel expansion.

As an application, consider a class of 
 solutions with the same left-moving and right-moving modes as in \rf{13},\rf{65}
\be \la{315}
X^1 + i X^2 = A\, e^{i (\uptau + \s)} + C\, e^{i (\uptau - \s)} \ , \qquad \qquad
X^3 + i X^4 = B\, e^{i (\uptau + \s)} + D\, e^{i (\uptau - \s)} \ ,
\ee
where the coefficients are normalized so that $|A|^2$, $|B|^2$, $|C|^2$, $|D|^2$ are the action variables of the four oscillators.
The solution \rf{13} corresponds to $B = C = 0$, $|A|^2 = |D|^2 = J$, and the solution \rf{65} to $C = - A$, $D = B$.
Evaluated on  \rf{315} the expression  for ${\cal I}_4$ in \rf{29} does not depend on $\uptau$, and \rf{27} gives
\ba \la{316}
&\a' \Delta M^2 = - 32\, {\ze}(2)\, \gs^2\ I_{\rm L} I_{\rm R}\
{ ( I_{\rm L} + I_{\rm R} )^2 + 2 |U|^2 \ov \big[ ( I_{\rm L} + I_{\rm R} )^2 - 4 |U|^2 \big]^{5/2} } \ ,
\\
\la{317}
&I_{\rm L} = |A|^2 + |B|^2 \ , \qquad I_{\rm R} = |C|^2 + |D|^2 \ , \qquad U = A \bar C + B \bar D \ .
\ea
For $U = 0$ and $I_{\rm L} = I_{\rm R} = J$ this is the leading term in \rf{17}.
For the solution \rf{65} one has $I_{\rm L} = I_{\rm R} = \ha (J_1 + J_2)$ and $|U| = q\, I_{\rm L}$, and \rf{316} becomes \rf{66}.\foot{Let us  make the following comment.
The states $| N-m, m, m, N-m \rangle$ with the occupation numbers of the four oscillators labelled by $m = 0, ..., N$
have the same level $N$ and the same spins $J_1 = J_2$ as the state $| N, 0, 0, N \rangle$ that corresponds to \rf{13}.
In the quantum theory $A, B, C, D$ become the annihilation operators $a, b, c, d$ of the four oscillators, so that $U = c^\dagger a + d^\dagger b$.
On these states $U^\dagger U = {\rm j} ({\rm j}+1)$, where ${\rm j}$ is the spin of the $SU(2)$ subgroup of the rotations
that acts on $(X^1 + i X^2 , X^3 + i X^4)$ as on a doublet,
while the normal-ordered product is $: U^\dagger U : \ = {\rm j} ({\rm j}+1) - N$.
The classical expression \rf{316} does not fix the ordering,
\ie it determines only the differences of the mass shifts of the states with different ${\rm j} \ll N$.
For $I_{\rm L} = I_{\rm R} = N$ it gives
$\a' \Delta M^2 ({\rm j}) - \a' \Delta M^2 (0) = - 12\, {\ze}(2)\, \gs^2\, {\rm j} ({\rm j}+1)\, N^{-3} + ...$.
The state $| N, 0, 0, N \rangle$ is a superposition of the states with ${\rm j} = 0, ..., N$,
with the average value of ${\rm j} ({\rm j}+1)$ equal to $N$.
This is in agreement with the fact that it does not belong to a single representation of the rotation group for $N > 1$.
The   above splitting contributes to the diagonal matrix element of the mass operator in this state only at the order $\gs^2 N^{-2}$.}

%v3 begin: Appendix on the 2-loop computation in the light-cone gauge rewritten (02/12/26): notation of Appendix \ref{2005}, shortened

\subsection{2-loop correction %to the M2  brane energy  in the light-cone gauge
 \la{2006}}

Let us now  extend the computation of Appendix \ref{20055} to the 2-loop order,
using the  action \rf{302},\rf{303} and the  solution \rf{308}.
The aim is to find the first coefficients in the expansion \rf{18} of the 2-loop correction $\mre _2$ in $\a' E^2$ in  \rf{178}  at large $\jJ$.

For the solution \rf{308} the overall factor in the action \rf{302} is  equal  to ${1 \ov 2 \pi^2}  J$, so that the 
expectation value of the 
Hamiltonian in \rf{305} has the expansion
\be H = 2 J + H_1 + J^{-1} H_2 + ...  \ . \la{888} \ee
Here $H_1 = \mre _1$ is the 1-loop term  in  \rf{777}
and $H_2$ is $2 \pi^2$ times the sum of the 2-loop vacuum graphs for the Lagrangian \rf{303}.
Comparing \rf{305} with \rf{178} we get
\be \la{319}
\a' M^2 = 4 J + 2\, \mre _1 + 2\, J^{-1}\, \td{\mre }_2 + ... \ , \qquad \qquad
\td{\mre }_2 \equiv \mre _2 + \tfrac18\, \mre _1^2 = H_2 \ .
\ee
Thus the light-cone gauge gives directly the combination that enters the  correction to the mass.

Since the  string-level $n=0$ sector is free, each 2-loop graph must contain  a loop of the KK modes.
There are two types of such contributions:

(i)  All lines carry the momenta of the order of the mass $\bar m_n$ of the KK modes
(this includes the graphs in which one of the lines is an $n=0$ mode with such a momentum);
 the sums over the momenta in $\s$ direction  may be replaced by the integrals.

(ii)  One  line is that of  an $n=0$ mode with the momentum of order one.
This is the correction to the expectation value of the 1-loop effective Hamiltonian $\Delta H$ of Appendix \ref{20055}
% (see discussion  below \rf{314})  due to the quantum fluctuations of the string modes,
\be \la{320}
\langle\, \Delta H\, \rangle = \Delta H_{\rm cl} + {2 \pi^2  J^{-1}}\, \big[\, \ha \sum_{r\, \in\, {\rm B}} \delta \w_r - \ha \sum_{r\, \in\, {\rm F}} \delta \w_r \big] \ .
\ee
Here $\Delta H_{\rm cl} = \mre _1$ is the value of $\Delta H$ on the solution,
and the sums are over the bosonic and the fermionic oscillators of the string.
$\delta \w_r$ is the shift of the frequency of the oscillator $r$ that results from adding $\Delta H$ to the Hamiltonian
of the Lagrangian \rf{303}, \ie it is defined without the overall factor ${1 \ov 2 \pi^2} J$ in \rf{302}.
The inverse of this factor plays the role of the Planck constant, which gives the coefficient $2 \pi^2 J^{-1}$ in \rf{320}.
For the two oscillators that are excited in \rf{308} $\delta \w_r$ is the derivative of $\Delta H_{\rm cl}$
over the action variable of the oscillator in the same normalization.

The solution \rf{308} corresponds to the state $| N, 0, 0, N \rangle$,
in which the two oscillators excited in \rf{308} have the occupation numbers $N$ (cf. the footnote in Appendix \ref{20055}).
The mass shift computed here is the expectation value of $2 H$ in this state, as is the torus two-point function \rf{37}.
With the above prescription for $\delta \w_r$ of the two excited oscillators,
the parameter $J$ in $\mre_1$ and $\td{\mre}_2$ is then to be identified with $N$,
and not with the spin $J = N+1$ of this state in \rf{32}.

%The mass is found as the diagonal matrix element of $2 H$ in the state $| N, 0, 0, N \rangle$,
%so that $J$ in the expressions below is the level $N$ of this state.
 % used in Appendix \ref{20055}  the propagators of the KK modes  have  complicated  form.
Our starting point is the Lagrangian \rf{303}  which  is that of the dimensionally reduced 10d super Yang-Mills theory
with the gauge group of the area-preserving diffeomorphisms and  ${\vv}$ as the  corresponding gauge field.

Instead of the gauge used in Appendix \ref{20055}
it is natural to use the background-field gauge, as in the 2-loop computations in the matrix theory \ci{Becker:1997xw}
(this gauge was used for the wrapped supermembrane in \ci{Sekino:2001ai}).
 
Let $\bar \XX^a$ ($a = 1, ..., 9$) be the background field    with $\bar \XX^i$  given in 
  \rf{308} and $\bar \XX^9 = \mm^{-1} \s'$. Let us set 
 $\XXX^a = \XX^a - \bar \XX^a$, so that $\XXX^9 = Y$ in \rf{306}.
We define the operators
\be \la{321}
\DD_0 = \del_\uptau  \ , \qquad \qquad \DD_a = \mm\, \{ \bar \XX^a, \, \cdot\,  \} \ , \qquad {\rm i.e.} \qquad
\DD_9 = - \del_\s \ , \qquad \DD_i = \mm\, V^i\, \del_{\s'} \ ,
\ee
where $V^i$ and $W^i$ are given by \rf{309}.
Their non-zero commutators are $[ \DD_0, \DD_i ] = \mm\, W'^i\, \del_{\s'}$ and $[ \DD_9, \DD_i ] = - \mm\, V'^i\, \del_{\s'}$,
where primes  on fields are derivatives over  $\s$. 

We add to \rf{303} the gauge-fixing term $- \ha\, (\DD_0 {\vv} + \DD_a \XXX^a)^2$.   Using that  on the   solution  \rf{308} one has  $V^i V^i = 1$, the quadratic part of the bosonic Lagrangian  and the ghost Lagrangian become
\ba
L_2 &= - \ha\, {\vv}\, \Delta\, {\vv} + \ha\, \XXX^a \Delta\, \XXX^a + 2\, {\vv}\, [ \DD_0, \DD_a ]\, \XXX^a + \XXX^a\, [ \DD_a, \DD_b ]\, \XXX^b \ , \la{323} \\
L_{\rm gh} &= - \bar c\, \Delta\, c + \bar c\, \DD_0\, (\mm \{ c, {\vv} \} )+ \bar c\, \DD_a\, (\mm \{ c, \XXX^a \}) \ ,\qquad \ \ \ \Delta  \equiv - \del_\uptau^2 + \del_\s^2 + \mm^2 \del_{\s'}^2 \ .  \la{324}
\ea
The  bosonic interaction terms are
\ba
% \la{324} \\
&L_3 = - \big( \DD_0 \XXX^a + \DD_a {\vv} \big)\, \mm \{ {\vv}, \XXX^a \} - \DD_a \XXX^b\ \mm \{ \XXX^a, \XXX^b \} \ , \quad \la{325}
\\
&L_4 = \ha\, \mm^2 \{ {\vv}, \XXX^a \}^2 - \fo\, \mm^2 \{ \XXX^a, \XXX^b \}^2 \ . \la{326}
\ea
The fermionic terms are the same as in \rf{303}.
%This gauge is used for all modes including the ones with $n=0$.

In the rotating frame used in  Appendix \ref{20055} all coefficients  in the Lagrangian are constant.
With $\w$ and $p$ being the frequency and the momentum in $\s$ direction and $n$  being the $\s'$ momentum  number (KK level),
the operator in \rf{323} acting on the 10 fields $({\vv}, \XXX^i, Y)$ is
\be \la{328}
K_{\rm B} = \begin{pmatrix}
- D & 2 i n\, \mm\, W'^T & 0 \\
- 2 i n\, \mm\, W' & \ D + 2 i (\w + p)\, {\rm R}_1 + 2 i (\w - p)\, {\rm R}_2 \ & 2 i n\, \mm\, V' \\
0 & - 2 i n\, \mm\, V'^T & D
\end{pmatrix}, \qquad 
D \equiv \w^2 - p^2 - \bar m_n^2 \ .
\ee
Here ${\rm R}_1$ and ${\rm R}_2$ are the generators of the rotations in the planes $(1,2)$ and $(3,4)$,
and the  8-vectors $V'^i$ and $W'^i$ have the constant components  
$- \tfrac{1}{\sqrt 2} ( 1, 0, 1, 0, 0, 0, 0, 0 )$ and $\tfrac{1}{\sqrt 2} ( - 1, 0, 1, 0, 0, 0, 0, 0 )$.
The Fourier image  of the ghost operator $-\Delta$ in \rf{324}  is $- D$.
One finds that
\be \la{329}
\det K_{\rm B} = - D^7\, \big[\, D^3 - 8\, D^2 - ( 16 p^2 + 8 \bar m_n^2 - 16 )\, D + 32 \bar m_n^2\, \big] \ .
\ee
The ghost contribution  cancels two factors of $D$, and the rest  reproduces  the bosonic spectrum in  \rf{311}.

The advantage of this background field gauge is that the leading term in each propagator is proportional to $D^{-1}$,
while the remaining terms in \rf{328} are linear in $\w$, $p$ and $n\, \mm$ and can be treated as a perturbation.
The same applies to the fermionic propagator.

Let us first consider the ``KK'' contribution (i), in which all lines carry the momenta of order $\mm$.
%Let us first consider the ``KK'' contribution  given by graphs in which all lines carry the momenta of order $\bar m_n$ with $n\not=0$. 
They are the figure-eight  graph with the vertex in  \rf{326} and the sunset graphs with the bosonic vertices \rf{325},
with the ghost vertices in \rf{324} and with the fermionic vertices in \rf{303}.
Let ${\rm V}_4$, ${\rm V}_3$, ${\rm V}_{\rm gh}$ and ${\rm V}_{\rm F}$ denote the corresponding symmetrized vertices
and $K_{\rm F}$ the fermionic operator.
In terms of the Euclidean momenta $k_r = ( - i \w_r, p_r )$ of the three lines, with $k_1 + k_2 + k_3 = 0$ and $n_1 + n_2 + n_3 = 0$, we get for the 2-loop correction in \rf{319}
\ba
\td{\mre }_2 \Big|_{\rm KK} &= \sum_{n_1, n_2} \int {d^d k_1\, d^d k_2 \ov \pi^d}\ \Big[\,\te 
{1 \ov 96}\, {\rm V}_3\, {\rm V}_3\, K_{\rm B}^{-1} K_{\rm B}^{-1} K_{\rm B}^{-1} - {1 \ov 64}\, {\rm V}_4\, K_{\rm B}^{-1} K_{\rm B}^{-1} \nonumber \\
& \qquad \qquad \qquad \te - {1 \ov 16}\, D_1^{-1} \, D_2 ^{-1} {{\rm V}_{\rm gh}\, {\rm V}_{\rm gh}\, K_{\rm B}^{-1} }
- {1 \ov 32}\, {\rm tr} \big( {\rm V}_{\rm F}\, K_{\rm F}^{-1}\, {\rm V}_{\rm F}\, K_{\rm F}^{-1} \big)\, K_{\rm B}^{-1}\, \Big] \ . \la{330}
\ea
The term of order $4 + 2 q$ in the expansion of the propagators and the vertices in powers of the background gives the term of order $\jJ^{-q}$.
The numerators are averaged over the rotations of the two-dimensional momenta $k_r$,
and the resulting integrals with the denominators $k_r^2 + \mu_r^2$, where $\mu_r \equiv \bar m_{n_r}= |n_r|\, \mm$, are continued to $d = 2 - 2 \eps$ dimensions.

Given that  $n_1 + n_2 + n_3 = 0$, the largest of the three masses is the sum of the other two, e.g. $\mu_3 = \mu_1 + \mu_2$.
In this case the 2-loop vacuum integrals reduce to the products of the 1-loop ones \ci{Davydychev:1992mt}.
For example,
\be \la{331}
\int {d^d k_1\, d^d k_2 \ov \pi^d}\ \prod_{r=1}^3 { 1 \ov k_r^2 + \mu_r^2 }
= { (2 - d)\, \Gamma^2 ( 1 - \tfrac{d}{2} ) \ov 2\, (d - 3) }\
\Big[ ( \mu_1 \mu_3 )^{d-3} + ( \mu_2 \mu_3 )^{d-3} - ( \mu_1 \mu_2 )^{d-3} \Big] \ .
\ee
Since  $\mu_3 = \mu_1 + \mu_2$ the bracket in \rf{331} vanishes at $d=2$, which cancels the pole of the coefficient.
The integral is then finite for $d \to 2$,
\be \la{3380}
\int {d^2 k_1\, d^2 k_2 \ov \pi^2}\ \prod_{r=1}^3 { 1 \ov k_r^2 + \mu_r^2 }
= { 2 \ov \mu_1 \mu_2 \mu_3 }\ \Big[ \mu_1 \log { \mu_3 \ov \mu_1 } + \mu_2 \log { \mu_3 \ov \mu_2 } \Big] \ .
\ee
For $\mu_1 = \mu_2$ this is equal to $2\, \mu_1^{-2} \log 2$.

The integrals with other powers of the propagators have the same structure as \rf{331},
and the sums over $n_1$, $n_2$ are then expressed in terms of the products of the $\ze$-functions.

The sum in \rf{330} includes the terms in which one of $n_r$ vanishes, \ie one line is an $n=0$ mode with the momentum of order $\mm$.
Then one of the masses in \rf{331} is zero.
The limit $\mu_1 \to 0$ of \rf{331} is finite for $d > 2$, where the bracket becomes $\mu_2^{2d-6}$,
and it is then continued to $d = 2 - 2 \eps$.

We find that the terms of order $\jJ^{2}$, $\jJ$, $\jJ^{0}$ and $\jJ^{-1}$ cancel in the sum of the graphs in \rf{330}.
The absence of the term $\jJ^0$ means that $c_{2,0} = 0$  as in \rf{18}, i.e. there is no correction to the spectrum of the free string.
The term $\jJ^{-1}$ is the one in which a logarithmic UV divergence of the 2-loop M2 brane effective action could appear,
and for the solution \rf{308} there is neither a pole in $\eps$ nor a finite part.

Let us comment on the dependence on the regularization.
The prescription used here, in which the algebra in the numerators is done in two dimensions
and only the scalar integrals are continued to $d$ dimensions, is a version of the dimensional reduction regularization.
A change of a regularization that preserves the symmetries of the 3d theory can only add a finite local term
of the form $T_2^{-1} \int d^3 \xi \sqrt{-g}\ {\rm O}_6$, where ${\rm O}_6$ is an invariant of dimension 6.
On the solutions \rf{5},\rf{6} it is proportional to $R_{11}^2$, \ie it contributes only at the order $\jJ^{-1}$.
Thus the coefficients of $\jJ^{-2}$ and of the higher terms should not depend on the regularization.\foot{
As a check, we repeated the computation with the average over the rotations done in $d$ dimensions.
The coefficient of $\jJ^{-2}$ in \rf{332} is the same, while the term of order $\jJ^{-1}$ does not cancel.
The coefficient of $\jJ^{-3}$ in the KK contribution \rf{332} also changes (to $- {95 \ov 24}\, {\ze}(6)$).
This contribution contains poles in $\eps$ that come from the terms with one of $n_r$ equal to zero (cf. the limit $\mu_1 \to 0$ of \rf{331}),
so that a change of the numerators at order $\eps$ changes its finite part.
A comparison of the total coefficient in \rf{334} requires the string contribution \rf{333} found in the same prescription.}

The first non-zero terms are\foot{The contributions of the figure-eight graph and of the bosonic, ghost and fermionic sunset graphs to the coefficient of $\jJ^{-2}$
are $8.8890$, $-27.0175$, $0.2484$ and $-17.8366$, with the sum $-35.7167 = - 33\, {\ze}(4)$.
In \rf{337} the bosons and the fermions contribute $\mp 16\, \ell^3$ to ${\rm p}_1$, and both contributions to ${\rm p}_2$ vanish.} %\foot{If the average over the rotations is done in $d$ dimensions instead of two,
%the coefficient of $\jJ^{-2}$ in \rf{332} is the same,
%while the term of order $\jJ^{-1}$ does not cancel and the coefficient of $\jJ^{-3}$ changes to $- {95 \ov 24}\, {\ze}(6)$.
%The prescription used here is the one for which the terms of order $\jJ^{2}, ..., \jJ^{-1}$ cancel for any $\eps$.}
\be \la{332}
\td{\mre }_2 \Big|_{\rm KK} = - 33\, {\ze}(4)\, \jJ^{-2} + \tfrac{67}{48}\, {\ze}(6)\, \jJ^{-3} + \OO ( \jJ^{-4} ) \ .
\ee
Let us now turn to the second  ``string''  type of  2-loop contribution in \rf{320}  involving  $n=0$ modes. 
The shifts $\delta \w_r$ are given by the on-shell values of the self-energy of the $n=0$ modes due to the loop of the KK modes,
which are found from the same expression \rf{330}.
The contributions of the $n=0$ modes  of the unphysical  fields  (${\vv}$, $Y$ and the ghosts) cancel.

Let $\ell = 1, 2, ...$ be the mode number of the string oscillator, i.e. its momentum in $\s$ in the inertial frame.
At the order $\mm^{-2q}$ the contribution to $\td{\mre }_2$ of the 8 bosonic and the 8 fermionic oscillators with the mode number $\ell$
is 
\be \la{337}  2\, {\ze}(2q)\, \mm^{-2q}\, {\rm p}_q (\ell) \ , \qquad \ \ 
{\rm p}_1 = {\rm p}_2 = 0 \ , \qquad \qquad {\rm p}_3 = - \tfrac{464}{3}\, \ell \ .
\ee
For $q = 1, 2$ the contributions of the bosons and the fermions cancel for each $\ell$,
so that the string modes do not contribute to $\td{\mre }_2$ at the orders $\jJ^{-1}$ and $\jJ^{-2}$.
For $q= 3$ the sum over $\ell$ defined by $\sum_\ell \ell \to {\ze}(-1) = - {1 \ov 12}$ gives ${116 \ov 9}$,\foot{The contribution of an $n=0$ mode with the momentum of order one is the difference between the sum over its momentum in $\s$
and the corresponding integral, which is already included in \rf{330}.
This difference is given by the Euler-Maclaurin terms at the point where the frequency $|\ell|$ of the string mode is not smooth,
\ie by the $\ze$-function values of the sums of the powers of $\ell$.}
%\foot{The
%difference between the sum over the momentum of the $n=0$ mode and the corresponding integral, which is included in \rf{330},
%is given by the Euler-Maclaurin terms at the point where the frequency $|\ell|$ of the string mode is not smooth.}
and the replacement of $\delta \w_r$ for the two excited oscillators mentioned below \rf{320} adds ${32 \ov 3}$.\foot{The
self-energy gives the second variation of $\Delta H_{\rm cl}$, which contains also its second derivative over the action variable.
The latter is absent in the expectation value in a state with a given number of quanta.
For $q = 3$ each of the two excited oscillators contributes $- {23 \ov 15}$ to ${\rm p}_3 (1)$,
while the derivative of the term of order $\jJ^{-3}$ in \rf{16} gives ${19 \ov 5}$.
For $q = 1$ the two values are the same.}
As a result,
\be \la{333}
\td{\mre }_2 \Big|_{\rm string} = 2\, {\ze}(6)\, \mm^{-6}\, \big( \tfrac{116}{9} + \tfrac{32}{3} \big) + ... = \tfrac{53}{9}\, {\ze}(6)\, \jJ^{-3} + \OO ( \jJ^{-4} ) \ .
\ee
Adding \rf{332} and \rf{333} together we find for the  total 2-loop  contribution 
\be \la{334}
\td{\mre }_2 = - 33\, {\ze}(4)\, \jJ^{-2} + \tfrac{1049}{144}\, {\ze}(6)\, \jJ^{-3} + \OO ( \jJ^{-4} ) \ .
\ee
According to \rf{319} and \rf{16}, the coefficients in the expansion \rf{18} of $\mre _2$ are then
\be \la{335}
c_{2,1} = 0 \ , \qquad \qquad c_{2,2} = - \tfrac{137}{4}\, {\ze}(4) \ , \qquad \qquad c_{2,3} = \tfrac{1049}{144}\, {\ze}(6) \ .
\ee
The resulting expression for the  expectation value of the mass operator in  the state $| N, 0, 0, N \rangle$ is
\ba
\a' M^2 &= 4 N + \big[ - 4\, {\ze}(2)\, \gs^2 N^{-1} - \tfrac{38}{15}\, {\ze}(6)\, \gs^6 N^{-3} + \OO ( \gs^{10} N^{-5} ) \big] \nonumber \\
& \qquad \ \ + \big[ - 66\, {\ze}(4)\, \gs^4 N^{-3} + \tfrac{1049}{72}\, {\ze}(6)\, \gs^6 N^{-4} + \OO ( \gs^{8} N^{-5} ) \big] + ... \ . \la{336}
\ea
Here the first bracket is the 1-loop term $2\, \mre_1$ and the second bracket is the 2-loop term $2 N^{-1} \td{\mre}_2$ in \rf{319}.

A term of order $\gs^2 N^{-2}$ in \rf{336} could come only from the 2-loop correction, and it is absent since $c_{2,1} = 0$.
This is consistent with the fact that the collision term \rf{47}, written in terms of $N$,
has no correction of relative order $N^{-1}$ at fixed $\tau$ (see the footnote to \rf{45}).
Since this state is not an eigenstate of the mass operator, the masses of the eigenstates differ from \rf{336}
starting from the order $\gs^2 N^{-2}$ (see the footnote in Appendix \ref{20055}).

Dots stand for the contributions of   higher M2-brane loops.
Assuming that the structure  \rf{18} of the large $\cal J$   expansion 
applies also for $l \geq 3$, they should  start with the terms of order $\gs^2 N^{-3}$, $\gs^4 N^{-4}$,  $\gs^6 N^{-5}$, etc.

%This coefficient was found in the light-cone gauge only, and it would be important to confirm it by an independent computation.

The term of order $\gs^4 N^{-3}$ is the leading term at large $N$ in the string 2-loop correction to the mass (cf. the discussion below \rf{115}).\foot{In the string computation the shift of the pole at order $\gs^4$ is not given by the genus-two two-point function alone.
It contains also the iteration of the genus-one self-energy,
\ie the product of the genus-one shift and its derivative over the external momentum at fixed level $N$,
and the mixing with other states of the level.
The coefficient in \rf{336} should be compared with the total shift.}
Note that its  coefficient does not change under a shift of $N$ by a constant.
The coefficients of $\gs^2 N^{-2}$ and $\gs^6 N^{-4}$ depend on such a shift.
For example, in terms of $J = N + 1$ as in \rf{32} they are $- 4\, {\ze}(2)$ and ${2509 \ov 360}\, {\ze}(6)$.

%v2

\section{Bosonic membrane in $D=27$ and bosonic string in $D=26$ \la{2009}}

To demonstrate that supersymmetry is crucial for the relation discussed in this paper,
here we formally repeat the analysis of sections \ref{1002} and \ref{1007} in the purely bosonic case.\foot{The comparison
to the supermembrane/superstring  case   is formal.
There is no established relation between a 27-dimensional theory on a circle and the bosonic string,
and in the proposal of \ci{Horowitz:2000gn} the bosonic string is related to a 27-dimensional theory compactified on an interval.}
We compute the leading corrections to the effective action of a bosonic membrane in ${\mathbb R}^{1,25} \times S^1$
wrapped on the circle of radius $R_{27}={\rm R}$,
and the genus-one mass shift of the corresponding state of the bosonic string in $D=26$.
In both cases the number of the transverse directions is ${\rm N}_\perp = 24$.

On the membrane side  we get instead of \rf{23}
 $\G_1 = \ha \sum_n \log \det \Delta_{\rm B}$ with $m_n = |n|\, {\rm R}^{-1}$ in \rf{21}. 
Its Seeley coefficients follow from \rf{71},\rf{72} with $U = - {\cal K}$,
\ba
& b_0 = {\rm N}_\perp \ , \qquad \qquad b_2 = \big( \tfrac{1}{6}\, {\rm N}_\perp - 1 \big)\, {\cal R} \ , \la{601} \qquad \ \ \  {\rm N}_\perp = 24 \ , \\
& b_4 = \ha\, {\cal K}^{ij} {\cal K}^{ij} - \tfrac{1}{12}\, {\cal F}_{ab}{}^{ij} {\cal F}^{ab\, ij}
+ \big( \tfrac{1}{60}\, {\rm N}_\perp - \tfrac{1}{6} \big)\, {\cal R}^2
= \tfrac{2}{3}\, \If + \tfrac{1}{60}\, {\rm N}_\perp\, {\cal R}^2 \ . \la{602}
\ea
Here $\If$ is the invariant in \rf{25}, and we used that ${\cal K}^{ij} {\cal K}^{ij} = \If + \ha {\cal R}^2$,
which follows from \rf{20},\rf{28} and ${\cal R} = - 8\, e^{-4\rho}\, K^i_{++} K^i_{--}$.\foot{For ${\rm N}_\perp = 8$ the expression \rf{602} coincides with the bosonic contribution \rf{74} in the supersymmetric case.}
The sum over $n \neq 0$ with the $\ze$-function regularization then gives, instead of \rf{24},
\ba
\G'_1 = & - \tfrac{1}{8\pi^3}  \ze(3)\, {\rm N}_\perp {\rm R}^{-2} \int d^2 \s \sqrt{h}
+ \tfrac{1}{4\pi}\, \log (2 \pi {\rm R})\ \big( \tfrac{1}{6}\, {\rm N}_\perp - 1 \big) \int d^2 \s \sqrt{h}\ {\cal R} \no \\
& - \tfrac{1}{4\pi}\, {\ze}(2)\, {\rm R}^2 \int d^2 \s \sqrt{h}\ \big( \tfrac{2}{3}\, \If + \tfrac{1}{60}\, {\rm N}_\perp\, {\cal R}^2 \big)
+ {\cal O} ({\rm R}^4) \ . \la{603}
\ea
The first term corresponds to  the Casimir energy of the ${\rm N}_\perp$ fields on the circle and gives a finite  
 correction to the string tension.
The second term is topological (Euler number of the surface). 
Both were absent in the supersymmetric case.
The third term is the analog of \rf{24}.
Using Minkowski signature and  the parametrization \rf{9},\rf{10} it gives, instead of \rf{29},
\be \la{604}
\sqrt{-h}\ b_4 = { \tfrac{64}{3}\, (\del_+^2 X^m\, \del_+^2 X^m)\, (\del_-^2 X^k\, \del_-^2 X^k)
+ \tfrac{16}{15}\, {\rm N}_\perp\, ( K^i_{++} K^i_{--} )^2 \ov (X'^p X'^p)^3 } \ ,
\ee
where $K^i_{++} K^i_{--} = \del_+^2 X^m \del_-^2 X^m + 2\, e^{2\rho}\, \del_+ \rho\, \del_- \rho$.

For the circular solution \rf{13} one has $K^i_{++} K^i_{--} = 0$,
so that the term of order ${\rm R}^2$ in the energy is $\tfrac{2}{3}$ of the one in \rf{17},
\be \la{605}
\a'\, E^2 \Big|_{{\rm R}^2} = - \tfrac{8}{3}\, {\ze}(2)\, \a'^{-1} {\rm R}^2\, J^{-1} \ .
\ee
The first term in \rf{603} gives an additional contribution of order ${\rm R}^{-2}$ that is not shown here.

%Note that there is no analog of the relation $R_{11}^2 = \gs^2 \a'$ in $D=27$,
%so that only the dependence on the solution may be compared with the string theory expression.

On the string side the state that corresponds to  the circular solution 
\rf{13} is represented by the vertex operator 
$V = \tfrac{1}{N!}\, (\zeta \cdot \del X)^{N}\, (\tilde \zeta \cdot \bar \del X)^{N}\, e^{i k \cdot X}$
with $\a' M^2 = 4 (N-1)$ and $J=J_1 = J_2 = N$.
Instead of \rf{93},\rf{37} we get
\be \la{606}
\a'\, \Delta M^2 = - {\gs^2 \ov 32 \pi^5} \int_\cF {d^2 \tau \ov \tau_2^{13}\, |\eta (\tau)|^{48}} \int_\Sigma d^2 z\
\big[\chi(z,\tau)\big]^{4 (N-1)}\ \big| {\cal P}(z,\tau)\big|^{2 N} \ ,
\ee
where $\eta$ is the Dedekind function (the partition function of the transverse oscillators does not cancel here).
The coupling $\gs$ is  normalized so that  $2 \kappa_{26}^2 = (2\pi)^{23} \gs^2 \a'^{12}$,
and the overall coefficient is fixed by the condition that the massless level in the loop
gives the bilocal expression \rf{81} with $\tau_2^{-5} \to \tau_2^{-13}$.
Using \rf{43} and the next term of the expansion at small $z$ we find, 
after the integration over the phase of $z$  (cf. \rf{44})
\be
\big[\chi\big]^{4 (N-1)}\, \big| {\cal P}\big|^{2 N}\   \to \    |z|^{-4}\,  e^{ - 2 \pi (N-1)\, \tau_2^{-1} |z|^2 }  %\no \\
 \Big[ 1 + \tfrac{1}{9} \pi^4\, \big| \hat {\cal E}_2 \big|^2\, |z|^4
+ \tfrac{1}{324} \pi^8 N^2\, \big| {\cal E}_4 - \hat {\cal E}_2^2 \big|^2\, |z|^8 + ... \Big] \ . \la{607}
\ee
The first term in the bracket is the contribution of the unit operator in the product of the two vertex operators.
Its integral over $z$ is divergent and contains a term proportional to $4(N-1)\, \tau_2^{-1}=\a' M^2  \tau_2^{-1} $,
\ie  effectively a  renormalization of the string tension (cf. the first term in \rf{603}).
The second term is the contribution of the stress tensor and is the same for any state.
The third term is the analog of the factor $|z|^4$ in \rf{44}.
For $|z|^2 \sim \tau_2 N^{-1}$ the last two terms are of the same order, and they give
\be \la{608}
\a'\, \Delta M^2 \Big|_{\rm coll} = - {\gs^2 } N^{-1}  \int_\cF {d^2 \tau \ov \tau_2^{14}\, |\eta (\tau)|^{48}}\
\Big( \tfrac{1}{ 576\, \pi} \tau_2^2\, \big| \hat {\cal E}_2 \big|^2 
+ \tfrac{1}{  41472}\pi\, \tau_2^4\, \big| {\cal E}_4 - \hat {\cal E}_2^2 \big|^2 \Big) + ... \ .
\ee
This has the same dependence on $N=J$ as \rf{47} and \rf{605}.

However, the integrand in \rf{608}  is now a non-trivial modular invariant function
(with the same two structures as in the correction $\delta (\tau)$ in the footnote below \rf{44}),
and the integral diverges at large $\tau_2$ due to the presence of the  tachyon in the spectrum.
The contribution of the massless level in the loop to the second term in \rf{608} is the same as in the type IIA case.

Thus in the bosonic case both expressions \rf{604},\rf{605} and  \rf{608} contain local terms of the same type,
but there is no relation between their coefficients like ${\ze}(2) = \tfrac{\pi}{2} \int_\cF d^2 \tau\, \tau_2^{-2}$ in \rf{46},\rf{47}.\foot{Let us note that \rf{607} was found only for the circular string state.
The part of its last term proportional to $\hat {\cal E}_2^2$ is due to the second-order contribution of the stress tensor
and depends on the fact that the state has a fixed number of oscillators.
For this reason we do not have the analog of \rf{67} for a generic solution,
in particular the counterpart of the second term in \rf{604}.}

This supports the interpretation of the agreement found in the  M2  brane vs type IIA  string 
case as a consequence of supersymmetry.
There the non-zero-mode part of the partition function cancels, the operators of dimension lower than $(4,4)$ do not contribute,
and the coefficient of the leading term in \rf{44} is 1, so that the modular integral is the volume of $\cF$.

A similar analysis can be carried out for the M2 brane with the fermions antiperiodic along the 11d circle,
which was conjectured to be related to the type 0A string \ci{Bergman:1999km} (cf. \ci{Tseytlin:2026ctl}).
The lack of the supersymmetric cancellations and the presence of the 10d tachyon
lead to expressions similar to those in the bosonic case above.

%v2
\section{Leading   term    in M2 brane 1-loop effective action in   \adsm} \la{2010}

Here we present  the generalization of the local term in the effective   action 
 in \rf{24} to an  M2 brane in ${\rm AdS}_4 \times S^7/\ZZ_k$.  We  shall assume that the M2 brane 
 is wrapped on the 11d circle and corresponds to a string in ${\rm AdS}_4 \times {\rm CP}^3$
  as in \ci{Giombi:2024itd,Beccaria:2025npl}.
The 11d metric and the 4-form are
%We use the units in which the radius of $S^7$ is $L = 1$, so that the radius of the 11d circle is $R_{11} = k^{-1}$.}
\be \la{711}
ds^2_{11} = L^2 \big[ g_{\mu\nu}\, dx^\mu dx^\nu + (dy + A)^2 \big]\ , \quad
g_{\mu\nu}\, dx^\mu dx^\nu = \tfrac14\, ds^2_{{\rm AdS}_4} + ds^2_{{\rm CP}^3} \ , \quad
F_4 = \tfrac{3}{8}L^3 {\rm vol}_{{\rm AdS}_4} \ ,
\ee
where $y \equiv y + 2\pi k^{-1}$  and  $dA = 2 \omega$ ($\omega_{\mu\nu}$ is the K\"ahler 2-form of ${\rm CP}^3$).
Here ${\rm vol}_{{\rm AdS}_4}$ is the volume form of the  metric $ds^2_{{\rm AdS}_4}$.
%and ${\rm vol}_4$ is the volume form of the metric $\tfrac14 ds^2_{{\rm AdS}_4}$.
The radius of the 11d circle is $R_{11} = L k^{-1}$ (below we set $L = 1$).

\

$\bullet $\ \ \ We consider  M2 brane  configurations   described by  $y = k^{-1} \s'$, $x^\mu = X^\mu (\uptau, \s)$. 
The  $y$-fibre is a geodesic and $F_4$ has no component along it, so that 
any solution $X^\mu$ of the string equations in the 10d metric $g_{\mu\nu}$ is also an M2 brane solution.
Compared to the flat space  case  there are three new features.
The KK modes with the mass $m_n = n k$ carry the charge $m_n$ with respect to $A$,
\ie the 3d world volume is a circle bundle over the world sheet with the curvature $2 \omega_{ab}$.
The derivative along the  $y$-fibre and the Wess-Zumino term give a mass matrix linear in $m_n$.
%Finally, there are the curvature and flux terms. % of order  of  the $L^{-2}$.

The bosonic and the fermionic operators have the form $\Delta = - D^2 + m_n^2 + m_n B + E$,
where the curvature of $D_a$ contains $- 2 i m_n \omega_{ab}$.
%Since $m_n B$ and $m_n \omega_{ab}$ are of order $m_n$, 
The coefficient of $m_n^{-2}$ in $\log\det \Delta$
receives contributions from the Seeley coefficients $b_4$, $b_6$ and $b_8$.
The resulting traces were evaluated by computer for an arbitrary orientation of the tangent plane and an arbitrary 
extrinsic  curvature $K^i_{ab}$.
As in flat space, one finds $b_{2, \rm tot} = {\cal R}$, so that the logarithmic divergences cancel as in \rf{87}.

The generalization of \rf{24} is found to be 
\be \la{712}
\G'_1 \Big|_{k^{-2}} = - {\ze(2) \ov 4\pi\, k^2} \int d^2\s\, \sqrt{h}\ {\cal I} \ , \qquad \qquad
{\cal I} = \If + {\cal I}_2 + {\cal I}_0 \ .
\ee
Here $\If$ is given by \rf{25}, ${\cal I}_2$ is quadratic in $K^i_{ab}$ and ${\cal I}_0$ does not depend on it.
They are expressed in terms of the projections of the background tensors on the tangent and the normal directions.

Let ${\rm n}_i^\mu$ ($i = 1, ..., 8$) be the unit normals to the string world sheet in the 10d metric $g_{\mu\nu}$,
\ie $g_{\mu\nu}\, {\rm n}_i^\mu\, \del_a X^\nu = 0$ and $g_{\mu\nu}\, {\rm n}_i^\mu\, {\rm n}_j^\nu = \delta_{ij}$.
The second fundamental form of the world sheet is
\be \la{724}
K^i_{ab} = g_{\mu\nu}\, {\rm n}_i^\mu \big( \del_a \del_b X^\nu + \Gamma^\nu_{\rho\lambda} (X)\, \del_a X^\rho \del_b X^\lambda \big) \ , \qquad \qquad h^{ab} K^i_{ab} = 0 \ ,
\ee
where $\Gamma^\nu_{\rho\lambda}$ are the Christoffel symbols of $g_{\mu\nu}$ and the second relation is the string equation of motion.
The normals to the 3d world volume in the 11d metric are ${\rm n}_i^\mu (\del_\mu - A_\mu \del_y)$.
The 3d second fundamental form has the components $K^i_{ab}$, $K^i_{ay} = \omega_{ai}$ and $K^i_{yy} = 0$.
The quantities ${\cal K}^{ij}$ and ${\cal F}_{ab}{}^{ij}$ are defined in terms of $K^i_{ab}$ as in \rf{20}.
Unlike in flat space, ${\cal F}_{ab}{}^{ij}$ is only a part of the curvature of the normal bundle,
which contains also terms with the background tensors. % (Ricci equation).

Let $p_{\mu\nu}$ be the ${\rm CP}^3$ part of $g_{\mu\nu}$.
We denote by $p_{ab}$, $p_{ai}$, $p_{ij}$ its projections,
and similarly by $\omega_{ab}$, $\omega_{ai}$, $\omega_{ij}$ and $F_{abij}$ the projections of the K\"ahler form and of $F_4$.
Defining  $ {\rm p} = p^a{}_a, \ \  {\rm d} = \det p^a{}_b,\ \  {\rm w}= \ha\, \omega_{ab}\, \omega^{ab} $ we get explicitly
\ba
&{\cal I}_2 =  (4 - 14\, {\rm p} + 18\, {\rm d} + 2\, {\rm w})\, {\cal K}^{ii} - (8 - 24\, {\rm p} + 36\, {\rm d})\, {\cal K}^{ij} p_{ij}
- 12\, (2 - 3\, {\rm p})\, {\cal K}^{ij} p_{ia}\, p_j{}^a \nonumber \\
& - 36\, {\cal K}^{ij} p_{ia}\, p_{jb}\, p^{ab} + 2\, {\cal K}^{ij} \omega_{ai}\, \omega^a{}_j
- {\cal F}_{ab}{}^{ij} \big( 4\, \omega^a{}_i\, \omega^b{}_j + 6\, p^a{}_i\, p^b{}_j \big)  + {\cal F}_{ab}{}^{ij}\, \omega^{ab}\, \big( 2\, \omega_{ij} + \tfrac12\, \varsigma\, \epsilon^{cd} F_{cdij} \big), \no \\
&{\cal I}_0 =  - 32 + 80\, {\rm p}^2 + 24\, {\rm d} - 228\, {\rm p}\, {\rm d} + 162\, {\rm d}^2 - (56 - 52\, {\rm p} + 36\, {\rm d})\, {\rm w}+ 2\, {\rm w}^2 \ . \la{715}
\ea
Here $\epsilon^{cd}$ is the world-sheet Levi-Civita tensor and $\varsigma = \pm 1$ is the sign of the Wess-Zumino term.\foot{These expressions apply to a time-like world sheet,
with the normal indices contracted with the metric of the normal space.
The term with $\varsigma$ requires $\omega_{ab} \neq 0$ and a non-zero ${\rm AdS}_4$ part of the tangent plane, and it vanishes for all the examples below.}
The Gauss equation is now ${\cal R} = 2\, {\rm d} - 8\, (1 - {\rm p} + {\rm d}) + 6\, {\rm w}- {\cal K}^{ii}$.
The terms linear and cubic in $K^i_{ab}$ are absent, and the quartic term is the same as in flat space.
If the dependence on $L$ is restored, ${\cal I}_2$ and ${\cal I}_0$ are multiplied by $L^{-2}$ and $L^{-4}$, and $R_{11} = L k^{-1}$.
In the limit $L \to \infty$ at fixed $K^i_{ab}$ one recovers \rf{24}.

\

$\bullet $\ \ \   Let  us now consider some special cases.
%The two simplest cases are the following.
For a string in ${\rm AdS}_4$ (located at  a point in ${\rm CP}^3$) one has ${\rm p} = {\rm d} = {\rm w}= 0$, $\omega_{ai} = 0$, $p_{ai} = 0$,
and $K^i_{ab}$ has no components along the six ${\rm CP}^3$ normals.
Then ${\cal I} $   in \rf{712}   is 
\be \la{716}
{\cal I} = \If + 4\, {\cal K}^{ii} - 32 = \If - 4\, {\cal R} - 64 \ .
\ee
Since $\int d^2\s \sqrt h\, {\cal R}$ is topological, the formal difference from flat space is a constant shift of the coefficient of the area
$\int d^2\s \sqrt h$,
\ie a shift of the string tension.
For totally geodesic surfaces ($K^i_{ab} = 0$) one has ${\cal I} = {\cal I}_0$, which gives ${\cal I} = - 32$ for 
string wrapping ${\rm AdS}_2$ (as in Wilson loop case \ci{Giombi:2023vzu})  and ${\cal I} = 32$ for ${\rm CP}^1$ (as in the  instanton case \ci{Beccaria:2023ujc}). 

%\subsection*{Applications}

For a stationary solution with the global time of ${\rm AdS}_4$ equal to $\kappa \uptau$, eq.\ \rf{712} gives the correction to the energy
\be \la{717}
E_1 \Big|_{k^{-2}} = {\rm c}_2\, \ze(2)\, k^{-2} \ , \qquad \qquad
{\rm c}_2 = - {1 \ov 4\pi \kappa} \int_0^{2\pi} d\s\, \sqrt{-h}\ {\cal I} \ .
\ee
For the solutions considered in \ci{Giombi:2024itd,Beccaria:2025npl} this gives the values in Table \ref{t1}.\foot{Let  
 ${\cal S}$ and ${\cal J}$ be the spin $S$  in ${\rm AdS}_4$ and the angular momentum $J$  in ${\rm CP}^3$
divided by $\pi \sqrt{2 \lambda}$, where $\lambda = N/k$, and $X^0=t = \kappa \uptau$ for all the solutions.
The long folded string rotates in ${\rm AdS}_4$, with $\rho = \kappa \s$ and $\kappa \simeq \pi^{-1} \log {\cal S} \gg 1$ \ci{Giombi:2024itd}.
The long folded $(S,J)$ string has in addition to the spin 
  the angular momentum along a circle in ${\rm CP}^3$ \ci{Beccaria:2025npl}.
The AdS$_4$ radial direction is  $\rho = \mu \s$ and the ${\rm CP}^3$ angle $\nu \uptau$, with $\kappa^2 = \mu^2 + \nu^2$, $\mu \simeq \pi^{-1} \log {\cal S}$ and $\nu = {\cal J}$,
in the limit $\mu, \nu \gg 1$ at fixed $\mu/\nu$.
The circular $(S,J)$ string \ci{Beccaria:2025npl} is  located at  fixed value of  $\rho=\rho_*$  and we define 
 $r_1 = \sinh \rho_*$.
 It has the winding number 1 in ${\rm AdS}_4$ and is parametrized by $u = {\cal S}/{\cal J}$, with
$\kappa = {r_1^2 + u^2 \ov \sqrt{u^2 - r_1^4}}$ and ${\cal J} = r_1^2\, {\sqrt{1 + 2 r_1^2 + u^2} \ov \sqrt{u^2 - r_1^4}}$.
The ``long'' and the ``short'' circular strings rotate in ${\rm CP}^3$ with two equal angular momenta ${\cal J}$ and the winding number 1 \ci{Giombi:2024itd}.
For the ``short'' string $0 < {\cal J} \leq \ha$, and at ${\cal J} = \ha$ the two solutions coincide.}

For the first three solutions ${\rm c}_2$ agrees with the expressions found in \ci{Giombi:2024itd,Beccaria:2025npl} from the exact fluctuation spectra.
%For the long folded string the three parts of ${\cal I}$ are $\If = 32$, ${\cal I}_2 = - 32$ and ${\cal I}_0 = - 32$.
%Thus the flat-space term alone would give the opposite sign.
For the two circular solutions in ${\rm CP}^3$, where ${\cal J}$ is the angular momentum in the normalization of \ci{Giombi:2024itd},
only the first terms of the expansion in ${\cal J}$ were found in \ci{Giombi:2024itd}.
The expressions in Table \ref{t1} reproduce these terms and give their completion as exact functions of ${\cal J}$.
At ${\cal J} = \ha$ the two solutions coincide and both give ${\cal I} = 80$.
%%%%%%%%%%%%%
\begin{table}[H]
\centering
{\small\begin{tabular}{llll}
\toprule
solution & ${\cal I}$ & ${\rm c}_2$ & ref. \\
\midrule
long folded in ${\rm AdS}_4$ & $-32$ & $4\kappa$ & \ci{Giombi:2024itd} (2.18) \\[3pt]
long folded $(S,J)$ & $-16\, (2\kappa^2+3\nu^2)\, \mu^{-2}$ & $2\, (2\kappa^2+3\nu^2)\, \kappa^{-1}$ & \ci{Beccaria:2025npl} (3.20) \\[3pt]
circular $(S,J)$ & $-16\, \dfrac{5 r_1^2+8 r_1^4-3u^2}{u^2-r_1^4}$ & $2\, \dfrac{5r_1^2+8r_1^4-3u^2}{\sqrt{u^2-r_1^4}}$ & \ci{Beccaria:2025npl} (5.12) \\[9pt]
``long'' circular in ${\rm CP}^3$ & $128\, {\cal J}^2+48$ & $- \dfrac{16 {\cal J}^2+6}{\sqrt{4{\cal J}^2+1}}$ & \ci{Giombi:2024itd} (3.80) \\[9pt]
``short'' circular in ${\rm CP}^3$ & $32\, {\cal J}^{-2} - 64\, {\cal J}^{-1} + 80$ & $-4\, {\cal J}^{-3/2} + 8\, {\cal J}^{-1/2} - 10\, {\cal J}^{1/2}$ & \ci{Giombi:2024itd} (3.65) \\
\bottomrule
\end{tabular}}
\caption{${\cal I}$ in \rf{712} and the coefficient ${\rm c}_2$ in \rf{717} for the homogeneous solutions of \ci{Giombi:2024itd,Beccaria:2025npl}. \la{t1}}
\end{table}
%%%%%%%%%%
The geodesic 
surfaces with $K^i_{ab} = 0$ give two checks against exact 1-loop M2 brane results.
For the M2 brane with the ${\rm AdS}_2 \times S^1$ world volume (the $\ha$ BPS Wilson loop) the 1-loop factor is $(2 \sin \tfrac{2\pi}{k})^{-1}$ \ci{Giombi:2023vzu}.
For the M2 brane instanton with the $S^3 / \ZZ_k$ world volume (a circle bundle over ${\rm CP}^1$) it is $(4 \sin^2 \tfrac{2\pi}{k})^{-1}$ \ci{Beccaria:2023ujc}.
Thus the corresponding values of the 1-loop effective action (including also the $n=0$ mode contribution, cf.  \rf{121}) are 
\ba
& \G_{1,\rm WL} = \log \big( 2 \sin \tfrac{2\pi}{k} \big) = \log \tfrac{4\pi}{k} - 4\, \ze(2)\, k^{-2} - 8\, \ze(4)\, k^{-4} + ... \ , \la{718} \\
& \G_{1, \rm inst} = 2 \log \big( 2 \sin \tfrac{2\pi}{k} \big) = 2 \log \tfrac{4\pi}{k} - 8\, \ze(2)\, k^{-2} - 16\, \ze(4)\, k^{-4}  + ... \ . \la{719}
\ea
In the  first case  eq.\ \rf{712}  has  ${\cal I} = - 32$ and the regularized area $- \tfrac{\pi}{2}$ of ${\rm AdS}_2$ reproduces indeed  the  $- 4 \ze(2) k^{-2}$ term in \rf{718}.
In the second case  ${\cal I} = 32$ and using the area $\pi$ of ${\rm CP}^1$  the expression   in 
 \rf{712}   gives the same  $- 8 \ze(2) k^{-2}$ term as in \rf{719}. 
%The second case is a  check of the terms with $\omega_{ab} \neq 0$.
The  $\log k$ terms  in \rf{718},\rf{719}  follow from $b_{2, \rm tot} = {\cal R}$ as in flat space    (see the footnote after \rf{121}),
\be \la{720}
\G'_1 \Big|_{\log} = {1 \ov 4\pi} \int d^2\s \sqrt h\ {\cal R}\ \log \te {2\pi \ov k} \ .
\ee
The finite terms of order $k^0$, to which also the string modes with $n=0$ contribute \ci{Giombi:2020mhz},
are not captured by the large KK mass expansion.

\

%\subsection*{Order $k^{-4}$}

$\bullet $\ \ \    One may also consider the next-order $R^4_{11}$  terms   which are the
 analogs of the term with ${\cal I}_6$ in \rf{110} 
\be \la{723}
\G'_1 \Big|_{k^{-4}} = - {\ze(4) \ov 4\pi\, k^4} \int d^2\s\, \sqrt{h}\ {\cal I}^{(6)} \ .
\ee
For a string in ${\rm AdS}_4$ (point-like in  ${\rm CP}^3$) the mass matrix is covariantly constant, and the relevant parts of the Seeley coefficients  $b_6$, $b_8$, $b_{10}$ and $b_{12}$ can be computed  in closed form.
One finds
\be \la{721}
{\cal I}^{(6)} = 7\, \If + 24\, {\cal K}^{ii} - 64 - \tfrac{1}{24}\, \nabla^2 \If \ \simeq \ 7\, \If - 24\, {\cal R} - 256 \ ,
\ee
where $\simeq$ means equality up to a total derivative.
With  $L$  dependence  restored, the terms $7 \If$, $24 {\cal K}^{ii}$ and $-64$ are multiplied by $L^{-2}$, $L^{-4}$ and $L^{-6}$.
In the limit $L \to \infty$ only the total derivative remains, in agreement with \rf{115}.

Thus in the ${\rm AdS}_4$  case the term $\ze(4)\, k^{-4}$ in the 1-loop energy does not vanish.
For the long folded string ${\cal I}^{(6)} = - 32$, \ie $E_1 |_{k^{-4}} = 4 \kappa\, \ze(4)\, k^{-4}$, in agreement with eq. (2.18) of \ci{Giombi:2024itd}.
For the ${\rm AdS}_2$ surface one finds  ${\cal I}^{(6)} = - 64$, which matches  the term $- 8 \ze(4) k^{-4}$ in \rf{718}.

For the homogeneous solutions of \ci{Giombi:2024itd,Beccaria:2025npl} the fluctuation operators have constant coefficients,
and the coefficient of $\ze(4) k^{-4}$ can be found for a generic orientation of the tangent plane.
This gives
\ba
& {\cal I}^{(6)}_{\rm folded\, (S,J)} = - 4\, (8\kappa^4 + 76 \kappa^2 \nu^2 - 3 \nu^4)\, \mu^{-4} \ , \no \\
& {\cal I}^{(6)}_{\rm long} = - 1344\, {\cal J}^4 - 544\, {\cal J}^2 + 12 \ , \qquad \qquad 
{\cal I}^{(6)}_{\rm short} = - 160\, {\cal J}^{-2} + 320\, {\cal J}^{-1} - 208 \ . \la{722}
\ea
The first expression and the corresponding value for the circular $(S,J)$ solution agree with (3.22) and (5.13) of \ci{Beccaria:2025npl}.
For the two circular solutions in ${\rm CP}^3$ the leading terms at large and small ${\cal J}$ agree with (3.79) and (3.63) of \ci{Giombi:2024itd}  (the other terms were not  given there).\foot{The closed form of ${\cal I}^{(6)}$ for a generic orientation of the tangent plane, which requires the parts of $b_8$ and $b_{10}$ with $\nabla B \neq 0$ and $\omega_{ab} \neq 0$,
was not found.
In particular, the value ${\cal I}^{(6)} = 64$ for ${\rm CP}^1$, which is required by the term $- 16 \ze(4) k^{-4}$ in \rf{719}, remains to be derived from the general expression.}

%\newpage

\small
\bibliographystyle{JHEP}
\bibliography{M2note2}
\end{document}